\documentclass[10pt,twocolumn,letterpaper]{article}

\usepackage[pagenumbers]{cvpr}

\usepackage{cuted} 

\usepackage{currfile} 

\usepackage{caption} 

\usepackage{microtype}

\usepackage{multirow}
\usepackage{bm}
\usepackage{algorithm}
\usepackage{algpseudocode}
\usepackage{tikz}
\usetikzlibrary{arrows.meta,positioning,calc,decorations.pathreplacing}
\usepackage{pgfplots}
\pgfplotsset{compat=1.16}
\usepackage{xspace}

\newcommand{\method}{EPIC\xspace}
\newcommand{\ibptt}{iBPTT\xspace}
\newcommand{\EM}{E_{\mathrm{M}}}

\newcommand{\Lphys}{\mathcal{L}_{\mathrm{phys}}}
\newcommand{\xx}{\mathbf{x}}
\newcommand{\vv}{\mathbf{v}}
\newcommand{\nn}{\mathbf{n}}
\newcommand{\g}{\mathbf{g}}
\newcommand{\ccloss}{ContourCraft loss\xspace}
\newcommand{\rr}[2]{{\scriptsize\color{black!60}[#1,\,#2]}}
\definecolor{epicblue}{HTML}{2A78D6}
\definecolor{sencorange}{HTML}{EB6834}
\definecolor{hoodgray}{HTML}{7A7974}

\newcommand{\mref}[1]{\cref{#1}}

\definecolor{cvprblue}{rgb}{0.21,0.49,0.74}
\usepackage[pagebackref,breaklinks,colorlinks,allcolors=cvprblue]{hyperref}

\title{EPIC: Robust Self-Intersection Handling via Early Prevention\\in Neural Cloth Simulation}

\author{
Sinan Wang$^{1}$\quad
Zhouyingcheng Liao$^{2}$\quad
Jinjin He$^{1}$\quad
Yuchen Sun$^{1}$\quad
Duowen Chen$^{1}$\\
Jihun Yu$^{3}$\quad
Taku Komura$^{2}$\quad
Bo Zhu$^{1}$\\[0.6em]
\normalsize $^{1}$Georgia Institute of Technology\quad
$^{2}$Max Planck Institute for Informatics\quad
$^{3}$Independent Researcher\\[0.4em]
\normalsize \url{https://swang3081.github.io/EPIC/}
}

\begin{document}
\maketitle
\begin{strip}
\centering
\begingroup
\setlength{\tabcolsep}{0pt}
\renewcommand{\arraystretch}{0.8}
\newcommand{\teaserrowsep}{-8pt}
\begin{tabular}{@{}l@{}l@{}}
\makebox[0.07\textwidth][l]{\small SENC}&\raisebox{-0.5\height}{\setlength{\unitlength}{\dimexpr0.93\textwidth/1000\relax}%
\begin{picture}(1000,234.9358)(0,-32)%
\put(0,0){\includegraphics[width=0.93\textwidth]{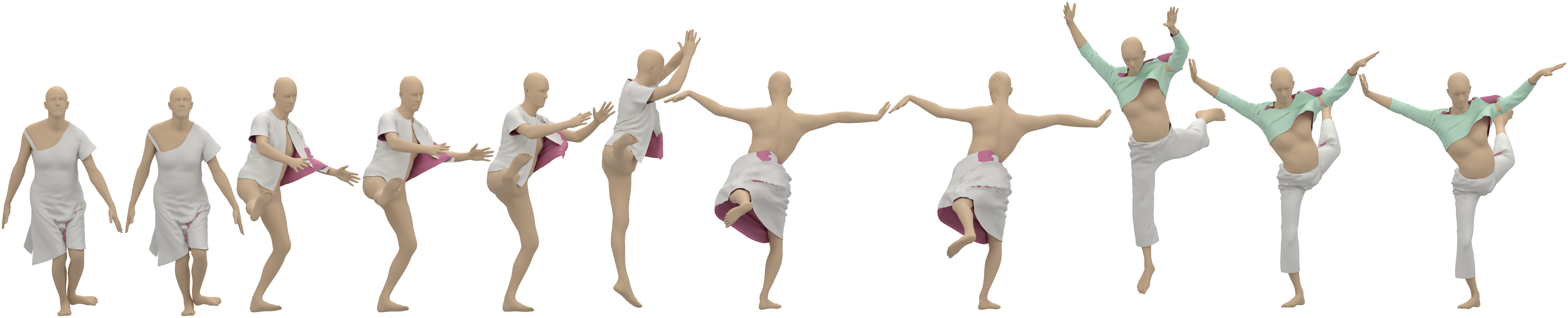}}%
\end{picture}}\\[\teaserrowsep]
\makebox[0.07\textwidth][l]{\shortstack[l]{\small EPIC\\\small (Ours)}}&\raisebox{-0.5\height}{\setlength{\unitlength}{\dimexpr0.93\textwidth/1000\relax}%
\begin{picture}(1000,234.9358)(0,-32)%
\put(0,0){\includegraphics[width=0.93\textwidth]{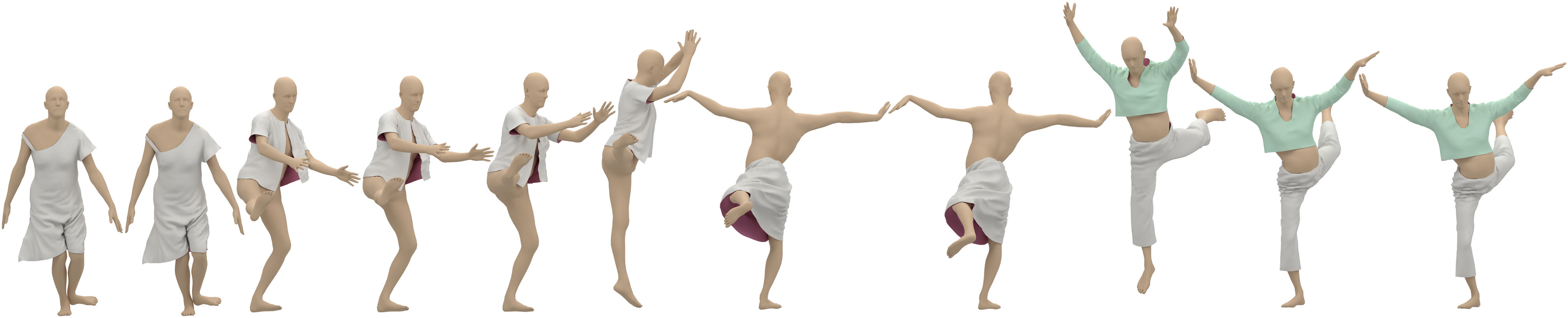}}%
\put(0,0){\raisebox{\dimexpr234.9358\unitlength+\teaserrowsep\relax}[0pt][0pt]{\begin{picture}(0,0)%
\put(37.5229,-15){\makebox(0,0){\fontsize{7.5}{9}\selectfont 587}}%
\put(116.2844,-15){\makebox(0,0){\fontsize{7.5}{9}\selectfont 457}}%
\put(175.4128,-15){\makebox(0,0){\fontsize{7.5}{9}\selectfont 157}}%
\put(256.1468,-15){\makebox(0,0){\fontsize{7.5}{9}\selectfont 88}}%
\put(335.4128,-15){\makebox(0,0){\fontsize{7.5}{9}\selectfont 115}}%
\put(403.9908,-15){\makebox(0,0){\fontsize{7.5}{9}\selectfont 117}}%
\put(490.0459,-15){\makebox(0,0){\fontsize{7.5}{9}\selectfont 399}}%
\put(630.2752,-15){\makebox(0,0){\fontsize{7.5}{9}\selectfont 413}}%
\put(731.3761,-15){\makebox(0,0){\fontsize{7.5}{9}\selectfont 481}}%
\put(824.7248,-15){\makebox(0,0){\fontsize{7.5}{9}\selectfont 504}}%
\put(936.6972,-15){\makebox(0,0){\fontsize{7.5}{9}\selectfont 476}}%
\put(-75.2688,-15){\makebox(0,0)[l]{\fontsize{6.2}{7}\selectfont\shortstack[l]{Intersecting\\triangle pairs\,$(\downarrow)$}}}%
\end{picture}}}%
\put(37.5229,-15){\makebox(0,0){\fontsize{7.5}{9}\selectfont \bfseries 0}}%
\put(116.2844,-15){\makebox(0,0){\fontsize{7.5}{9}\selectfont \bfseries 0}}%
\put(175.4128,-15){\makebox(0,0){\fontsize{7.5}{9}\selectfont \bfseries 0}}%
\put(256.1468,-15){\makebox(0,0){\fontsize{7.5}{9}\selectfont \bfseries 4}}%
\put(335.4128,-15){\makebox(0,0){\fontsize{7.5}{9}\selectfont \bfseries 6}}%
\put(403.9908,-15){\makebox(0,0){\fontsize{7.5}{9}\selectfont \bfseries 0}}%
\put(490.0459,-15){\makebox(0,0){\fontsize{7.5}{9}\selectfont \bfseries 1}}%
\put(630.2752,-15){\makebox(0,0){\fontsize{7.5}{9}\selectfont \bfseries 0}}%
\put(731.3761,-15){\makebox(0,0){\fontsize{7.5}{9}\selectfont \bfseries 0}}%
\put(824.7248,-15){\makebox(0,0){\fontsize{7.5}{9}\selectfont \bfseries 0}}%
\put(936.6972,-15){\makebox(0,0){\fontsize{7.5}{9}\selectfont \bfseries 0}}%
\put(-75.2688,-15){\makebox(0,0)[l]{\fontsize{6.2}{7}\selectfont\shortstack[l]{Intersecting\\triangle pairs\,$(\downarrow)$}}}%
\end{picture}}\\
\end{tabular}
\endgroup

\captionsetup{hypcap=false}

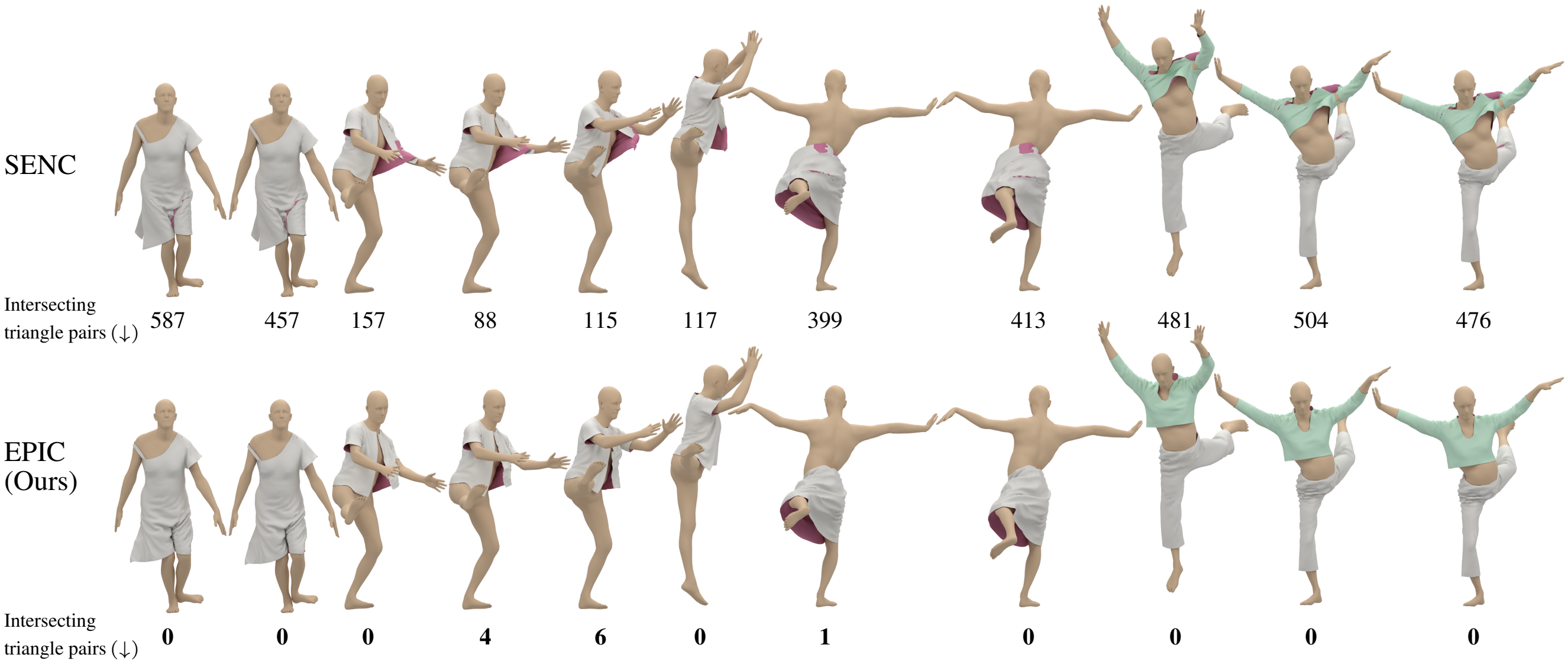
\captionof{figure}{Compared with SENC~\cite{liao2024senc}, a state-of-the-art method for self-collision handling in neural cloth simulation, \method (ours) substantially reduces cloth self-intersections. Numbers indicate intersecting triangle pairs; the inner side of the cloth is shown in pink.}
\label{fig:teaser}
\captionsetup{hypcap=true}
\end{strip}

\begin{abstract}
Self-intersections remain a major challenge in neural cloth simulation: a small crossing between cloth layers can grow into a tangle that persists for many frames. Existing methods provide weak corrections when crossings are small, yet separating the layers becomes ambiguous once a deep tangle forms. Classical simulators prevent crossings by responding to approaching layers, but a neural simulator can predict an intersecting state in a single step. Our insight is to bring this preventive principle into learning by addressing crossings while they are still shallow, when a small local correction can move the layers back to their original sides. We present \method, which combines a Minkowski-based loss that directly penalizes penetration between triangles with inserted, onset-targeted backpropagation through time (\ibptt), which propagates losses from early crossings through the preceding predictions to keep them from developing into persistent tangles. On the benchmark of SENC, a state-of-the-art self-supervised simulator, \method has about $\boldsymbol{40\times}$ fewer intersecting triangle pairs on a t-shirt and $\boldsymbol{10\times}$ fewer on a long skirt, and spends $\boldsymbol{8\times}$ fewer frames tangled on the long skirt. Its loss is $\boldsymbol{12}$--$\boldsymbol{63\times}$ faster to evaluate than SENC's penetration-volume loss, and its predictions more closely match simulated ground truth.
\end{abstract}

\section{Introduction}
\label{sec:intro}

Self-supervised neural cloth simulation offers an efficient way to animate garments without collecting expensive simulation data. By learning from physical energies, recent methods predict dynamic cloth behavior across body motions, material properties and garment shapes~\cite{santesteban2022snug,bertiche2022neural,grigorev2023hood}. Self-contact remains a major challenge: during a stride or an arm movement, nearby cloth layers can pass through one another. Since each prediction becomes the input to the next, a small crossing can grow into a persistent tangle and disrupt the subsequent animation (\cref{fig:filmstrip}).

Classical cloth simulators prevent crossings: collision detection and contact response keep cloth layers separated as they move~\cite{bridson2002robust,harmon2008robust,li2020incremental}, because once layers have crossed, it is difficult to determine how to move them back. Neural simulators cannot apply this directly, since a network can move two layers through each other within a single prediction.

Existing self-supervised approaches learn to separate cloth that already intersects. SENC~\cite{liao2024senc} penalizes the volume of penetrating regions identified by Global Intersection Analysis~\cite{baraff2003untangling}. ContourCraft~\cite{grigorev2024contourcraft} combines intersection-contour minimization with repulsion and dedicated graph connections. Both give a weak signal when a crossing is still small: the enclosed volume is tiny, and ContourCraft's repulsion acts only on layers that have not yet crossed, after which the contour loss acts along a contour that is still short. For example, the released SENC model produces 61 intersecting triangle pairs per frame on a t-shirt despite a low penetration-volume energy.
\begin{figure*}[t]
\centering
\includegraphics[width=\textwidth]{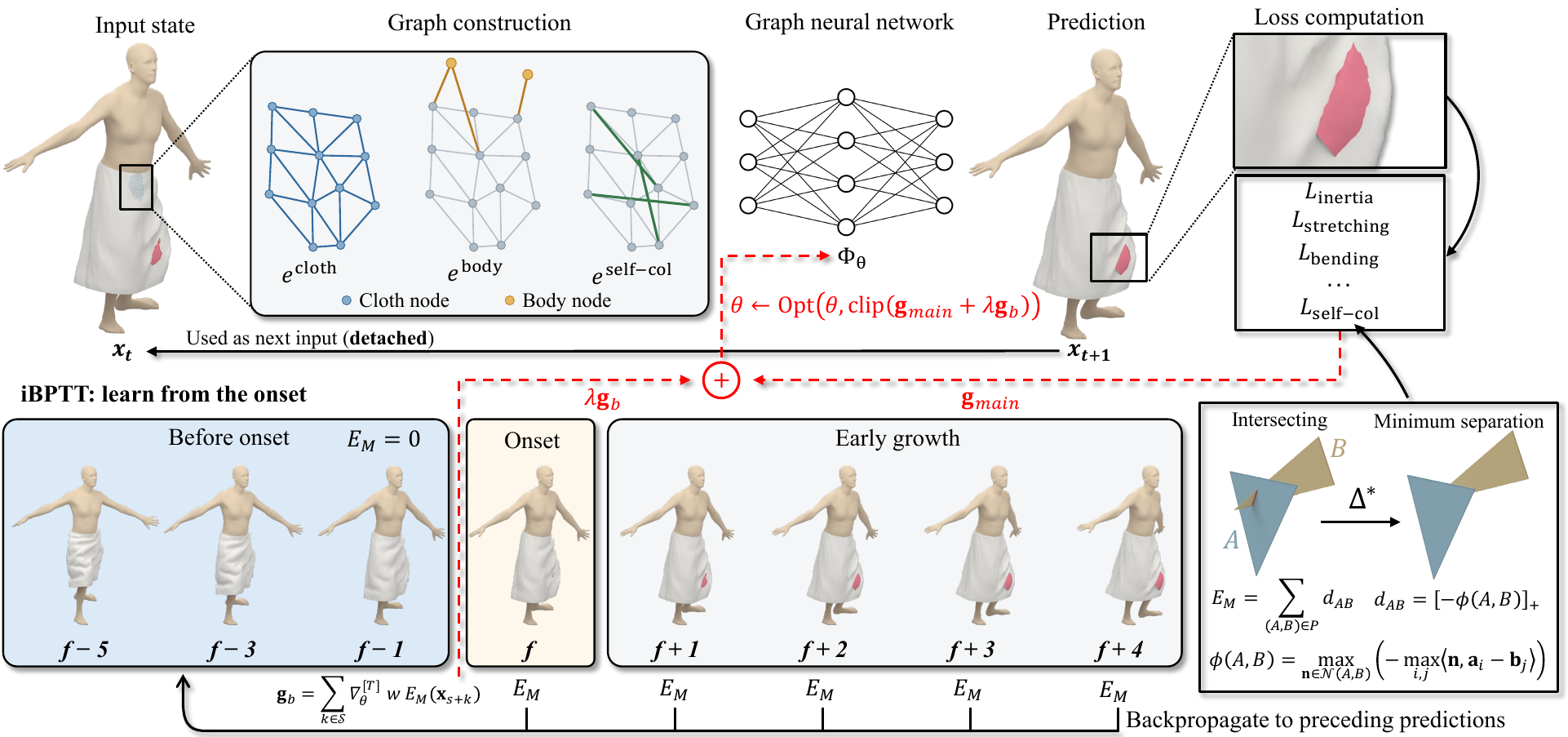}
\caption{\textbf{\method overview.} \textbf{Top:} a regular step. $\Phi_\theta$ predicts $\xx_{t+1}$ under the physical energies and $w\EM$ (\cref{eq:main_loss}); the next input is detached. \textbf{Right:} $\EM$ penalizes each intersecting non-adjacent pair by the length $d_{AB}$ of its minimum separating translation $\Delta^*$ (\cref{eq:phi,eq:em}). \textbf{Bottom:} \ibptt. From a state five frames before an onset $f$, $\EM$ on the early growth is backpropagated through up to $T=10$ predictions; every ten iterations, $\lambda\g_b$ is added to $\g_{\mathrm{main}}$ (\cref{eq:gb,eq:update}). Pink: inner side of the skirt.}
\label{fig:method}
\end{figure*}

Our insight is to address crossings while they are still small: when only a small part of a triangle has passed through another layer, moving it back is the shortest way to separate them. On crossings taken from simulator roll-outs, a penetration-depth penalty separates most of them at onset, where SENC's volume loss gives almost no signal, but becomes far less effective a few frames later (\cref{fig:mechanism}).

We present \method (\textbf{E}arly \textbf{P}revention of \textbf{I}ntersections in neural \textbf{C}loth simulation). We use a Minkowski-based penetration depth, a local term in static mesh untangling~\cite{minarcik2026untangling}, as the self-intersection loss. It measures how far two intersecting triangles must move apart to separate. The loss penalizes shallow crossings directly, even when they enclose almost no volume, works on open garments and runs efficiently on the GPU.
This loss alone, however, cannot reach the earlier predictions that led to a crossing, because regular training detaches each input state. We therefore introduce \emph{inserted, onset-targeted backpropagation through time} (\ibptt): short training roll-outs start a few frames before onsets found in the simulator's own roll-outs, and losses from the early growth of a crossing are backpropagated through the preceding steps, while local separation can still restore the original side. \ibptt does not aim to remove every onset, since layers can cross within a single prediction; it keeps onsets from developing into persistent tangles.

Relative to SENC, \method has about $\boldsymbol{40\times}$ fewer intersecting pairs on a t-shirt and $\boldsymbol{10\times}$ fewer on a long skirt. The long skirt spends $\boldsymbol{8\times}$ fewer frames tangled, and its longest tangle is $\boldsymbol{7\times}$ shorter. Its predictions also more closely match simulated ground truth.
Our main contributions are:
\begin{itemize}
\item \method, a method for self-supervised neural cloth simulation inspired by preventive contact handling. We show that a local penetration-depth penalty gives the correct separation direction at intersection onset, where volume-based losses give little signal, and that this correction loses its effect as the tangle ages. It applies to open garments, and its forward and backward evaluation is $\boldsymbol{12}$--$\boldsymbol{63}\times$ faster than SENC's penetration-volume loss.
\item \ibptt, an onset-targeted training scheme that inserts temporal gradients from early intersections into regular per-step training, updating the preceding predictions so that crossings stay small and short-lived instead of developing into persistent tangles.
\item Substantial improvements over state-of-the-art neural cloth simulators in exact intersection counts, tangle durations and accuracy (\cref{sec:exp}); these metrics reveal shallow intersections missed by the penetration-volume metric.
\end{itemize}

\section{Related Work}
\label{sec:related}

\paragraph{Learning garment dynamics.}
Early learning-based garment models predict deformation from body pose and shape using skinning and simulated training data~\cite{santesteban2019learning,patel2020tailornet,bertiche2021deepsd}. Self-supervised methods instead learn from physical energies: PBNS~\cite{bertiche2020pbns}, SNUG~\cite{santesteban2022snug} and NCS~\cite{bertiche2022neural} learn garment-specific models, while GenSim~\cite{tiwari2023gensim} and GarSim~\cite{tiwari2023garsim} explore alternative formulations. Graph neural simulators~\cite{sanchez2020learning,pfaff2020meshgraphnet} extend learning to meshes with varying connectivity. HOOD~\cite{grigorev2023hood} uses hierarchical message passing to learn garment dynamics across topologies, and SENC~\cite{liao2024senc} incorporates spatial self-collision edges and intersection supervision. Beyond garments, backpropagation through time~\cite{werbos1990bptt,williams1990efficient} underlies differentiable physics~\cite{hu2020difftaichi,li2022diffcloth} and learned solver corrections~\cite{um2020solver}. HOOD~\cite{grigorev2023hood} and SENC~\cite{liao2024senc} train on their own roll-outs but detach the state between steps, so an intersection loss affects only the current prediction. \ibptt differs from plain BPTT in where its windows start, at onsets found in the model's own roll-outs, and in which losses it propagates, only those of a crossing's early growth; it is inserted into detached per-step training rather than replacing it.

\paragraph{Contact and untangling in simulation.}
Classical cloth simulators detect potential crossings with broad-phase structures~\cite{ericson2004real} and continuous collision detection~\cite{wang2021large}, and resolve them with impulses and impact zones~\cite{provot1997collision,bridson2002robust,harmon2008robust} or barrier-based contact energies~\cite{li2020incremental,li2020codimensional,shi2023unified}. These solvers keep a valid state from becoming intersecting; \method brings this preventive principle to learning, while also handling the intersecting states that arise during neural training. Learned collision models replace geometric queries with neural contact fields between triangles~\cite{zesch2023ncf} or with collision detectors that guide optimization-based penetration handling~\cite{tan2021lcollision,tan2022npenetrate}; they serve a solver or optimizer rather than training a neural simulator. The concurrent NeDO~\cite{zhou2026nedo} learns the update of an iterative implicit solver; its intersection-free results rely on a classical collision filter at inference~\cite{chen2026dat}, which cuts back the displacements its network proposes wherever cloth would intersect. \method instead trains a one-shot simulator to avoid intersections, with no collision handling at inference, so that its roll-out stays end-to-end differentiable (\cref{sec:exp_nedo}). Existing intersections can be resolved through global intersection analysis~\cite{baraff2003untangling}, contour minimization~\cite{volino2006resolving}, volume-preserving impulses~\cite{sifakis2008globally}, or repulsion-based untangling~\cite{minarcik2026untangling}. In~\cite{minarcik2026untangling}, a local Minkowski-difference penalty complements a global shape energy for static repair, since local forces alone cannot resolve deep penetrations. In a roll-out, every crossing starts shallow; we show that there this penalty restores the original side. It needs no enclosed volume and thus applies to open cloth.

\paragraph{Collisions in learned cloth models.}
\label{sec:after_the_fact}
Cloth--body collisions are handled with signed-distance penalties~\cite{santesteban2021self,santesteban2022snug,grigorev2023hood} or collision layers~\cite{tan2022repulsive}, and multi-layer garments with layer ordering~\cite{bertiche2020pbns,santesteban2022ulnef} or vertex repulsion~\cite{lee2023clothcombo}. For self-contact, SENC~\cite{liao2024senc} penalizes the volume enclosed by intersection regions found via remeshing and Global Intersection Analysis~\cite{baraff2003untangling}, and ContourCraft~\cite{grigorev2024contourcraft} combines repulsion with a loss on intersection-contour length. Both signals vanish with the size of a shallow crossing, and SENC's intersection analysis runs on the CPU and is costly (\cref{sec:exp_cost}); \method instead uses a directly evaluated penetration-depth penalty. ClothTransformer~\cite{zhang2026clothtransformer}, supervised with simulated data, adds a differentiable continuous-collision-detection loss that pulls self-colliding vertices back to their positions just before contact, and a non-differentiable post-processor at inference. \method is self-supervised, also resolves states that already intersect, and uses no post-processing.

\section{Method}
\label{sec:method}

A garment has positions $\xx_t$, velocities $\vv_t$ and fixed faces $F$; $\mathcal B_t$ is the body mesh and $\Phi_\theta$ the simulator. The supplementary material collects the notation.
\method follows one principle: a crossing can be corrected reliably only near its onset. Per frame, this calls for a loss whose signal is strong and correctly directed at onset (\cref{sec:minkowski}). Across frames, it calls for gradients that reach the predictions preceding an onset, from the losses of its early growth only (\cref{sec:ibptt}). \Cref{fig:method} gives an overview.

\subsection{Preliminaries}
\label{sec:simulator}

We use the network of SENC~\cite{liao2024senc}, which builds on HOOD~\cite{grigorev2023hood}. A graph $\mathcal{G}_t$ connects cloth and body vertices through mesh, hierarchical and spatial edges; spatial edges also link non-adjacent cloth vertices within 2\,cm, so contacting layers exchange information. An encoder--processor--decoder network $f_\theta$ predicts vertex accelerations $\boldsymbol{\alpha}_t=f_\theta(\mathcal{G}_t)$ (see supplementary material). Free vertices advance by $\vv_{t+1}=\vv_t+\boldsymbol{\alpha}_t$ and $\xx_{t+1}=\xx_t+\vv_{t+1}$, with $\vv_t=\xx_t-\xx_{t-1}$; pinned vertices follow the body. We write this update as $\xx_{t+1}=\Phi_\theta(\xx_t,\xx_{t-1},\mathcal{B}_{t+1})$; applying it repeatedly produces a roll-out. Training uses SENC's physical energies without target cloth trajectories, $\Lphys=\mathcal{L}_{\mathrm{stretching}}+\mathcal{L}_{\mathrm{bending}}+\mathcal{L}_{\mathrm{inertia}}+\mathcal{L}_{\mathrm{gravity}}+\mathcal{L}_{\mathrm{collision}}+\mathcal{L}_{\mathrm{friction}}$, where $\mathcal{L}_{\mathrm{collision}}$ penalizes cloth--body penetration.

\subsection{Minkowski separation penalty}
\label{sec:minkowski}

For triangles $A$ and $B$ with vertices $\{\mathbf{a}_i\}_{i=1}^3$ and $\{\mathbf{b}_j\}_{j=1}^3$, the Minkowski difference is $A-B=\{\mathbf{a}-\mathbf{b}:\mathbf{a}\in A,\mathbf{b}\in B\}$. The triangles intersect exactly when $0\in A-B$. We use the Minkowski penalty of mesh untangling as per-frame supervision for a learned simulator. Following Minar\v{c}\'ik \etal~\cite[Sec.~3.2]{minarcik2026untangling}, define the support function and signed penetration measure
\begin{equation}
\begin{aligned}
h_{\nn}(A,B)&=\max_{i,j}\langle\nn,\mathbf{a}_i-\mathbf{b}_j\rangle,\\
\phi(A,B)&=\max_{\nn\in\mathcal{N}(A,B)}\bigl(-h_{\nn}(A,B)\bigr).
\end{aligned}
\label{eq:phi}
\end{equation}
$\mathcal{N}$ contains both orientations of the unit separating axes: two face normals and nine edge--edge cross products~\cite{ericson2004real}, omitting zero vectors. For a nondegenerate Minkowski difference, $\phi>0$ indicates separation, $\phi=0$ contact, and $-\phi>0$ the minimum translation depth when penetrating. Summing over triangle pairs $\mathcal{P}$ that share no vertex gives
\begin{equation}
\EM(\xx)=\sum_{(A,B)\in\mathcal{P}}[-\phi(A,B)]_+,
\label{eq:em}
\end{equation}
with $[z]_+=\max(0,z)$. A GPU uniform-grid spatial hash generates candidate pairs; a batched separating-axis test identifies overlaps, which are re-evaluated with autograd to differentiate the active axes.

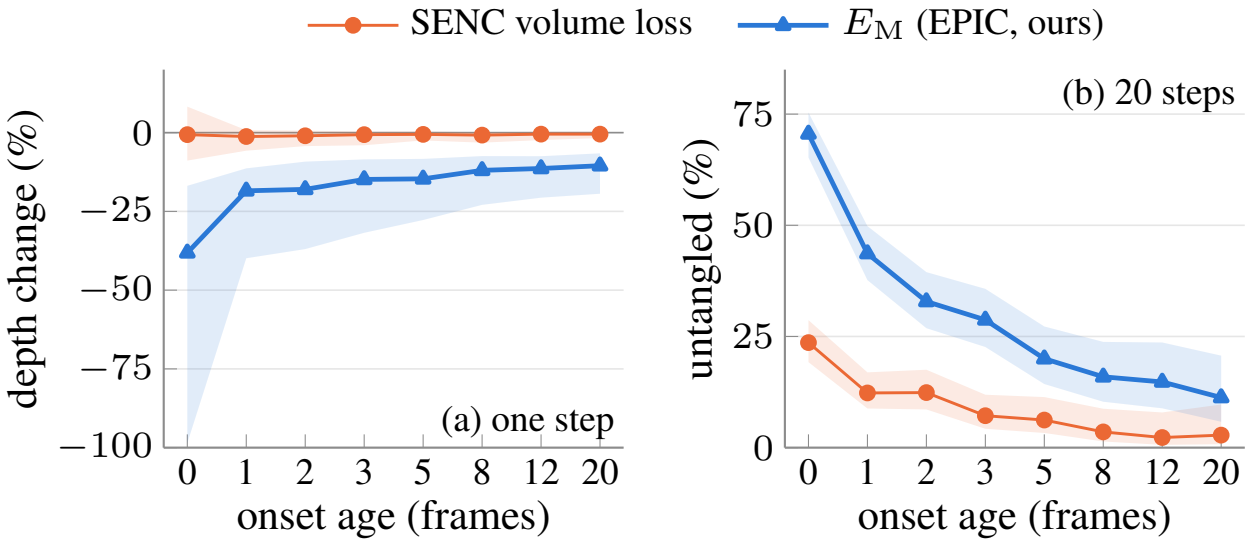
\begin{figure}[t]
\centering
\pgfplotstableread[col sep=comma,row sep=\\]{%
i,x,label,n,nb,senc_step,senc_step_q1,senc_step_q3,senc_down,senc_resolved,senc_wgrad,senc_succ,senc_succ_lo,senc_succ_hi,senc_s20,senc_s20_lo,senc_s20_hi,icontour_step,icontour_step_q1,icontour_step_q3,icontour_down,icontour_resolved,icontour_wgrad,icontour_succ,icontour_succ_lo,icontour_succ_hi,icontour_s20,icontour_s20_lo,icontour_s20_hi,ccraft_step,ccraft_step_q1,ccraft_step_q3,ccraft_down,ccraft_resolved,ccraft_wgrad,ccraft_succ,ccraft_succ_lo,ccraft_succ_hi,ccraft_s20,ccraft_s20_lo,ccraft_s20_hi,em_step,em_step_q1,em_step_q3,em_down,em_resolved,em_wgrad,em_succ,em_succ_lo,em_succ_hi,em_s20,em_s20_lo,em_s20_hi\\
0,0,0,616,309,-0.6353,-8.874,8.254,56.33,6.494,7.891,58.9,53.34,64.24,23.62,19.23,28.67,-1.88,-29.18,15.46,56.33,10.88,5.163e+05,41.75,36.38,47.31,29.45,24.64,34.76,-8.037,-42.96,0,66.4,14.29,171.4,53.72,48.15,59.2,50.81,45.26,56.34,-38.15,-98.58,-16.88,98.05,24.51,26.58,75.08,69.97,79.58,70.55,65.24,75.36\\
1,1,1,500,252,-1.23,-5.734,0.7908,66.4,1.2,14.24,48.02,41.92,54.17,12.3,8.803,16.93,-0.156,-9.499,6.579,51.6,2.8,7.696e+05,27.38,22.25,33.2,15.48,11.53,20.46,-0.1128,-8.304,4.282,52.4,2.6,9.756e+05,29.37,24.09,35.26,15.48,11.53,20.46,-18.47,-39.88,-11.34,98.8,8.2,44.51,51.98,45.83,58.08,43.65,37.67,49.82\\
2,2,2,423,210,-0.9992,-4.277,0.6476,67.61,1.891,20.02,41.43,34.98,48.19,12.38,8.591,17.52,0.2878,-6.563,5.507,46.81,2.837,9.177e+05,27.14,21.58,33.53,16.19,11.82,21.77,0.04212,-4.662,4.772,46.57,2.364,1.235e+06,28.1,22.45,34.53,14.76,10.6,20.19,-18.01,-36.97,-9.2,98.58,7.565,59.99,40.95,34.52,47.71,32.86,26.86,39.47\\
3,3,3,370,181,-0.6367,-4.006,0.3591,66.22,1.351,30.01,35.91,29.28,43.13,7.182,4.245,11.9,0.3812,-4.296,3.851,45.68,2.973,1.393e+06,19.89,14.73,26.3,13.26,9.075,18.97,0.02971,-3.716,3.66,46.49,2.973,1.856e+06,20.44,15.21,26.9,13.26,9.075,18.97,-14.85,-31.8,-8.485,99.73,6.216,72.71,34.25,27.73,41.43,28.73,22.63,35.71\\
4,5,5,299,145,-0.5557,-2.476,0.4202,66.22,2.007,44.06,27.59,20.96,35.37,6.207,3.299,11.37,-0.07754,-4.392,2.243,51.51,2.676,1.658e+06,16.55,11.38,23.45,11.03,6.907,17.17,-0.02775,-3.888,1.399,52.17,2.676,2.104e+06,16.55,11.38,23.45,11.03,6.907,17.17,-14.67,-27.74,-8.331,99.33,6.689,83.48,27.59,20.96,35.37,20,14.3,27.25\\
5,8,8,231,113,-0.7859,-3.182,0.08199,70.56,0.4329,52.15,24.78,17.74,33.48,3.54,1.385,8.75,0.4956,-2.347,3.09,41.99,0.4329,1.935e+06,8.85,4.878,15.53,5.31,2.456,11.1,0.3231,-2.145,2.613,43.29,0.4329,2.016e+06,11.5,6.848,18.69,5.31,2.456,11.1,-11.97,-22.93,-7.442,98.7,3.896,90.05,19.47,13.22,27.72,15.93,10.32,23.78\\
6,12,12,190,88,-0.4762,-2.356,0.3001,71.05,0.5263,44.29,14.77,8.841,23.65,2.273,0.6255,7.913,0.8094,-0.4977,3.035,33.16,0.5263,1.698e+06,9.091,4.679,16.93,2.273,0.6255,7.913,0.6564,-0.373,2.557,33.68,0.5263,1.797e+06,9.091,4.679,16.93,2.273,0.6255,7.913,-11.38,-20.65,-7.482,100,1.053,89.75,19.32,12.43,28.78,14.77,8.841,23.65\\
7,20,20,148,71,-0.4752,-1.728,0.3222,69.59,0.6757,51.51,12.68,6.814,22.37,2.817,0.7759,9.702,0.643,-0.836,2.622,37.16,0.6757,1.797e+06,5.634,2.212,13.61,1.408,0.2491,7.556,0.4636,-0.667,2.41,37.84,0.6757,2.182e+06,7.042,3.045,15.45,1.408,0.2491,7.556,-10.5,-19.4,-6.569,98.65,0.6757,89.51,12.68,6.814,22.37,11.27,5.821,20.69\\
}\EpicTabMech%
\pgfplotstableread[col sep=comma,row sep=\\]{%
i,senc_step,senc_succ,senc_s20,icontour_step,icontour_succ,icontour_s20,ccraft_step,ccraft_succ,ccraft_s20,em_step,em_succ,em_s20\\
0,-8.874,53.34,19.23,-29.18,36.38,24.64,-42.96,48.15,45.26,-98.58,69.97,65.24\\
1,-5.734,41.92,8.803,-9.499,22.25,11.53,-8.304,24.09,11.53,-39.88,45.83,37.67\\
2,-4.277,34.98,8.591,-6.563,21.58,11.82,-4.662,22.45,10.6,-36.97,34.52,26.86\\
3,-4.006,29.28,4.245,-4.296,14.73,9.075,-3.716,15.21,9.075,-31.8,27.73,22.63\\
4,-2.476,20.96,3.299,-4.392,11.38,6.907,-3.888,11.38,6.907,-27.74,20.96,14.3\\
5,-3.182,17.74,1.385,-2.347,4.878,2.456,-2.145,6.848,2.456,-22.93,13.22,10.32\\
6,-2.356,8.841,0.6255,-0.4977,4.679,0.6255,-0.373,4.679,0.6255,-20.65,12.43,8.841\\
7,-1.728,6.814,0.7759,-0.836,2.212,0.2491,-0.667,3.045,0.2491,-19.4,6.814,5.821\\
7,0.3222,22.37,9.702,2.622,13.61,7.556,2.41,15.45,7.556,-6.569,22.37,20.69\\
6,0.3001,23.65,7.913,3.035,16.93,7.913,2.557,16.93,7.913,-7.482,28.78,23.65\\
5,0.08199,33.48,8.75,3.09,15.53,11.1,2.613,18.69,11.1,-7.442,27.72,23.78\\
4,0.4202,35.37,11.37,2.243,23.45,17.17,1.399,23.45,17.17,-8.331,35.37,27.25\\
3,0.3591,43.13,11.9,3.851,26.3,18.97,3.66,26.9,18.97,-8.485,41.43,35.71\\
2,0.6476,48.19,17.52,5.507,33.53,21.77,4.772,34.53,20.19,-9.2,47.71,39.47\\
1,0.7908,54.17,16.93,6.579,33.2,20.46,4.282,35.26,20.46,-11.34,58.08,49.82\\
0,8.254,64.24,28.67,15.46,47.31,34.76,0,59.2,56.34,-16.88,79.58,75.36\\
}\EpicTabMechBand%
\pgfplotsset{
  mechaxis/.style={
    scale only axis, width=0.365\linewidth, height=0.3\linewidth, xmin=-0.4, xmax=7.4,
    xtick={0,1,2,3,4,5,6,7},
    label style={font=\footnotesize}, tick label style={font=\scriptsize},
    xlabel style={yshift=1pt, inner sep=0.5pt}, ylabel style={yshift=-2pt, inner sep=0.5pt},
    xticklabel style={yshift=1.5pt}, yticklabel style={xshift=1.5pt}, major tick length=2.5pt,
    axis line style={black!45}, tick style={black!45},
    axis x line*=bottom, axis y line*=left,
    ymajorgrids, grid style={black!10, line width=0.3pt},
    every axis plot/.append style={line join=round},
    unbounded coords=jump,
  },
}%
\providecommand{\mechcurve}[5]{%
  \addplot[draw=none, fill=#3, fill opacity=0.14, forget plot] table[x=i, y=#1_#2, col sep=comma] {\EpicTabMechBand} -- cycle;
  \addplot[#3, #4, mark=#5, mark size=1.3pt, mark options={solid, fill=#3}] table[x=i, y=#1_#2, col sep=comma] {\EpicTabMech};
}%
\begin{tikzpicture}
\begin{axis}[mechaxis, name=left,
  ymin=-100, ymax=20, ytick={-100,-75,-50,-25,0},
  xticklabels={0,1,2,3,5,8,12,20},
  xlabel={onset age (frames)}, ylabel={depth change (\%)},
  clip=false]
\draw[black!45, line width=0.3pt] (axis cs:-0.4,0) -- (axis cs:7.4,0);
\mechcurve{senc}{step}{sencorange}{line width=0.55pt}{*}
\mechcurve{em}{step}{epicblue}{line width=0.9pt}{triangle*}
\node[font=\scriptsize, anchor=south east, inner sep=1.5pt] at (axis cs:7.4,-100) {(a) one step};
\end{axis}
\begin{axis}[mechaxis, at={(left.south east)}, anchor=south west, xshift=0.128\linewidth,
  ymin=0, ymax=85, ytick={0,25,50,75},
  xticklabels={0,1,2,3,5,8,12,20},
  xlabel={onset age (frames)}, ylabel={untangled (\%)},
  legend to name=mechlegend,
  legend style={font=\scriptsize, draw=none, fill=none, outer sep=0pt, inner sep=0pt, legend columns=2,
                /tikz/every even column/.append style={column sep=6pt}},
  legend cell align=left]
\mechcurve{senc}{s20}{sencorange}{line width=0.55pt}{*}
\addlegendentry{SENC volume loss}
\mechcurve{em}{s20}{epicblue}{line width=0.9pt}{triangle*}
\addlegendentry{$\EM$ (\method, ours)}
\node[font=\scriptsize, anchor=north east, inner sep=1.5pt] at (axis cs:7.4,85) {(b) 20 steps};
\end{axis}
\path (left.north west) -- (current bounding box.east |- left.north west) node[midway, anchor=south, yshift=3pt, inner sep=0pt] {\pgfplotslegendfromname{mechlegend}};
\end{tikzpicture}%
\caption{\textbf{Each loss alone on intersecting roll-out states}, by frames since onset (no network or physical energies). $\EM$ reduces the separation depth of fresh crossings, where the volume loss barely changes it, and both become less effective as the tangle ages. (a) Change of summed separation depth after one 0.2\,mm gradient step (median, IQR). (b) Share of states free of intersections after 20 steps (95\% Wilson intervals).}
\label{fig:mechanism}
\end{figure}

\paragraph{Shallow crossings restore the original side.}
In static repair, local forces alone cannot resolve deep penetrations~\cite{minarcik2026untangling}. In a roll-out, however, a crossing begins from an intersection-free state. Along a layer normal, let $p$ and $q$ be the depths of a crossing triangle on the wrong and original sides, respectively. The separation depth along this axis is
\begin{equation}
d=\min(p,q)=
\begin{cases}
p,&p<q\quad\text{(restore)},\\
q,&p>q\quad\text{(complete crossing)}.
\end{cases}
\label{eq:shallow}
\end{equation}
At a shallow onset, $p\ll q$: this correction restores the original side and $\partial d/\partial p=1$, even as $p$ becomes small (\cref{fig:method}, right). This simple observation motivates depth-based supervision near onset; we test it on roll-out states below. Deep crossings can favor the opposite side; fully crossed triangles may no longer intersect at all. We therefore select training windows around intersection onset.

\paragraph{Static test at onset.}
We test this on roll-out states (\cref{fig:mechanism}). We collect 616 intersection onsets from roll-outs of HOOD, SENC and a model trained with $\EM$, and keep the states at the onset frame and up to 20 frames later while the garment remains intersecting. On each state we apply one loss alone, without the network or the physical energies, and move the vertices along its negative gradient in steps of at most 0.2\,mm. At the onset frame, one step along the gradient of $\EM$ lowers the summed separation depth in 98\% of the states, by a median of 38\%. One step along the gradient of SENC's penetration-volume loss (\cref{sec:after_the_fact}) lowers it in 56\%, with a median change of 0.6\%. Twenty steps remove all intersections in 71\% of the onset states with $\EM$ and in 24\% with the volume loss. Both rates fall as the tangle ages, to 11\% and 3\% after 20 frames, so the correction is most effective at onset.

\begin{figure*}[t]
\centering
\input{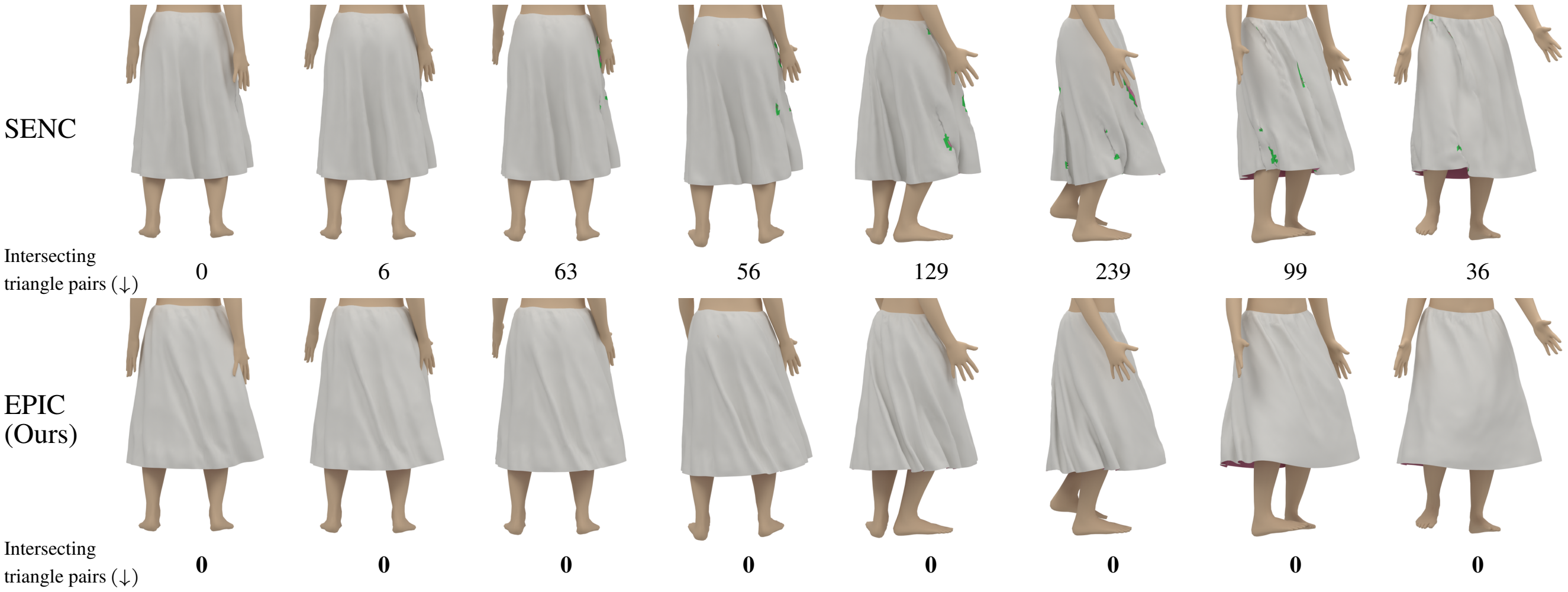}
\caption{\textbf{A crossing that stays.} One long-skirt motion (frames 276--324), seen from behind; green: triangles of intersecting pairs, numbers: their count. Once SENC's skirt crosses (frame 282), it stays intersected in every later frame shown, while \method's skirt has no intersection.}
\label{fig:filmstrip}
\end{figure*}

\subsection{Inserted, onset-targeted BPTT}
\label{sec:ibptt}
Backpropagating through randomly placed roll-outs would spend most windows on intersection-free frames and propagate losses of deep crossings, whose separation direction is unreliable. \ibptt instead chooses where a window starts and which losses it propagates.

\paragraph{Onset states.}
Let $c_t$ count intersecting non-adjacent triangle pairs at frame $t$, excluding rest-mesh intersections. Define onset frames and a buffer of preceding states as
\begin{equation}
\begin{aligned}
\mathcal{O}&=\{f:c_f>0,\ c_{f-1}=c_{f-2}=c_{f-3}=0\},\\
\mathcal{D}&=\{(\xx_{f-m},\vv_{f-m};f-m):f\in\mathcal{O}\}.
\end{aligned}
\label{eq:onsets}
\end{equation}
The offset is $m=5$ frames. Each entry retains its garment and body-motion context. We collect these states from gradient-free roll-outs. An inserted roll-out samples a start $s$ uniformly from $\mathcal{D}$ and advances the current model for at most $K=20$ steps; \cref{sec:training} specifies the insertion and refresh schedule.

\paragraph{Early loss sources.}
Write $c_k=c(\xx_{s+k})$ for the new roll-out. The first active step and stopping indices are
\begin{equation}
\begin{aligned}
k_0&=\min\{k:c_k>0\},\\
k_P&=\min\{k:c_k>P\},\\
k_G&=\min\{k\ge k_0+G-1:c_k>0\},\\
\mathcal{S}&=\{k:1\le k\le\min(K,k_G),\ k<k_P,\ c_k>0\}.
\end{aligned}
\label{eq:sources}
\end{equation}
Empty minima are $+\infty$. With $G=5$ and $P=100$, sources cover the first growth window and stop before a large intersection, where the depth direction is no longer reliable (\cref{sec:minkowski}); if the window ends on an inactive frame, the next active frame ends the roll-out. Sources with zero $\EM$ contribute no gradient. We recompute these indices from the current roll-out.

\paragraph{Temporal gradient.}
Each source backpropagates through at most $T=10$ simulation steps~\cite{werbos1990bptt,williams1990efficient}:
\begin{equation}
\g_b=\sum_{k\in\mathcal{S}}\nabla_\theta^{[T]}\,w\,\EM(\xx_{s+k}).
\label{eq:gb}
\end{equation}
Here $\nabla_\theta^{[T]}$ detaches the state before the last $\min(T,k)$ transitions. This gradient updates the predictions leading to the crossing. Only $\EM$ supplies this gradient; physical losses remain in the regular loop. We compute $\g_b$ with an adjoint sweep that recomputes the forward steps.

\subsection{Training}
\label{sec:training}

\paragraph{Regular and inserted gradients.}
Stage~1 trains with $\Lphys$ for 120k iterations. Stage~2 trains for 70k iterations using roll-outs of up to five predictions. Each prediction treats its input state as constant during differentiation and supplies a regular optimizer update:
\begin{equation}
\begin{aligned}
\mathcal{L}_{\mathrm{main},t}&=\Lphys+\mathcal{L}_{\mathrm{self\text{-}col}},\\
\mathcal{L}_{\mathrm{self\text{-}col}}&=w\,\EM(\xx_{t+1}),\\
\g_{\mathrm{main}}&=\nabla_\theta\mathcal{L}_{\mathrm{main},t},\qquad w=10.
\end{aligned}
\label{eq:main_loss}
\end{equation}
Every $N=10$ stage-2 iterations, we compute $\g_b$ from an onset-centered roll-out using \cref{eq:gb}. It enters the first regular optimizer update of that iteration, before clipping:
\begin{equation}
\theta\leftarrow\mathrm{Opt}\bigl(\theta,\mathrm{clip}(\g_{\mathrm{main}}+\lambda\g_b)\bigr).
\label{eq:update}
\end{equation}
Subsequent updates use $\g_b=0$. We calibrate $\lambda=0.0917$ once so that the median $\|\lambda\g_b\|$ matches the median $\|\g_{\mathrm{main}}\|$ on an $\EM$-trained stage-2 checkpoint. Feature normalization statistics are frozen during inserted roll-outs.

\paragraph{Onset-buffer refresh.}
Starting at stage-2 iteration 500, we refresh $\mathcal{D}$ every 1000 iterations with 32 gradient-free roll-outs of 128 frames. The refreshed states track onsets produced by the current model. \cref{alg:ibptt} summarizes stage~2; an empty buffer or source set yields no inserted gradient.
$\mathbf{z}$ denotes a cloth state with its motion and material context, $\mathcal{W}$ an inserted roll-out, and $R_u\le5$ the regular roll-out length at iteration $u$. \textbf{Step} applies $\Phi_\theta$ (\cref{sec:simulator}); \textbf{Sources} and \textbf{BPTT} implement \cref{eq:sources,eq:gb}.

\begin{algorithm}[t]
\caption{Stage-2 training with \method (from pretrained $\theta$)}
\label{alg:ibptt}
\small
\algtext*{EndFor}
\begin{algorithmic}[1]
\State $\mathcal{D}\gets\emptyset$
\For{$u=1,\ldots,70000$}
  \State \textbf{if} $u\bmod1000=500$: $\mathcal{D}\gets$ \textbf{CollectOnsets}$(\theta,32,128)$
  \State $\g_b\gets0$; \textbf{if} $u\bmod N=0$ \textbf{and} $\mathcal{D}\ne\emptyset$:
  \State \hspace{\algorithmicindent}$\mathbf{z}_s\sim\mathcal{D}$;\; $\mathcal{W}\gets$ \textbf{Rollout}$(\theta,\mathbf{z}_s,K,G,P)$
  \State \hspace{\algorithmicindent}$\g_b\gets$ \textbf{BPTT}$\bigl(w\EM,\textbf{Sources}(\mathcal{W},G,P),T\bigr)$
  \State $\mathbf{z}\gets$ \textbf{SampleTrainingState}()
  \For{$r=1,\ldots,R_u$}
    \State $\mathbf{z}'\gets$ \textbf{Step}$(\theta,\mathrm{detach}(\mathbf{z}))$
    \State $\g_{\mathrm{main}}\gets\nabla_\theta(\Lphys+w\EM)(\mathbf{z}')$
    \State $\theta\gets\mathrm{Opt}(\theta,\mathrm{clip}(\g_{\mathrm{main}}+\lambda\g_b))$;\; $\mathbf{z}\gets\mathbf{z}'$;\; $\g_b\gets0$
  \EndFor
\EndFor
\end{algorithmic}
\end{algorithm}

\section{Experiments}
\label{sec:exp}
\begin{figure*}[t]
\centering
\input{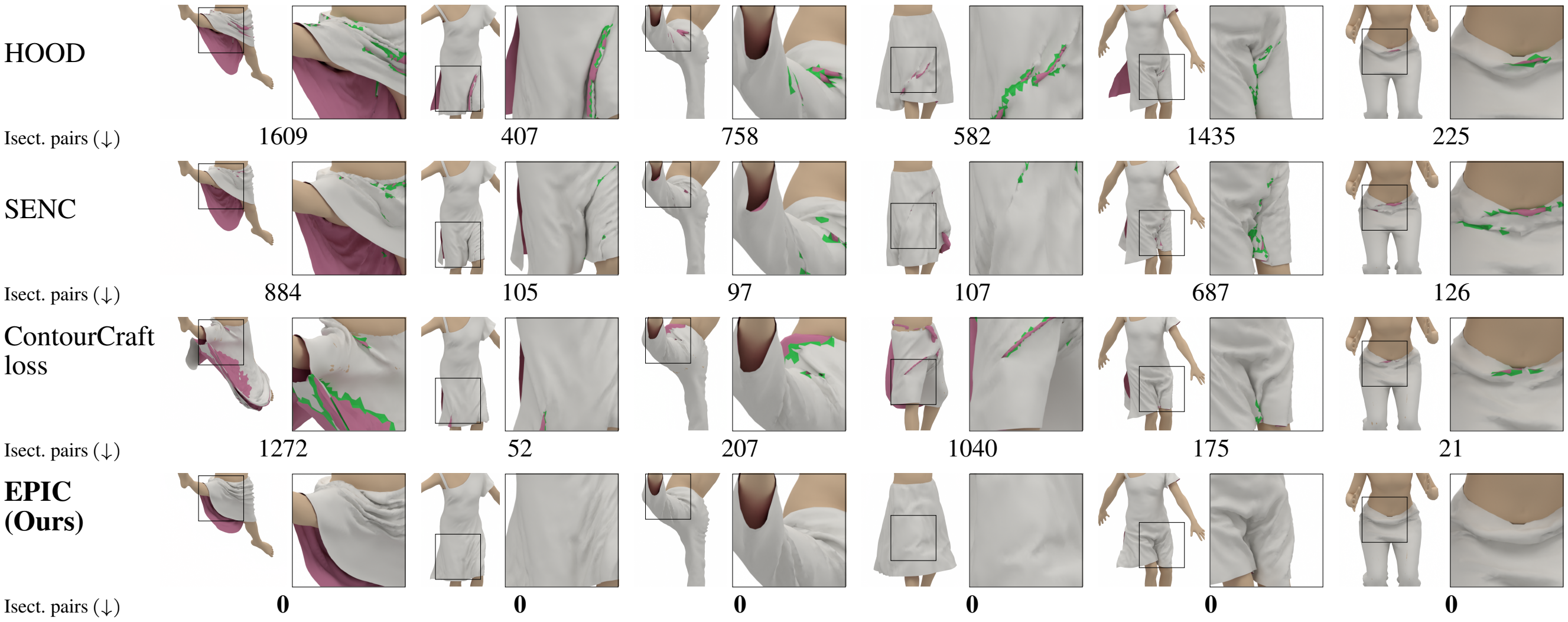}
\caption{\textbf{Main comparison across garments and motions.} Full view and $2.5\times$ close-up of the boxed region. All baselines leave crossed folds or panels folded through the cloth, while \method has no intersection in every case. Green: triangles of intersecting pairs; pink: inner cloth surface; numbers: intersecting pairs of the whole garment ($\downarrow$).}
\label{fig:qualitative}
\end{figure*}

\begin{table*}[t]
\centering
\setlength{\tabcolsep}{3pt}
\footnotesize
\resizebox{\textwidth}{!}{%
\begin{tabular}{@{}l ccccc ccccc ccccc@{}}
\toprule
& \multicolumn{5}{c}{t-shirt} & \multicolumn{5}{c}{long skirt} & \multicolumn{5}{c}{dress} \\
\cmidrule(lr){2-6}\cmidrule(lr){7-11}\cmidrule(l){12-16}
Method & $\mathcal{L}\,(\times10^{-3})$ & \%(0.1) & \%(0.01) & pairs/fr. & \%fr.$>0$
       & $\mathcal{L}\,(\times10^{-3})$ & \%(0.1) & \%(0.01) & pairs/fr. & \%fr.$>0$
       & $\mathcal{L}\,(\times10^{-3})$ & \%(0.1) & \%(0.01) & pairs/fr. & \%fr.$>0$ \\
\midrule
HOOD~\cite{grigorev2023hood}$^\dagger$
 & 37.4 & 9.78 & 38.5 & 159 & 85.8 & 17.7 & 4.12 & 16.1 & 51.0 & 32.2 & 13.0 & 3.31 & 18.2 & 38.8 & 45.5 \\
SENC~\cite{liao2024senc}$^\dagger$
 & 2.12 & \textbf{0.00} & 5.36 & 61.2 & 88.3 & 3.03 & 0.52 & 5.44 & 24.8 & 50.6 & 1.78 & 0.08 & 3.62 & 14.8 & 62.8 \\
\ccloss
 & 27.9 & 8.51 & 10.6 & 19.7 & 29.0 & 2110 & 70.0 & 73.6 & 591 & 81.6 & 351 & 11.6 & 15.0 & 212 & 25.4 \\
\method (ours)
 & \textbf{0.0244} & \textbf{0.00} & \textbf{0.00} & \textbf{1.48} & \textbf{15.2} & \textbf{1.87} & \textbf{0.25} & \textbf{2.68} & \textbf{2.31} & \textbf{6.4} & \textbf{0.416} & \textbf{0.02} & \textbf{0.51} & \textbf{0.526} & \textbf{5.5} \\
\bottomrule
\end{tabular}}
\caption{\textbf{Self-intersections} on SENC's four held-out sequences. \method has the fewest intersections on every garment. SENC's low $\mathcal{L}$ on the t-shirt hides many shallow intersections, which the exact pair count reveals. $\mathcal{L}$, \%(0.1), \%(0.01): penetration-volume energy and frames with $\mathcal{L}$ above 0.1/0.01, as in SENC; pairs/fr.: exact intersecting pairs per frame; \%fr.$>0$: frames with any pair. Mean over five checkpoints; $^\dagger$released model. Ranges and additional garments are in the supplementary material.}
\label{tab:main}
\end{table*}

\subsection{Setup}
\label{sec:exp_setup}

\paragraph{Training.}
All methods use the SENC network, physical energies, material randomization, original training data and schedule~\cite{liao2024senc}. Stage~1 trains for 120k steps without a self-intersection loss. Stage~2 starts from these weights and trains for 70k steps with the self-intersection loss. Training details are in the supplementary material.

\paragraph{Baselines.}
\emph{SENC}~\cite{liao2024senc} is SENC's released model, trained on the same data with the same schedule. Its self-intersection loss is the enclosed-volume energy with weight $3\cdot10^{4}$.
\emph{\ccloss (SENC backbone)} evaluates ContourCraft's repulsion and intersection-contour objectives~\cite{grigorev2024contourcraft} on the same backbone. It starts from the shared stage-1 weights and trains for 70k steps with the loss weights of ContourCraft's final training stage. It isolates the contact objective: ContourCraft's additional graph edges and inference fail-safe are not used. Additional details are in the supplementary material.

\paragraph{Evaluation protocol.}
We follow the evaluation protocol introduced by SENC~\cite{liao2024senc}: four held-out AMASS~\cite{mahmood2019amass} sequences (01\_01, 07\_02, 104\_54, 55\_27; 2175 frames), the t-shirt and the long skirt, default material parameters and no wind force. We add the dress, a loose garment with a long free hem, and include the released HOOD model~\cite{grigorev2023hood}, which has no self-intersection objective. We additionally study a hard case: the long skirt on sequence 05\_08, a jump followed by a \emph{tuck}, a fold that passes through the cloth after the landing, and a still phase in which the hem can jitter. Accuracy is measured as the mean vertex distance to simulated ground truth on the ten validation sequences of SENC's dataset, which come with simulated cloth trajectories.

\begin{figure*}[t]
\centering
\input{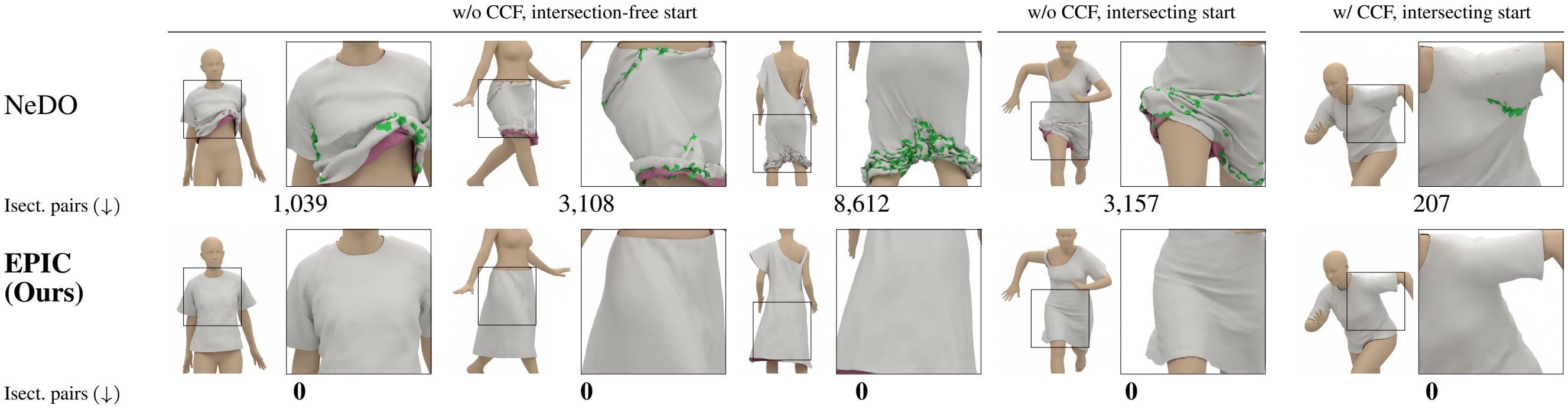}
\caption{\textbf{Comparison with NeDO~\cite{zhou2026nedo}.} Full view and close-up of the boxed region. Left: from an intersection-free initial state, NeDO without its classical collision filter (CCF) at inference, which truncates the solver iterates, leaves the garment crumpled and heavily self-intersecting, while \method has no intersection with a single network prediction per frame. Middle: from an intersecting initial state, NeDO without the CCF turns the 29 initial pairs into thousands. Right: from an intersecting initial state, NeDO with the CCF (its full method) keeps the intersections for the whole sequence. \method resolves the initial intersections in both cases. Green: triangles of intersecting pairs; numbers: intersecting pairs of the whole garment ($\downarrow$).}
\label{fig:nedo}
\end{figure*}

\input{fig/pairs_plot}
\paragraph{Metrics and reporting.}
$\mathcal{L}$ is the penetration-volume energy introduced by SENC~\cite{liao2024senc}: the volume enclosed by intersecting regions of the garment, which are found with Global Intersection Analysis~\cite{baraff2003untangling}. We report it scaled by 100, as in SENC. \%(0.1) and \%(0.01), also introduced by SENC, are the percentages of frames with $\mathcal{L}$ above 0.1 and 0.01. Because $\mathcal{L}$ is SENC's training loss and underweights thin intersections, we also count the intersecting non-adjacent triangle pairs per frame exactly with CGAL~\cite{cgal}. This count is independent of all the losses compared. A \emph{tangle event} is a run of consecutive frames with more than 20 intersecting pairs; we report the number of events, their mean and maximum duration, and the number of frames inside events. We report means over five stage-2 checkpoints (50k-70k) of \method, its ablation and the \ccloss, with three roll-outs each; SENC and HOOD are single released checkpoints, averaged over three roll-outs. 

\subsection{Self-intersections}
\label{sec:exp_main}

\method achieves the lowest intersection counts and penetration-volume energy in the baseline comparison on all three garments (\cref{tab:main}). On the t-shirt, \method has $1.48$ intersecting pairs per frame against $61.2$ for SENC, about $40\times$ fewer, and only 15\% of its frames contain any intersection, against 88\%. SENC's $\mathcal{L}$ is low on the t-shirt although almost every frame intersects. Its intersections are many and shallow, the regime in which an enclosed-volume loss gives little signal (\cref{sec:after_the_fact}). On the long skirt, \method has about $10\times$ fewer intersecting pairs ($2.31$ vs.\ $24.8$) and intersections in 6\% of the frames instead of 51\%. On the dress, it has about $28\times$ fewer pairs ($0.526$ vs.\ $14.8$) and intersections in 5.5\% of the frames instead of 63\%. \method also lowers $\mathcal{L}$ on every garment: by almost two orders of magnitude on the t-shirt, 38\% on the long skirt and $4\times$ on the dress.
On the long skirt, the \ccloss exceeds $\mathcal{L}>0.1$ in 70\% of frames: a single tangle occupies most of sequences 01\_01 and 55\_27 at every checkpoint (see below).

\begin{table}[t]
\centering
\small
\setlength{\tabcolsep}{3.5pt}
\begin{tabular}{@{}lccc@{}}
\toprule
 & SENC & \ccloss & \method \\
\midrule
\multicolumn{4}{@{}l}{\emph{Per sequence:} $\mathcal{L}\,(\times10^{-3})$ (pairs per frame)} \\
01\_01  & 3.61 (44.8) & 3640 (947) & \textbf{3.51} (\textbf{3.12}) \\
07\_02  & 2.47 (35.1) & 67.1 (28.1) & \textbf{1.08} (\textbf{1.73}) \\
104\_54 & 23.0 (109)  & 102 (93.4) & \textbf{14.1} (\textbf{38.3}) \\
55\_27  & 1.78 (8.56) & 1530 (466) & \textbf{0.42} (\textbf{0.13}) \\
\midrule
\multicolumn{4}{@{}l}{\emph{Tangle events} ($>20$ pairs)\emph{;} durations in frames} \\
Events / roll-out & 75.3 & 20.7 & \textbf{16.0} \\
Mean duration & 5.7 & 83.6 & \textbf{3.1} \\
Max duration & 97 & 930 & \textbf{14} \\
Frames in events & 429 & 1645 & \textbf{50} \\
\bottomrule
\end{tabular}
\caption{\textbf{Long skirt per sequence and tangle events.} \method has fewer intersecting pairs than SENC on every sequence, and its tangles stay short; the \ccloss's tangles last far longer. Events and frames in events are per roll-out; max: longest event. Mean over five checkpoints (ranges in the supplementary material).}
\label{tab:perseq}\label{tab:tangles}
\end{table}

\begin{table}[t]
\centering
\small
\setlength{\tabcolsep}{3pt}
\begin{tabular}{@{}lccc@{}}
\toprule
 & SENC & \ccloss & \method \\
\midrule
hem acc.\ when still {\scriptsize (mm/fr.$^2$)} & 0.67 & 7.21 & \textbf{0.59} \\
tuck peak $\mathcal{L}$ & \textbf{1.51} & 3.65 & 2.08 \\
tuck frames $\mathcal{L}>0.1$ & \textbf{21.0} & 38.1 & 25.9 \\
tuck max.\ pairs & 276 & 1395 & \textbf{242} \\
\midrule
val.\ distance (mm) & 52.1 & 55.3 & \textbf{48.2} \\
\bottomrule
\end{tabular}
\caption{\textbf{Hard case and accuracy.} Top: long skirt on 05\_08; hem acc.: median over the still frames of the mean hem-vertex acceleration $\|\xx_{t+1}-2\xx_t+\xx_{t-1}\|$ (jitter). \method has fewer pairs at the tuck peak but a higher peak $\mathcal{L}$, as the tuck crosses deeply in one step. Bottom: mean vertex distance to simulated ground truth, lowest for \method.}
\label{tab:hard}
\end{table}

\begin{table*}[t]
\centering\footnotesize\setlength{\tabcolsep}{3pt}
\renewcommand{\arraystretch}{0.94}
\resizebox{\textwidth}{!}{%
\begin{tabular}{@{}lcccccccccccc@{}}
\toprule
& \multicolumn{2}{c}{T-shirt} & \multicolumn{6}{c}{Long skirt} & \multicolumn{3}{c}{05\_08 tuck} & Val. \\
\cmidrule(lr){2-3}\cmidrule(lr){4-9}\cmidrule(lr){10-12}\cmidrule(l){13-13}
Arm & pairs/fr. & \%fr.$>0$ & $\mathcal L\!\times\!10^{-3}$ & pairs/fr. & \%fr.$>0$ & event fr. & max dur. & 07\_02 $\mathcal L\!\times\!10^{-3}$ & peak $\mathcal L$ & fr.$>0.1$ & max pairs & dist. (mm) \\
\midrule
w/o \ibptt & 1.57 & 15.9 & 7.49 & 3.81 & 8.6 & 81 & 46 \rr{13}{112} & 1.58 & 3.22 & \textbf{25.2} & 287 & \textbf{47.3} \\
\method & \textbf{1.48} & \textbf{15.2} & \textbf{1.87} & \textbf{2.31} & \textbf{6.4} & \textbf{50} & \textbf{14} \rr{11}{16} & \textbf{1.08} & \textbf{2.08} & 25.9 & \textbf{242} & 48.2 \\
\bottomrule\end{tabular}}
\caption{\textbf{Ablation study.} \ibptt removes the long tangles left by $\EM$ alone on the long skirt; on the t-shirt, the two are comparable. Brackets: range across checkpoints; event fr.: frames per roll-out in events ($>20$ pairs).}
\label{tab:ablation}
\end{table*}

\begin{figure}[t]
\centering
\input{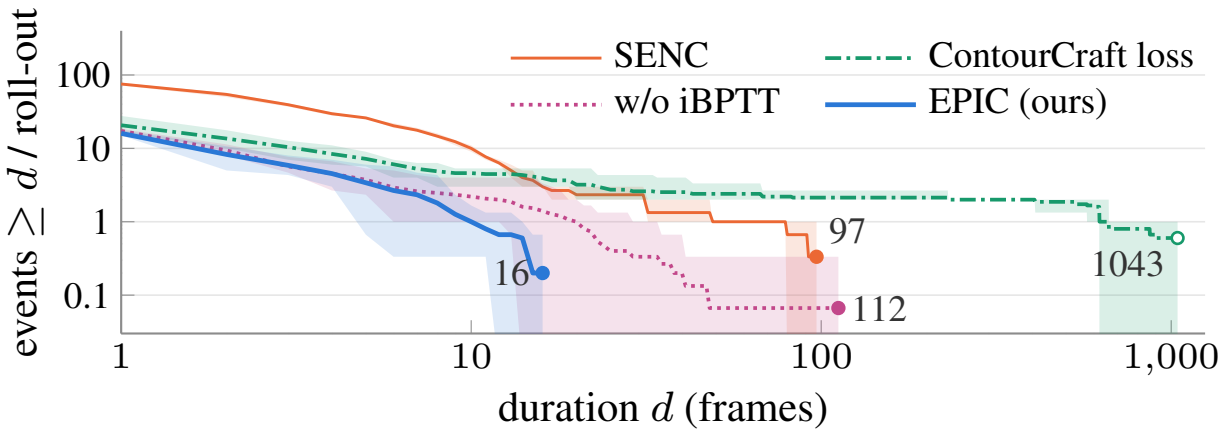}
\caption{\textbf{Tangle durations on the long skirt.} Events ($>20$ pairs) per roll-out lasting at least $d$ frames. \method's tangles end within a few frames, while the other methods have a long tail. Bands: range over checkpoints (SENC: over roll-outs); dots: longest event (hollow: still ongoing at the sequence end).}
\label{fig:survival}
\end{figure}

\paragraph{Tangles.}
\method has fewer intersecting pairs than SENC on every long-skirt sequence, by $2.8\times$ (104\_54, the hardest for both) to $66\times$ (55\_27; \cref{tab:perseq}). Intersection duration measures whether local crossings develop into persistent tangles (\cref{tab:tangles}, \cref{fig:pairs}, \cref{fig:survival}). With SENC, an intersection that grows past 20 pairs lasts 5.7 frames on average and up to 97 frames, and the skirt spends 429 frames per roll-out inside such events. With \method, events last 3.1 frames on average and at most 16 frames at any checkpoint (see supplementary material), and the skirt spends 50 frames per roll-out inside them, $8\times$ fewer. \cref{fig:survival} shows the whole distribution of event durations: per roll-out, 10.0 of SENC's events last at least 10 frames, against 1.0 for \method. The \ccloss starts about as many events as \method (20.7 vs.\ 16.0 per roll-out), but 2.4 of them per roll-out last at least 50 frames, and the longest are still present when the sequence ends. \cref{fig:pairs} shows the pattern on one roll-out: SENC's skirt stays intersected for long stretches, while \method's intersections are brief spikes that disappear within a few frames. \cref{fig:filmstrip} follows one such event through time.

\subsection{Hard case and physical accuracy}
\label{sec:exp_hard}

\cref{tab:hard} reports the 05\_08 sequence and the accuracy against simulated ground truth. The tuck exposes a limitation of local contact supervision: a fold builds up over about ten frames after the landing and then crosses deeply in a single step, beyond the shallow-crossing regime of \cref{sec:minkowski}. \method has fewer intersecting pairs at the tuck's peak (242 vs.\ 276), but a higher peak $\mathcal{L}$ (2.08 vs.\ 1.51) and slightly more frames above $\mathcal{L}>0.1$ (25.9 vs.\ 21.0); we discuss this limitation in \cref{sec:conclusion}.
Against simulated ground truth, \method reduces the mean vertex error from SENC's 52.1\,mm to 48.2\,mm. The physical energies remain at a similar level. Better contact handling therefore comes with improved motion accuracy.

\subsection{Comparison with NeDO}
\label{sec:exp_nedo}
\begin{table}[t]
\centering
\small
\setlength{\tabcolsep}{2.6pt}
\begin{tabular}{@{}lc cc cc cc@{}}
\toprule
 & & \multicolumn{2}{c}{t-shirt} & \multicolumn{2}{c}{long skirt} & \multicolumn{2}{c}{dress} \\
\cmidrule(lr){3-4}\cmidrule(lr){5-6}\cmidrule(l){7-8}
Method & CCF & pairs & \%fr. & pairs & \%fr. & pairs & \%fr. \\
\midrule
NeDO~\cite{zhou2026nedo} & \checkmark & 23.3 & 69.9 & 9.64 & 52.8 & 7.95 & 51.5 \\
NeDO, one-ring & \checkmark & 6.00$^{*}$ & \textbf{2.9} & \textbf{0} & \textbf{0} & 0.840$^{*}$ & \textbf{2.9} \\
NeDO w/o CCF & -- & 580 & 96.9 & 11812 & 95.7 & 10488 & 92.5 \\
\method (ours) & -- & \textbf{1.48} & 15.2 & 2.31 & 6.4 & \textbf{0.526} & 5.5 \\
\bottomrule
\end{tabular}
\caption{\textbf{Comparison with NeDO} on the protocol of \cref{tab:main}: exact intersecting pairs per frame and percentage of frames with any pair. \emph{CCF}: classical collision filter at inference (collision detection and truncation of every solver iterate). NeDO: released model, default configuration, time step $1/300$\,s, one roll-out; \emph{one-ring}: contact setting of its garment examples. $^{*}$All pairs are inherited from the intersecting initial state of 104\_54. \method: time step $1/30$\,s, mean over five checkpoints.}
\label{tab:nedo}
\end{table}

The concurrent NeDO~\cite{zhou2026nedo} is a learned iterative solver: a small network proposes the updates that minimize the energy of an implicit time step of $1/300$\,s. \textbf{Its intersection-free results rely on a classical collision filter (CCF) at inference, Divide and Truncate (DAT)~\cite{chen2026dat}, which cuts back the displacements its network proposes wherever cloth would intersect.} We run its released model with its default configuration on our protocol, with the same garments, initial states, body motion and material (\cref{tab:nedo}; details in the supplementary material). With the filter, NeDO's remaining intersections are local fold-overs that its default contact detection skips; with the one-ring contact setting of its garment examples and an intersection-free initial state, NeDO with the filter creates no new intersection.

\textbf{This guarantee is enforced geometrically rather than learned.} NeDO's network is itself trained to handle contact, through a contact energy and without the filter~\cite{zhou2026nedo}, while \method has no such filter at all. To compare what the two networks have learned, we therefore switch the filter off, so that neither method uses classical collision handling. Even then NeDO does more than predict: in each of its ten steps per frame it detects the contacting vertex--triangle and edge--edge pairs and feeds the gradient of their contact energy to the network over 30 solver iterations, whereas \method makes a single network prediction per frame, no contact forces and no correction. In this setting NeDO leaves about $580$, $11800$ and $10500$ intersecting pairs per frame on the t-shirt, the long skirt and the dress, hundreds to thousands of times more than \method, and more than 92\% of the frames intersect; the garments also crumple and ride up the body.

The filter also only preserves the state it is given: on sequence 104\_54, whose initial state intersects (207 pairs on the t-shirt, 29 on the dress), NeDO with the filter intersects in every frame, with 246 and 29 pairs per frame on average, whereas \method removes them within the first frames (0.1 pairs per frame on the t-shirt over the sequence). Without the filter, the 29 initial pairs of the dress instead grow to thousands within 60 frames. \Cref{fig:nedo} shows the three settings: NeDO without the filter from an intersection-free and from an intersecting initial state, and the full method from an intersecting initial state. Early prevention is thus learned by the simulator itself and remains effective where a filter-based guarantee does not apply. This follows the question raised by SENC~\cite{liao2024senc}: can a network learn by itself to keep cloth from self-intersecting, without classical explicit collision handling at inference? Because a roll-out of \method consists of one network prediction per frame, with no collision filtering in between, the entire roll-out remains end-to-end differentiable, a property that \ibptt already uses during training.

\begin{figure}[t]
\centering
\begingroup
\newcommand{\ablabel}[1]{\makebox[.13\linewidth][l]{\footnotesize #1}}
\begin{tabular}{@{}l@{}c@{\hspace{2pt}}c@{\hspace{2pt}}c@{\hspace{2pt}}c@{}}
\ablabel{\shortstack[l]{w/o\\\ibptt}} & \raisebox{-0.5\height}{\includegraphics[width=.205\linewidth]{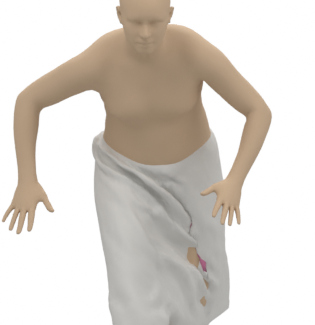}} & \raisebox{-0.5\height}{\includegraphics[width=.205\linewidth]{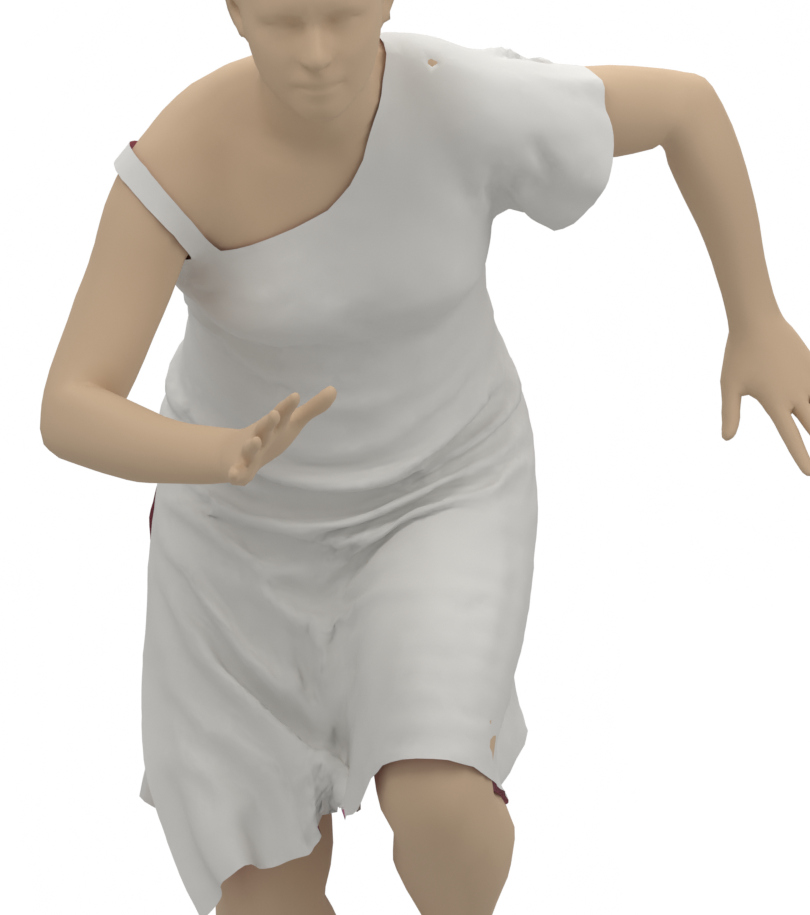}} & \raisebox{-0.5\height}{\includegraphics[width=.205\linewidth]{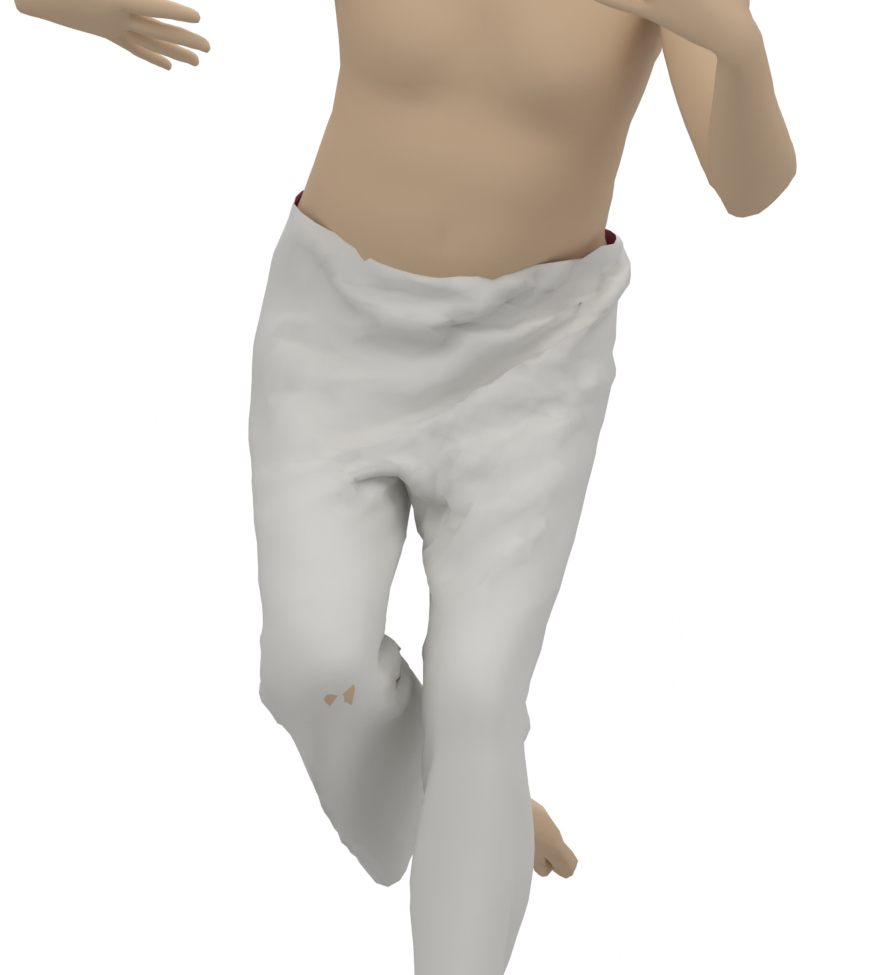}} & \raisebox{-0.5\height}{\includegraphics[width=.205\linewidth]{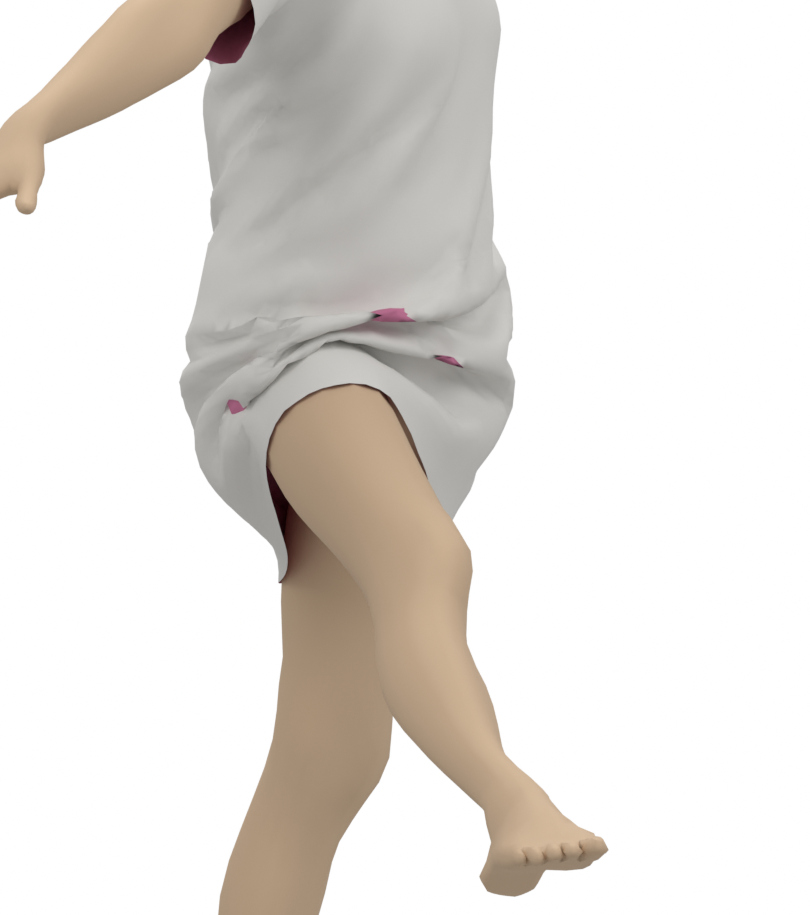}} \\
\ablabel{\shortstack[l]{\tiny Intersecting\\\tiny pairs\,$(\downarrow)$}} & {\scriptsize 135} & {\scriptsize 61} & {\scriptsize 39} & {\scriptsize 140} \\[3pt]
\ablabel{\shortstack[l]{\method\\(ours)}} & \raisebox{-0.5\height}{\includegraphics[width=.205\linewidth]{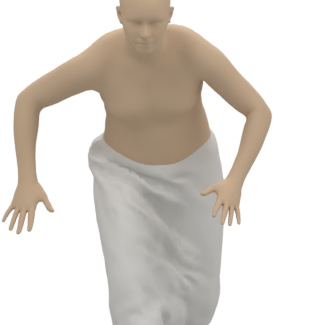}} & \raisebox{-0.5\height}{\includegraphics[width=.205\linewidth]{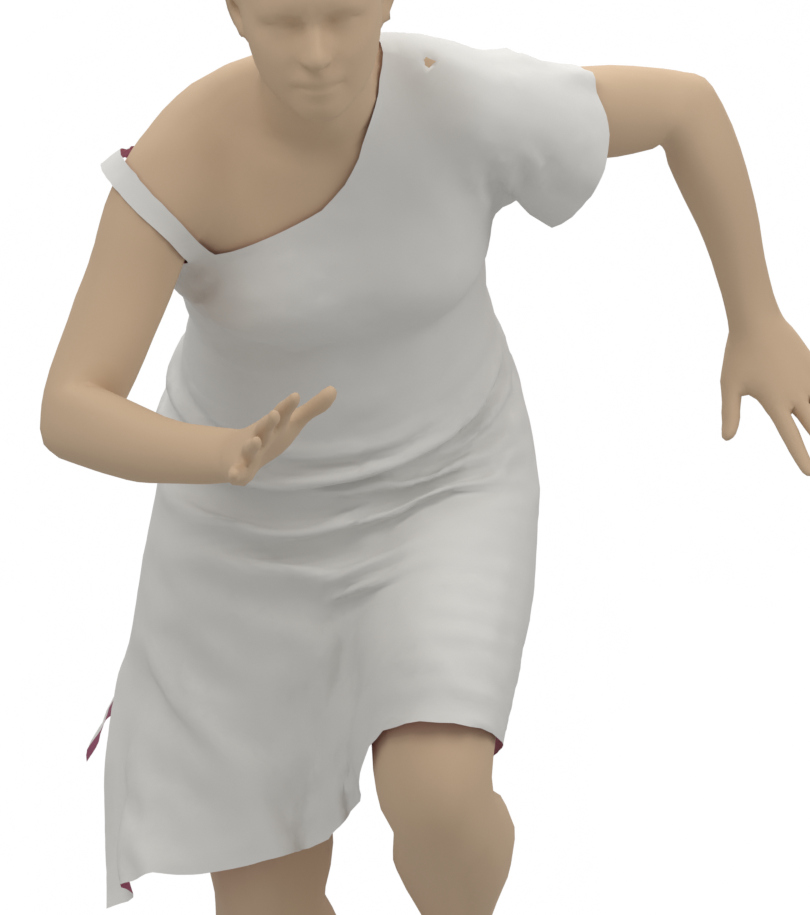}} & \raisebox{-0.5\height}{\includegraphics[width=.205\linewidth]{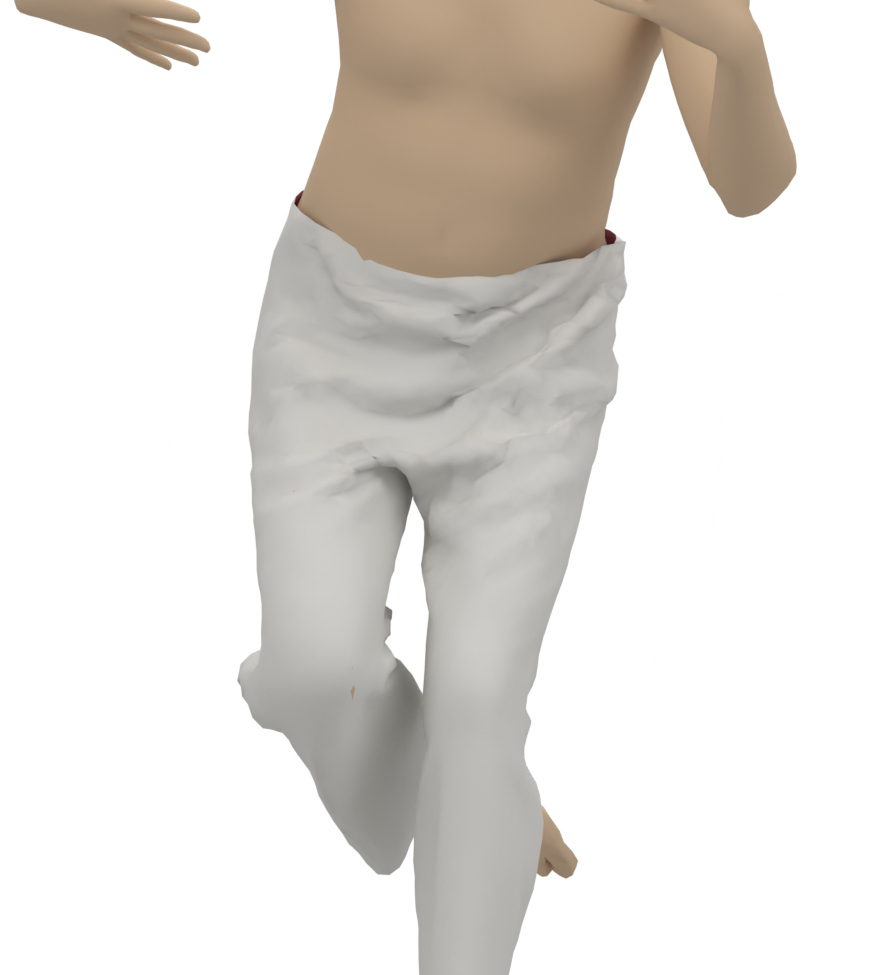}} & \raisebox{-0.5\height}{\includegraphics[width=.205\linewidth]{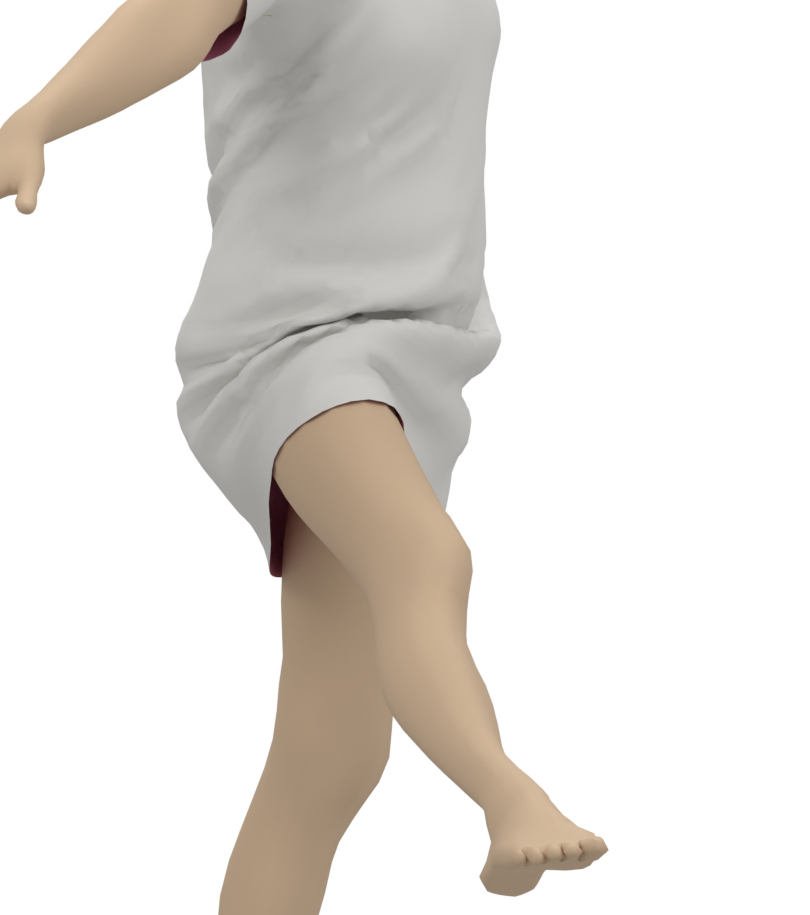}} \\
\ablabel{\shortstack[l]{\tiny Intersecting\\\tiny pairs\,$(\downarrow)$}} & {\scriptsize\bfseries 0} & {\scriptsize\bfseries 0} & {\scriptsize\bfseries 0} & {\scriptsize\bfseries 0} \\[3pt]
\end{tabular}
\endgroup

\caption{\textbf{Ablation at 70k.} Without \ibptt, the model leaves crossed folds; \method is intersection-free in the same frames. Long skirt, split dress, pants and hooded tight dress; pink: inner surface.}
\label{fig:ablation}
\end{figure}

\subsection{ Computational cost}
\label{sec:exp_cost}
The Minkowski loss is $12$--$63\times$ faster to evaluate than SENC's penetration-volume loss (forward and backward; see supplementary material). Stage~2 of \method, including \ibptt, takes 11.9\,h on one GPU, against 15.4\,h with SENC's loss (see supplementary material).

\subsection{Qualitative results}
\label{sec:exp_qual}

\cref{fig:teaser} compares SENC and \method on various garments through motion. \method substantially reduces self-intersections. In \cref{fig:qualitative}, all displayed baselines self-intersect while \method is intersection-free. The close-ups expose crossed folds and folded-through panels absent from \method's prediction. Additional results are in the supplement.

\subsection{Ablation study}
\label{sec:ablation}
\Cref{tab:ablation} isolates \ibptt from the Minkowski loss. \ibptt targets the growth of crossings into persistent tangles rather than their onset, and its effect appears where $\EM$ alone still produces tangles. On the long skirt, both arms start a similar number of events (17.3 and 16.0 per roll-out), but fewer of them persist with \ibptt (\cref{fig:survival}): events lasting at least 10 frames drop from 2.2 to 1.0 per roll-out, and the longest event shortens from 46 to 14 frames on average over checkpoints (at most 16 frames at any checkpoint, versus up to 112 without \ibptt). $\mathcal L$ is $4\times$ lower, and the 07\_02 energy and the tuck peak are also lower. On the t-shirt, the two arms are comparable, as are tuck duration and validation distance. During training, onset frequency is unchanged (1.5--2.1 per roll-out, versus 1.70 for $\EM$), consistent with this role. \Cref{fig:ablation} shows selected crossed folds absent from \method. Additional details are in the supplementary material.

\section{Conclusion}
\label{sec:conclusion}

We presented \method, a self-supervised neural cloth simulator inspired by how classical simulators prevent cloth layers from crossing. \method addresses intersections while they are still small, using a Minkowski-based loss and training focused on the moments when crossings begin, so that they do not develop into persistent tangles. On the evaluation protocol introduced by SENC, it produces $10$--$40\times$ fewer intersecting triangle pairs than SENC and substantially shorter tangles. It also improves agreement with simulated ground truth without additional inference cost.

\paragraph{Limitations and future work.}
\method does not guarantee intersection-free motion. A fold can cross deeply in a single frame, leaving little opportunity for an early correction. The tuck in sequence 05\_08 illustrates this case: \method has a higher peak penetration-volume energy than SENC. Handling such deep crossings needs a signal that tells which side each layer belongs to after the layers have passed through each other. Generalized winding numbers~\cite{jacobson2013winding,Barill:FW:2018} estimate inside and outside on open meshes without closing the boundary, so a winding-number-based loss may complement the local Minkowski penalty for deep crossings.

{
    \small
    \bibliographystyle{ieeenat_fullname}
    \bibliography{refs}
}

\clearpage
\appendix
\setcounter{section}{0}\setcounter{table}{0}\setcounter{figure}{0}\setcounter{equation}{0}
\renewcommand{\thesection}{S\arabic{section}}
\renewcommand{\thetable}{S\arabic{table}}
\renewcommand{\thefigure}{S\arabic{figure}}
\renewcommand{\theequation}{S\arabic{equation}}
\renewcommand{\theHsection}{S\arabic{section}}
\renewcommand{\theHtable}{S\arabic{table}}
\renewcommand{\theHfigure}{S\arabic{figure}}
\renewcommand{\theHequation}{S\arabic{equation}}
\renewcommand{\topfraction}{0.95}\renewcommand{\dbltopfraction}{0.95}\renewcommand{\bottomfraction}{0.6}
\renewcommand{\textfraction}{0.05}\renewcommand{\floatpagefraction}{0.75}\renewcommand{\dblfloatpagefraction}{0.75}
\setcounter{topnumber}{4}\setcounter{dbltopnumber}{3}\setcounter{totalnumber}{6}
\twocolumn[{%
\begin{center}
\Large\textbf{\thetitle}\\[0.5em]
Supplementary Material
\end{center}
\vspace{0.5em}
\centering
\footnotesize
\setlength{\tabcolsep}{6pt}
\renewcommand{\arraystretch}{0.95}
\begin{tabular}{@{}lp{0.78\textwidth}@{}}
\toprule
Symbol & Definition \\
\midrule
\multicolumn{2}{@{}l}{\textit{Simulation and objectives}} \\
$\xx_t,\vv_t,F$ & Garment vertex positions, frame-based velocities $\vv_t=\xx_t-\xx_{t-1}$, and fixed triangle faces. \\
$\mathcal{B}_t$ & Body mesh at frame $t$. \\
$\Phi_\theta,\theta$ & One-step simulator and its learnable parameters. \\
$\mathcal{G}_t,f_\theta,\boldsymbol{\alpha}_t$ & Cloth--body input graph, graph network, and predicted per-vertex accelerations (\cref{sec:suppl_backbone}). \\
$u$ & Stage-2 training iteration, containing up to five regular optimizer updates. \\
$\mathbf{z},\mathcal{W},R_u$ & Start state with motion context, inserted roll-out, and regular roll-out length at iteration $u$. \\
$\Lphys$ & Sum of stretching, bending, inertia, gravity, body collision and friction energies. \\
$\EM, w$ & Minkowski separation penalty~\cite{minarcik2026untangling} and its weight ($w=10$); $\mathcal{L}_{\mathrm{self\text{-}col}}=w\EM$. \\
$\mathcal{L}_{\mathrm{main},t}$ & Regular per-step objective, $\Lphys+w\EM(\xx_{t+1})$. \\
\midrule
\multicolumn{2}{@{}l}{\textit{Contact geometry}} \\
$A,B;\ \mathbf{a}_i,\mathbf{b}_j$ & Triangles and their vertices, $i,j\in\{1,2,3\}$; $\mathcal{P}$: triangle pairs sharing no vertex. \\
$A-B$ & Minkowski difference, $\{\mathbf{a}-\mathbf{b}:\mathbf{a}\in A,\mathbf{b}\in B\}$. \\
$\mathcal{N}(A,B),\nn,h_{\nn}$ & Unit separating axes in both orientations, an individual axis, and the support function of $A-B$ along $\nn$. \\
$\phi(A,B)$ & Signed penetration measure; $-\phi$ is the minimum translation depth when $\phi<0$. \\
$p,q,d$ & Depths on the wrong and original sides along a layer normal, and $d=\min(p,q)$. \\
\midrule
\multicolumn{2}{@{}l}{\textit{Onset selection and temporal training}} \\
$t,f,s,k$ & Global frame, onset frame, window start frame and relative roll-out step (frame $s+k$). \\
$c_t;\ c_k$ & Intersecting pair count at frame $t$; locally, the count at $s+k$ (rest-mesh intersections excluded). \\
$\mathcal{O},\mathcal{D}$ & Set of onset frames and buffer of preceding states with their motion context. \\
$m,N,K$ & Start offset before onset ($5$ frames), insertion interval ($10$ iterations), maximum inserted roll-out length ($20$). \\
$G,P$ & Early-growth window ($5$ steps) and intersection-pair cap ($100$). \\
$k_0,k_P,k_G$ & First active step; first step exceeding $P$ pairs; first active step at or after $k_0+G-1$. \\
$\mathcal{S}$ & Selected loss-source steps of the current inserted roll-out. \\
$T,\nabla_\theta^{[T]}$ & Truncation horizon ($10$ steps) and gradient through at most $T$ transitions per source. \\
$\g_{\mathrm{main}},\g_b,\lambda$ & Regular per-step gradient, inserted temporal gradient, and its scale ($\lambda=0.0917$). \\
$\mathrm{clip},\mathrm{Opt}$ & Gradient clipping and optimizer update. \\
\bottomrule
\end{tabular}
\captionof{table}{Notation used in the main paper.}
\label{tab:symbols}
\vspace{1.5em}
}]
\label{sec:suppl_notation}

\section{Hyperparameters and training details}
\label{sec:suppl_hparams}

\paragraph{Optimization.}
Roll-outs have up to five steps, the batch size is 1, and the learning rate is $5\cdot10^{-5}$ with 100 warm-up steps and a decay by $0.5$ every 50k optimizer steps. The rest mesh of the open shirt already contains intersecting triangles, so, for every method, this garment is excluded from the self-intersection loss during training; the intersection counts in our figures exclude these rest-mesh pairs.

\begin{table}[h]
\centering
\footnotesize
\begin{tabular}{@{}llp{0.62\linewidth}@{}}
\toprule
Symbol & Value & Meaning \\
\midrule
$w$ & 10 & weight of $\EM$ in the regular loss \\
-- & 1000 & steps between onset-buffer refreshes (first at 500) \\
-- & $32\times128$ & roll-outs $\times$ frames per refresh \\
-- & 3 & clean frames required before an onset \\
$m$ & 5 & start offset before the onset (frames) \\
$N$ & 10 & steps between inserted gradients \\
$K$ & 20 & maximum length of an inserted roll-out \\
$G$ & 5 & window of source steps after the first active step \\
$P$ & 100 & pair cap: steps above it end the roll-out \\
$T$ & 10 & truncation of BPTT per source (steps) \\
$\lambda$ & 0.0917 & scale of the inserted gradient \\
\bottomrule
\end{tabular}
\caption{\ibptt hyperparameters used in all experiments.}
\label{tab:suppl_hparams}
\end{table}

\paragraph{Choice of $\lambda$.}
$\lambda$ was set once, before training, so that the inserted gradient matches the regular one in magnitude. Starting from a stage-2 checkpoint trained with $\EM$ alone (60k steps), we ran 1000 steps with $\lambda=0$ and an inserted gradient at every step. The median norm of the inserted gradient was 43.34 and that of the regular gradient 3.976, hence $\lambda=3.976/43.34=0.0917$. Over stage~2, the onset buffer was refreshed 70 times and held about 48 starts on average, and 6901 inserted roll-outs were drawn.

\paragraph{Data flow.}
Inserted roll-outs use their own random-number streams and a separate data loader with a look-ahead of $K$ frames, so the samples drawn by the regular loop are the same as without \ibptt. All forward passes of \ibptt run with the normalization statistics frozen.

\section{Backbone message passing}
\label{sec:suppl_backbone}
We use the network of SENC~\cite{liao2024senc}, which builds on HOOD~\cite{grigorev2023hood}. Node features include velocity, normal, vertex type and material parameters; edge features encode relative positions and distances; body motion and the time step condition the prediction. Encoders map these features to node latents $\mathbf{h}_i$ and edge latents $\mathbf{e}_{ij}^{\tau}$, where $\tau$ denotes the edge type. Each hierarchical message-passing block updates edges and aggregates their messages at nodes,
\begin{equation}
\begin{aligned}
\mathbf{e}_{ij}^{\tau\prime}
&\leftarrow\psi_e^\tau(\mathbf{e}_{ij}^\tau,\mathbf{h}_i,\mathbf{h}_j),\\
\mathbf{h}_i'&\leftarrow\psi_v\!\left(\mathbf{h}_i,
\left\{\sum_{j\in\mathcal{J}_\tau(i)}\mathbf{e}_{ij}^{\tau\prime}\right\}_{\tau}\right),
\end{aligned}
\label{eq:message_passing}
\end{equation}
where $\mathcal{J}_\tau(i)$ contains the neighbors of type $\tau$, and $\psi_e^\tau,\psi_v$ are multilayer perceptrons. A decoder maps the final cloth-node latents to vertex accelerations $\boldsymbol{\alpha}_t$; we denote this encoder--processor--decoder network by $f_\theta$.

\section{ContourCraft-loss baseline}
\label{sec:suppl_ccraft}
The baseline replaces SENC's self-intersection energy by ContourCraft's repulsion and intersection-contour losses, ported from the public implementation of ContourCraft~\cite{grigorev2024contourcraft}, with its stage-2 settings: repulsion weight $2\cdot10^{6}$ (correspondence distance 1\,cm, margin 3\,mm, cubic penalty), intersection-contour weight $10^{7}$, translational part of the contour gradient only. As in ContourCraft, close node--face pairs are classified by a contour analysis of the input state, pairs inside or on a contour are excluded from repulsion, the contour loss is active only when such pairs exist, and the first roll-out step is skipped. Mesh topology and the overlap test used by $\EM$ replace ContourCraft's CUDA candidate-pair kernels (intersection counts agree on eight tangled test meshes), and connected components are computed with SciPy instead of cuGraph. Learning rate and roll-out lengths follow our schedule. ContourCraft's additional input edges and inference fail-safe are not used, since the comparison isolates the training objective on a fixed network.

\section{Computational cost}
\label{sec:suppl_cost}
\begin{table}[t]
\centering
\small
\setlength{\tabcolsep}{4pt}
\begin{tabular}{@{}llccc@{}}
\toprule
Mesh & State & SENC energy & $\EM$ & speed-up \\
\midrule
dress (24k faces)   & rest    & 243\,ms & 3.9\,ms & $63\times$ \\
                    & tangled & 281\,ms & 5.6\,ms & $50\times$ \\
t-shirt (8.7k faces)& rest    & 49\,ms  & 2.6\,ms & $19\times$ \\
                    & tangled & 69\,ms  & 5.7\,ms & $12\times$ \\
\bottomrule
\end{tabular}
\caption{\textbf{Cost of one loss evaluation} (forward and backward, float32, same GPU). SENC's topology is precomputed, as in training.}
\label{tab:cost}
\end{table}

\begin{table}[t]
\centering
\small
\begin{tabular}{@{}lcc@{}}
\toprule
 & SENC & \method \\
\midrule
\multicolumn{3}{@{}l}{\emph{seconds per training iteration}} \\
step 0 (roll-out 1) & 0.21 & 0.37 \\
step 30k (roll-out 5) & 0.90 & 0.65 \\
step 60k (roll-out 5) & 0.90 & 0.68 \\
\midrule
stage 2 (70k steps) & 15.4\,h & 11.9\,h \\
\bottomrule
\end{tabular}
\caption{\textbf{Stage-2 training time} on one NVIDIA RTX PRO 6000 Blackwell GPU. \method's iteration time includes the inserted gradients and buffer refreshes of \ibptt.}
\label{tab:train_time}
\end{table}

\Cref{tab:cost} compares the cost of one evaluation of the self-intersection loss, forward and backward, in the same process on the same GPU; SENC's topology is precomputed, as in training. $\EM$ is $12$--$63\times$ faster, and its cost barely depends on whether the garment is tangled.

We timed stage~2 of SENC and \method on one NVIDIA RTX PRO 6000 Blackwell GPU, with 2000 training iterations of each at steps 0, 30k and 60k from the same checkpoints (\cref{tab:train_time}). Stage~2 takes 15.4\,h with SENC's loss and 11.9\,h with \method, 23\% less. At roll-out length 5, an iteration takes 0.90\,s with SENC's loss, of which SENC's energy, evaluated on the CPU, takes about half. With \method it takes 0.65--0.68\,s, including the inserted gradients of \ibptt. At inference, \method uses the same network evaluation as SENC and incurs no additional cost.

\section{Additional visual comparisons}
\label{sec:suppl_visual}

\begin{figure*}[t]
\centering
\begingroup
\setlength{\tabcolsep}{0pt}
\renewcommand{\arraystretch}{0.95}
\begin{tabular}{@{}lcccccccccc@{}}
 & \makebox[0.0888\textwidth]{\footnotesize Long skirt} & \makebox[0.0888\textwidth]{\footnotesize Open shirt} & \makebox[0.0888\textwidth]{\footnotesize Split dress} & \makebox[0.0888\textwidth]{\footnotesize Long skirt} & \makebox[0.0888\textwidth]{\footnotesize Open shirt} & \makebox[0.0888\textwidth]{\footnotesize Split dress} & \makebox[0.0888\textwidth]{\footnotesize Pants} & \makebox[0.0888\textwidth]{\footnotesize Long sleeve} & \makebox[0.0888\textwidth]{\footnotesize Split dress} & \makebox[0.0888\textwidth]{\footnotesize Pants}\\[3pt]
\makebox[0.112\textwidth][l]{\small HOOD} & \raisebox{-0.5\height}{\includegraphics[width=0.0818\textwidth,height=0.16\textwidth,keepaspectratio]{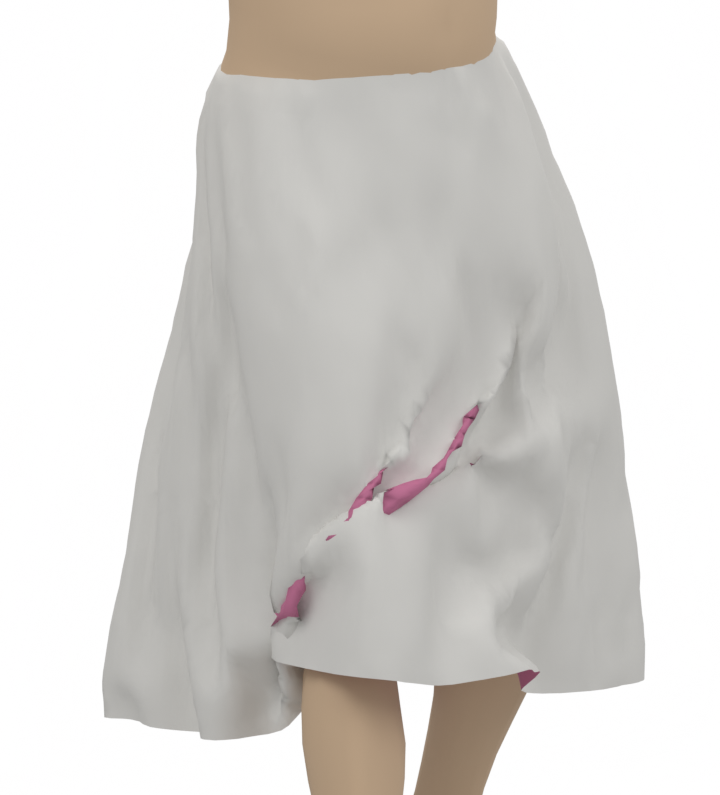}} & \raisebox{-0.5\height}{\includegraphics[width=0.0818\textwidth,height=0.16\textwidth,keepaspectratio]{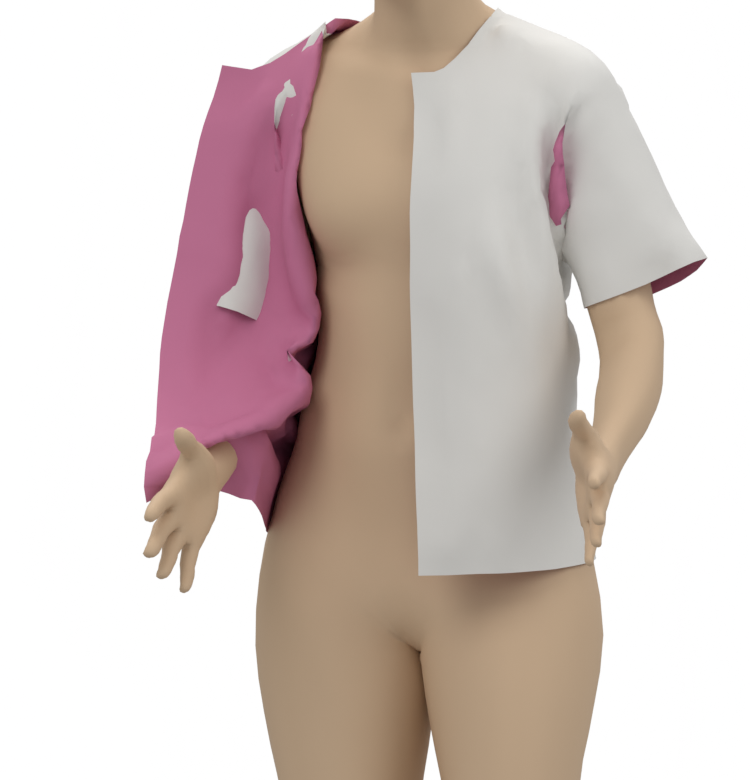}} & \raisebox{-0.5\height}{\includegraphics[width=0.0818\textwidth,height=0.16\textwidth,keepaspectratio]{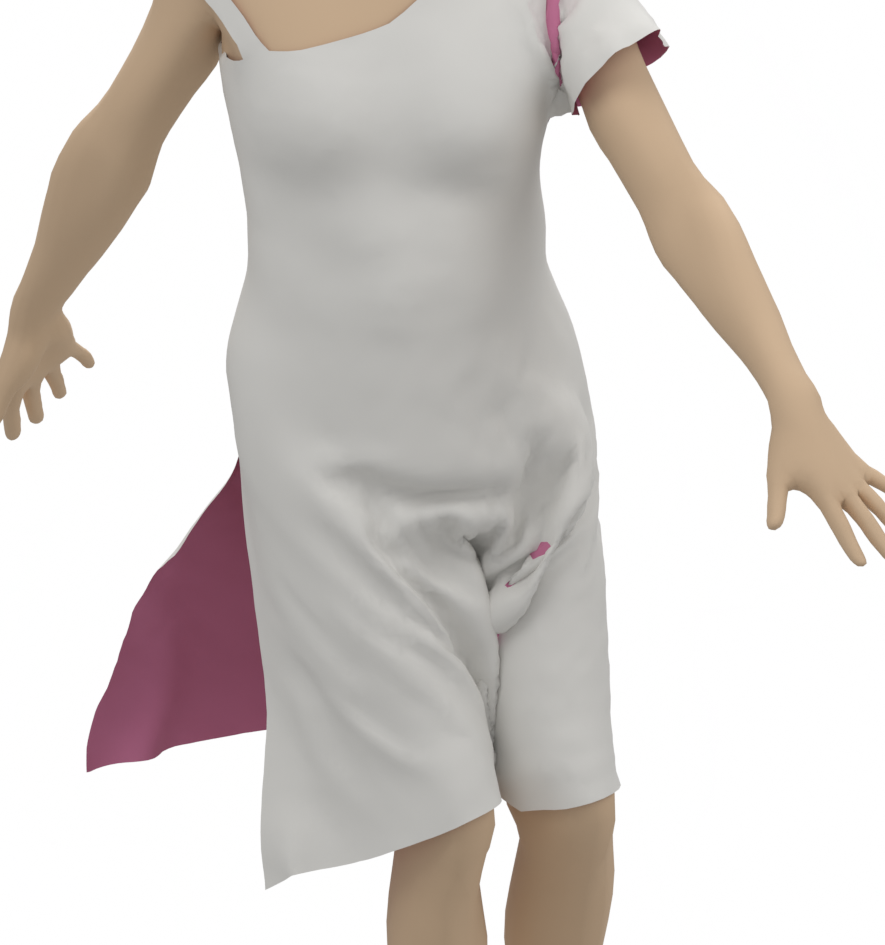}} & \raisebox{-0.5\height}{\includegraphics[width=0.0818\textwidth,height=0.16\textwidth,keepaspectratio]{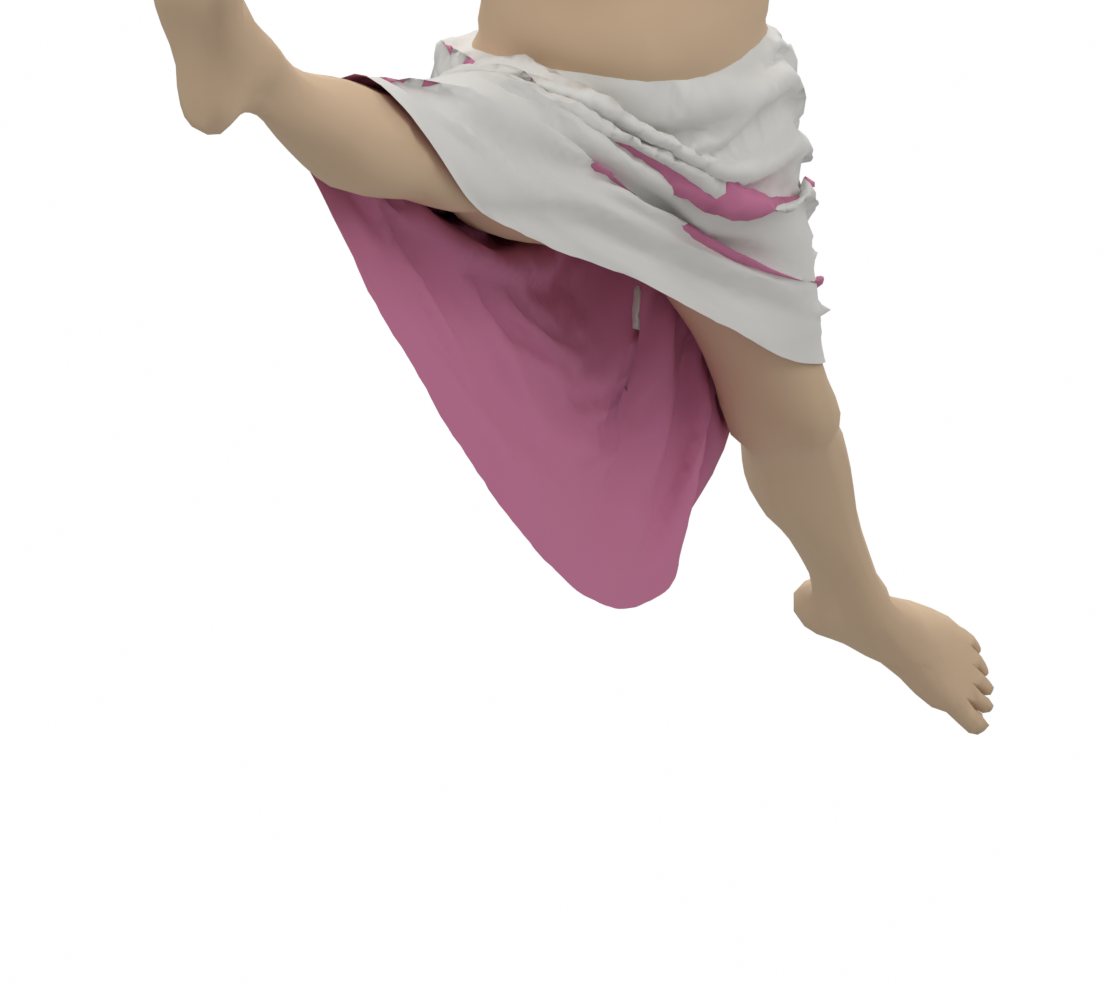}} & \raisebox{-0.5\height}{\includegraphics[width=0.0818\textwidth,height=0.16\textwidth,keepaspectratio]{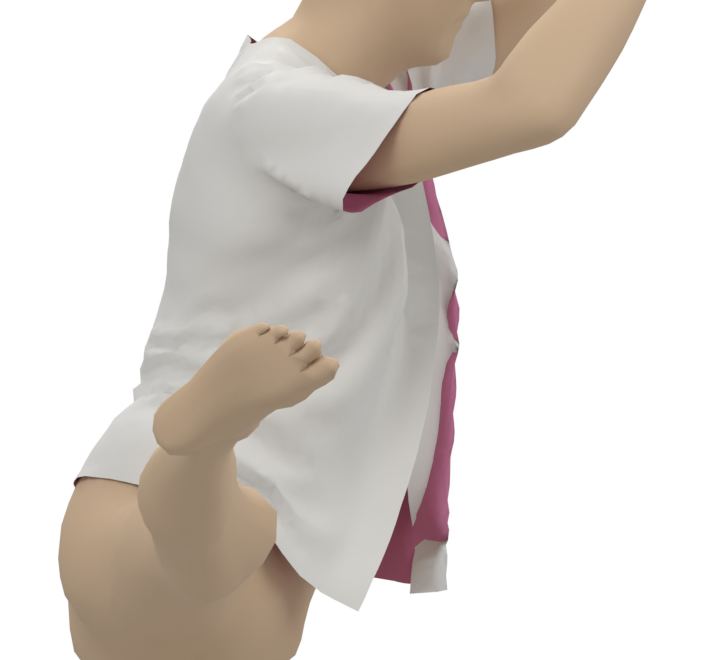}} & \raisebox{-0.5\height}{\includegraphics[width=0.0818\textwidth,height=0.16\textwidth,keepaspectratio]{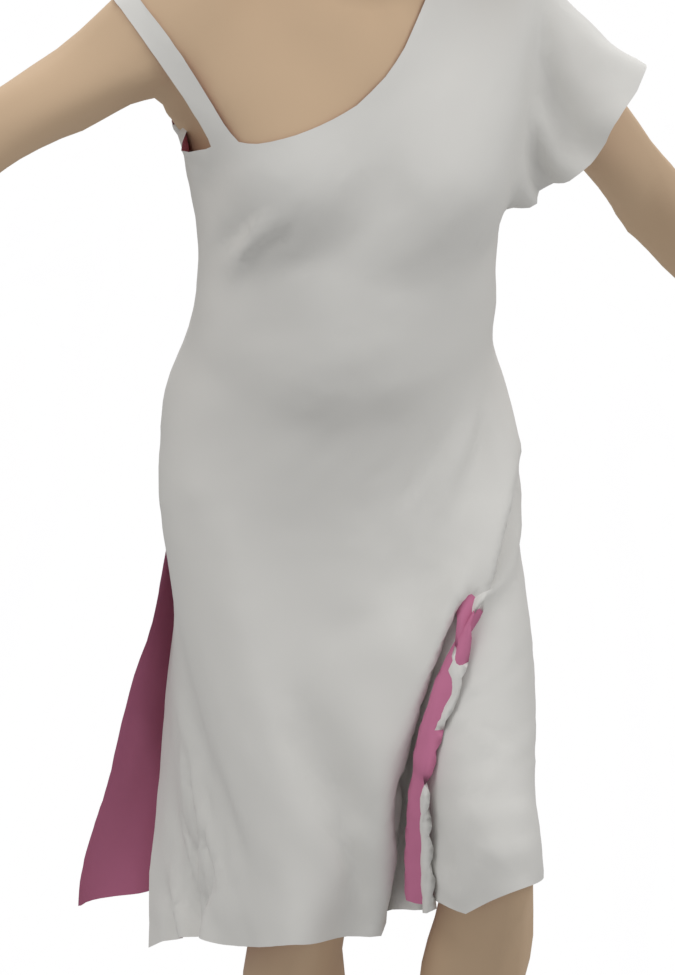}} & \raisebox{-0.5\height}{\includegraphics[width=0.0818\textwidth,height=0.16\textwidth,keepaspectratio]{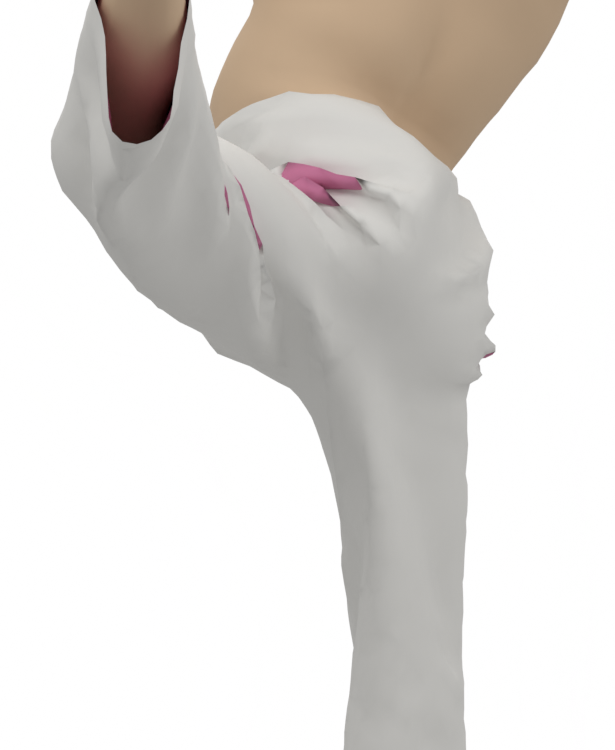}} & \raisebox{-0.5\height}{\includegraphics[width=0.0818\textwidth,height=0.16\textwidth,keepaspectratio]{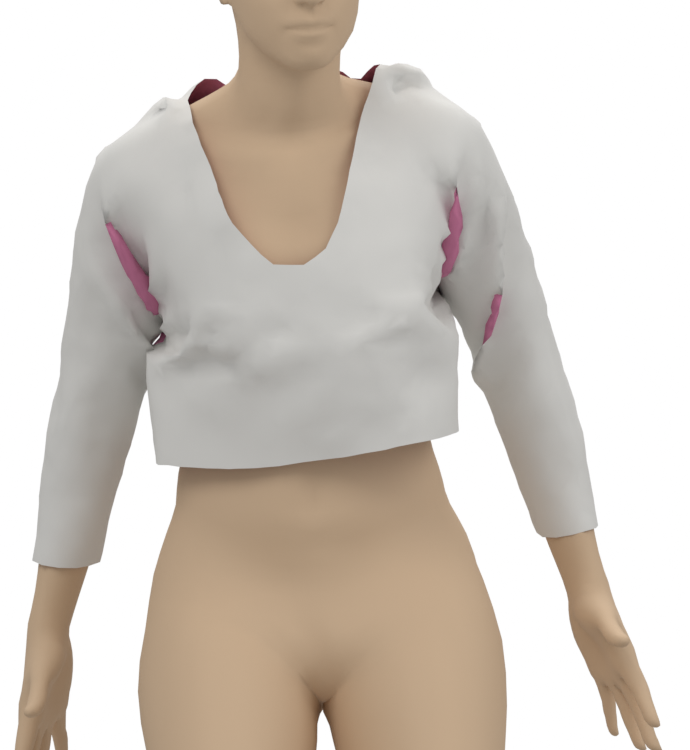}} & \raisebox{-0.5\height}{\includegraphics[width=0.0818\textwidth,height=0.16\textwidth,keepaspectratio]{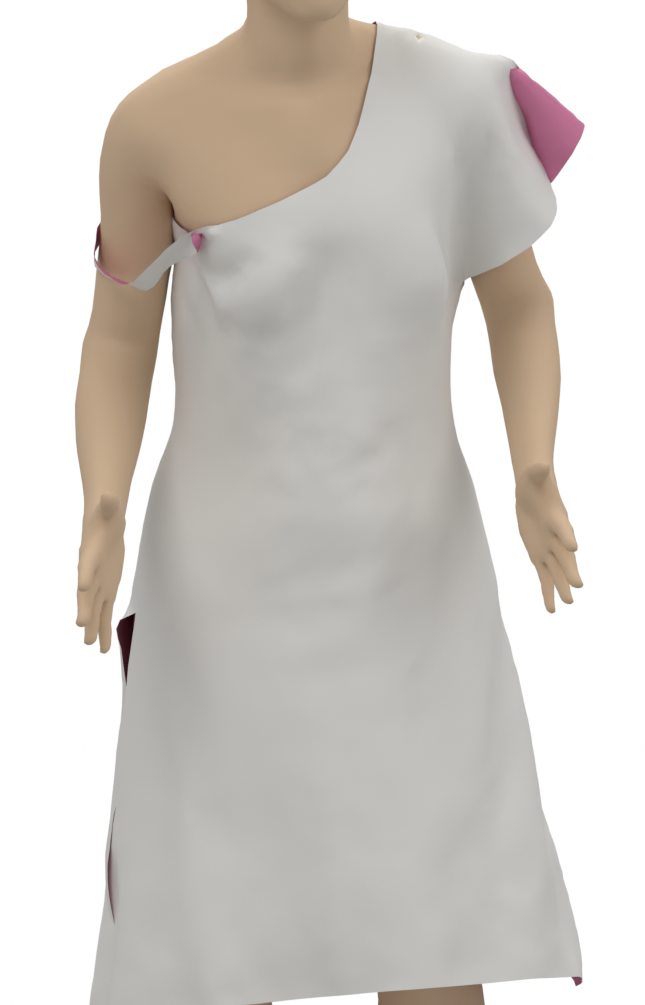}} & \raisebox{-0.5\height}{\includegraphics[width=0.0818\textwidth,height=0.16\textwidth,keepaspectratio]{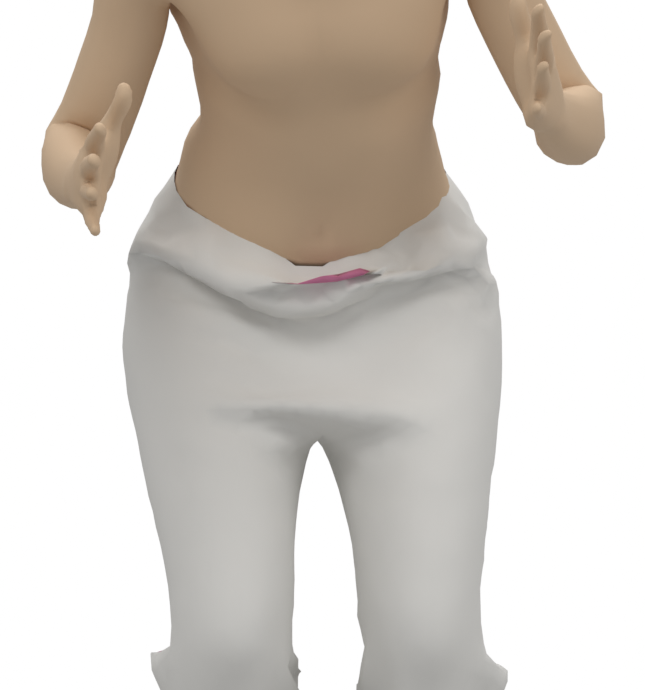}}\\[1pt]
\shortstack[l]{\fontsize{6.2}{7}\selectfont Triangle self-\\\fontsize{6.2}{7}\selectfont intersection pairs\,$(\downarrow)$} & \small 582 & \small 676 & \small 1435 & \small 1609 & \small 391 & \small 407 & \small 758 & \small 782 & \small 132 & \small 225\\[4pt]
\makebox[0.112\textwidth][l]{\small SENC} & \raisebox{-0.5\height}{\includegraphics[width=0.0818\textwidth,height=0.16\textwidth,keepaspectratio]{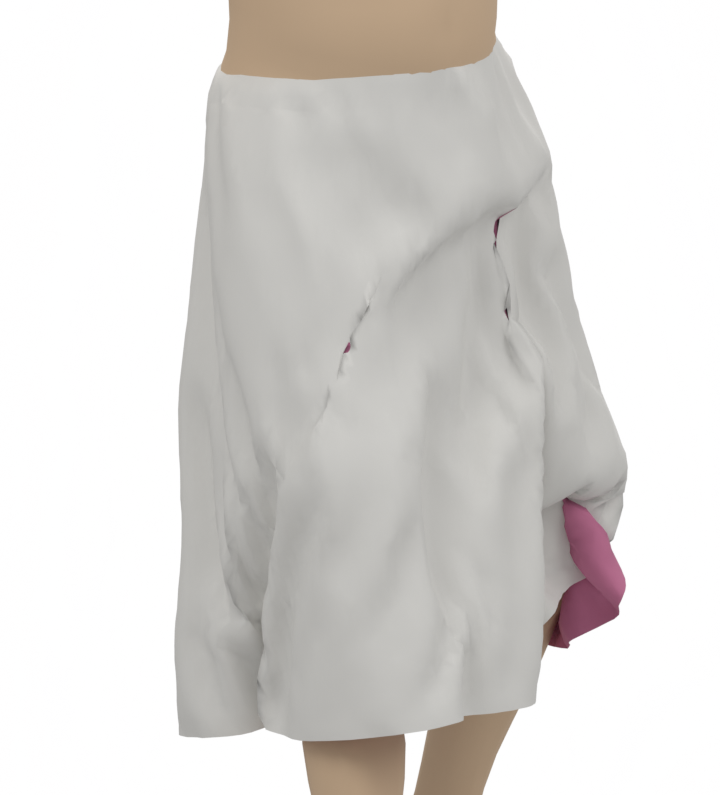}} & \raisebox{-0.5\height}{\includegraphics[width=0.0818\textwidth,height=0.16\textwidth,keepaspectratio]{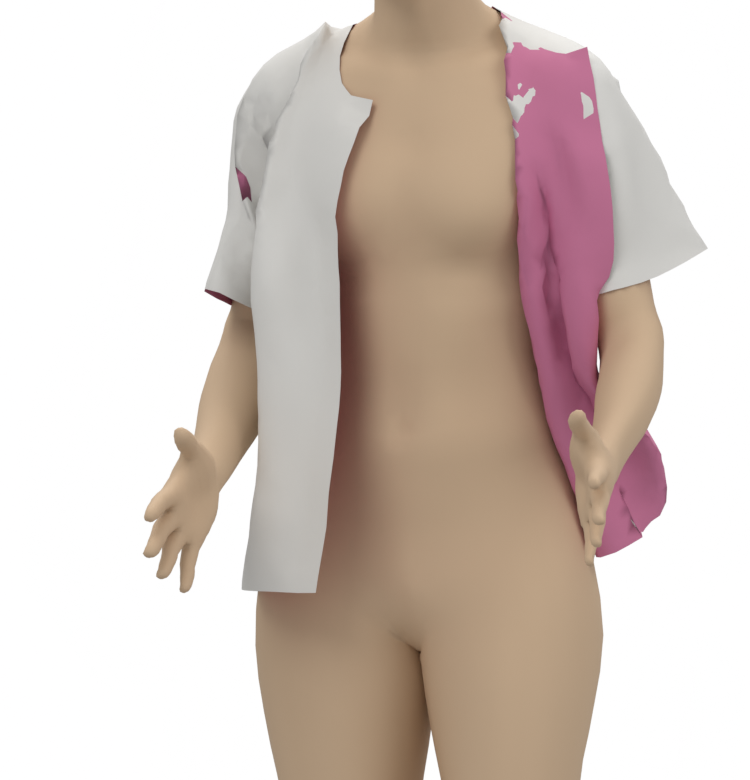}} & \raisebox{-0.5\height}{\includegraphics[width=0.0818\textwidth,height=0.16\textwidth,keepaspectratio]{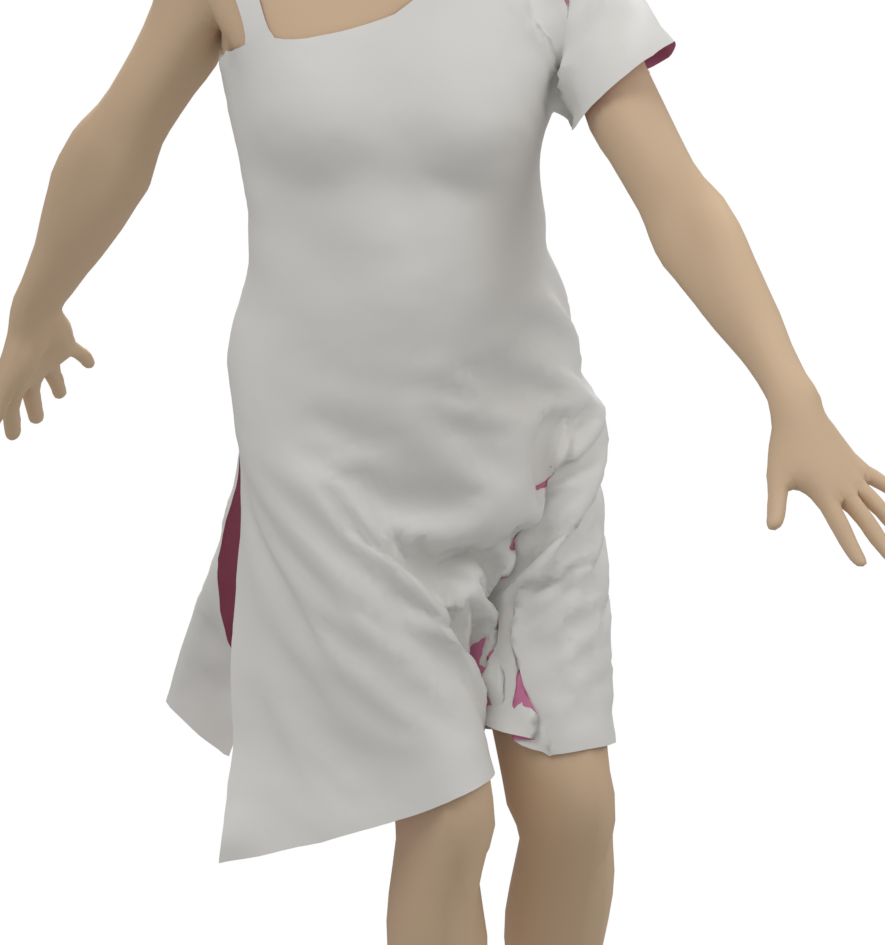}} & \raisebox{-0.5\height}{\includegraphics[width=0.0818\textwidth,height=0.16\textwidth,keepaspectratio]{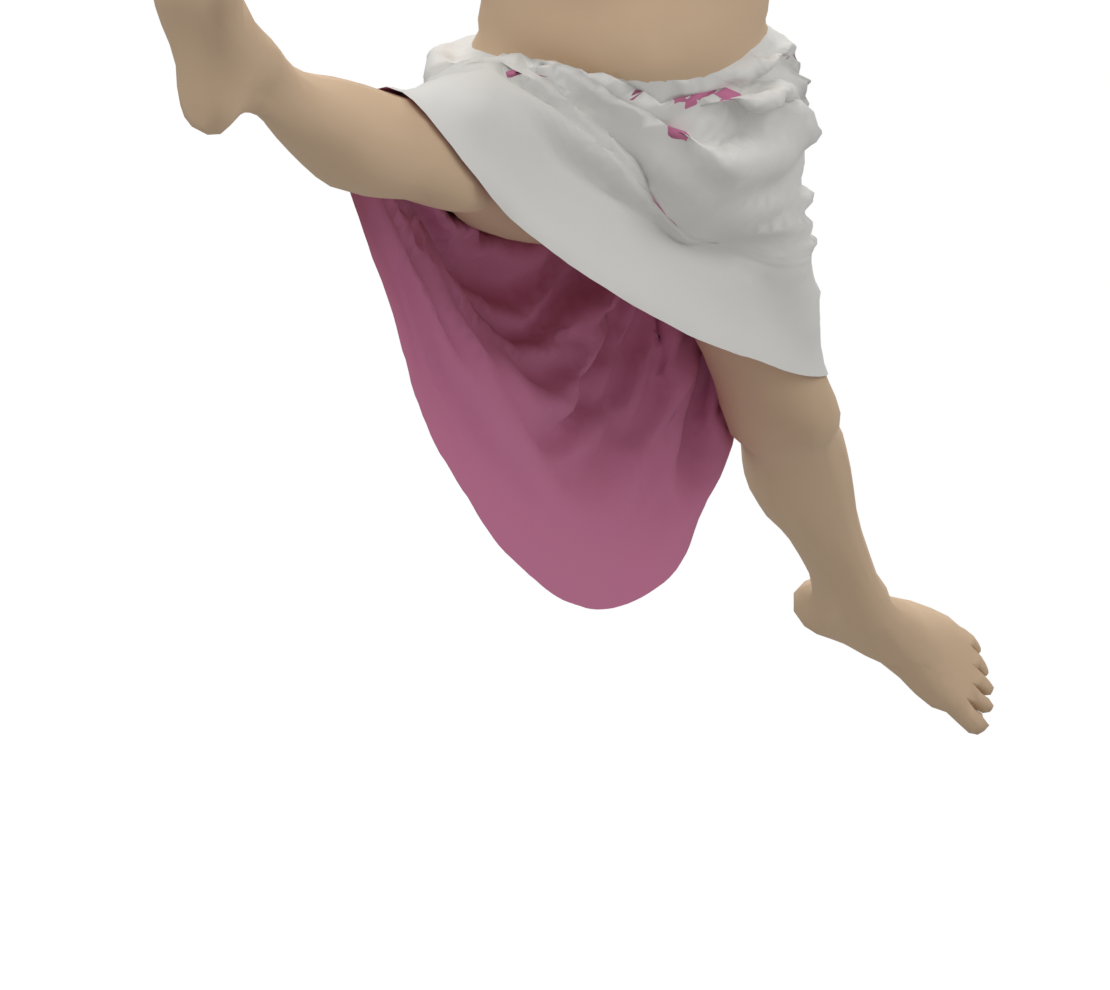}} & \raisebox{-0.5\height}{\includegraphics[width=0.0818\textwidth,height=0.16\textwidth,keepaspectratio]{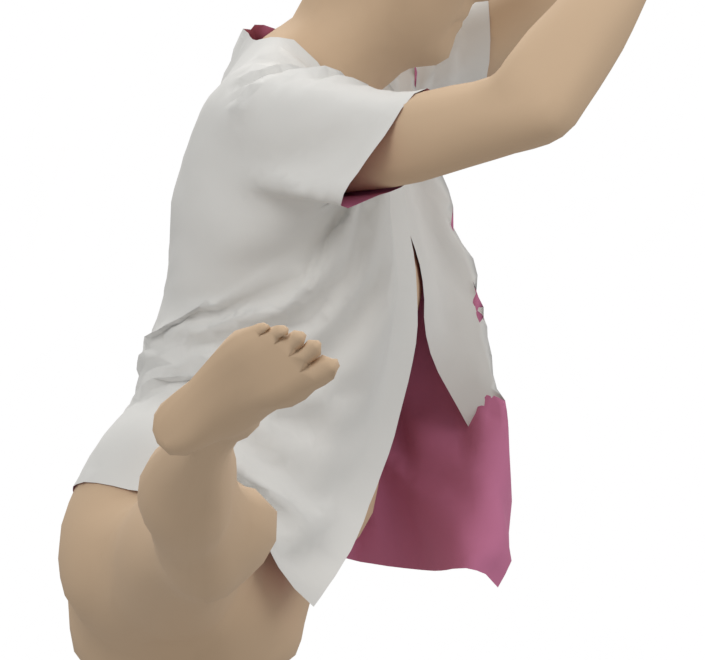}} & \raisebox{-0.5\height}{\includegraphics[width=0.0818\textwidth,height=0.16\textwidth,keepaspectratio]{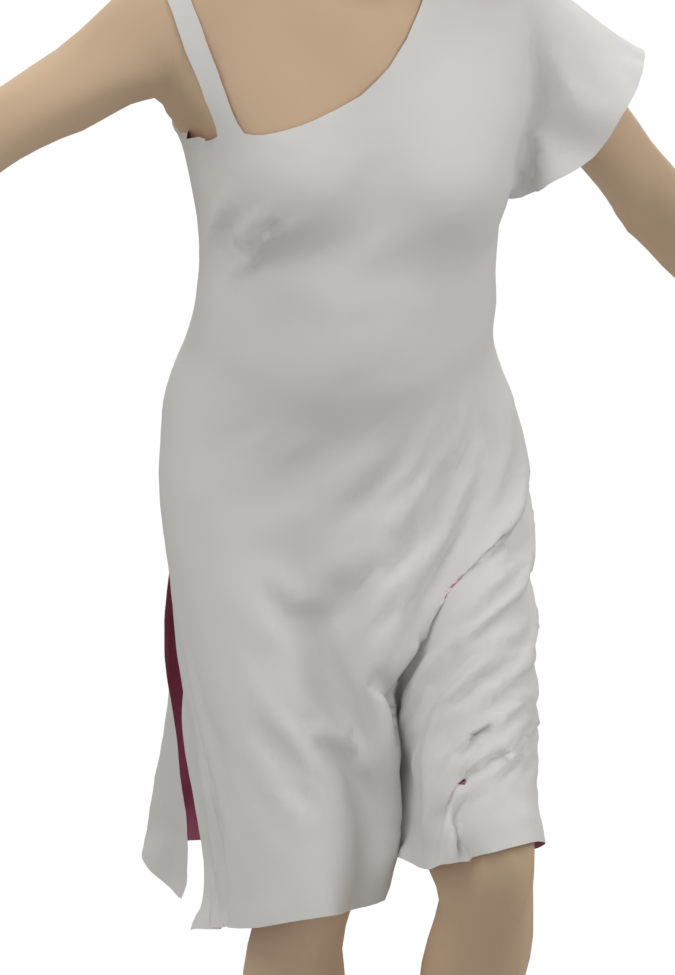}} & \raisebox{-0.5\height}{\includegraphics[width=0.0818\textwidth,height=0.16\textwidth,keepaspectratio]{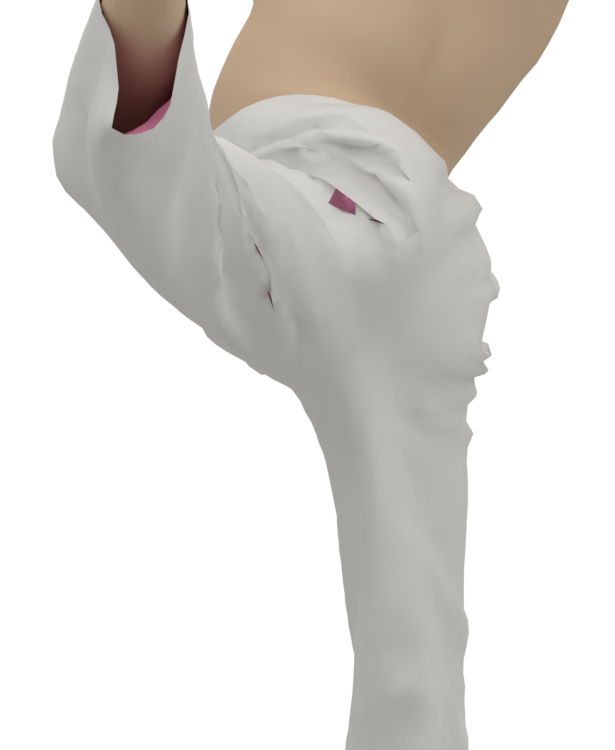}} & \raisebox{-0.5\height}{\includegraphics[width=0.0818\textwidth,height=0.16\textwidth,keepaspectratio]{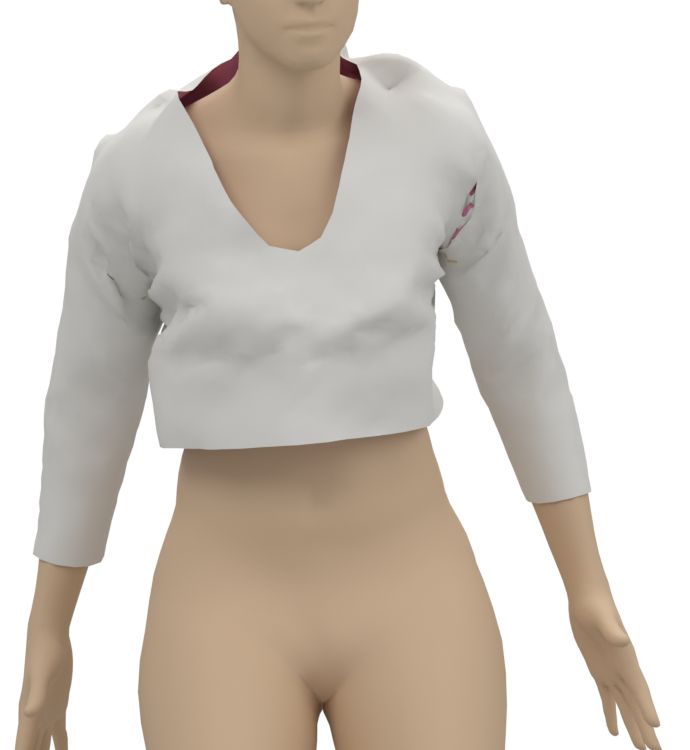}} & \raisebox{-0.5\height}{\includegraphics[width=0.0818\textwidth,height=0.16\textwidth,keepaspectratio]{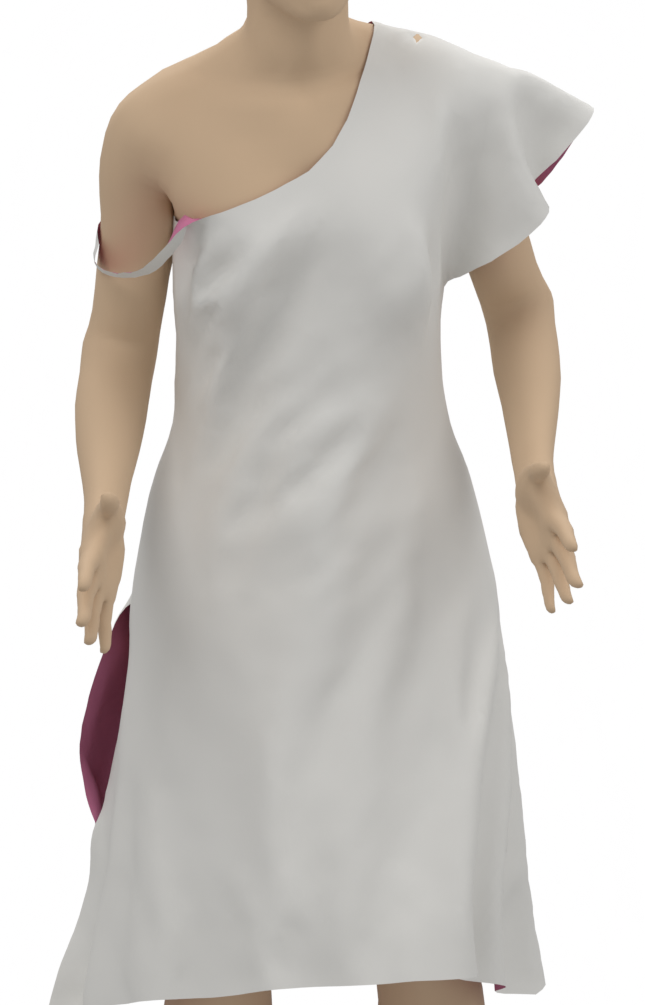}} & \raisebox{-0.5\height}{\includegraphics[width=0.0818\textwidth,height=0.16\textwidth,keepaspectratio]{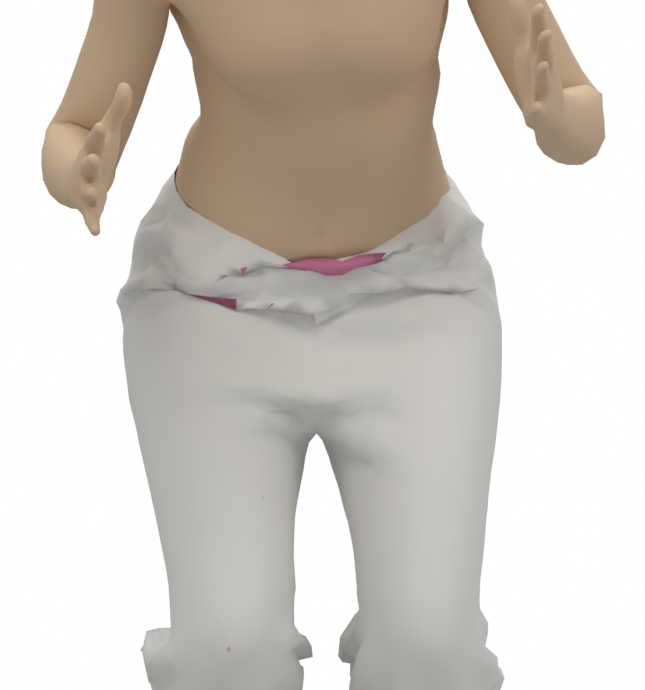}}\\[1pt]
\shortstack[l]{\fontsize{6.2}{7}\selectfont Triangle self-\\\fontsize{6.2}{7}\selectfont intersection pairs\,$(\downarrow)$} & \small 107 & \small 264 & \small 687 & \small 884 & \small 113 & \small 105 & \small 97 & \small 100 & \small 35 & \small 126\\[4pt]
\makebox[0.112\textwidth][l]{\shortstack[l]{\small ContourCraft\\\small loss}} & \raisebox{-0.5\height}{\includegraphics[width=0.0818\textwidth,height=0.16\textwidth,keepaspectratio]{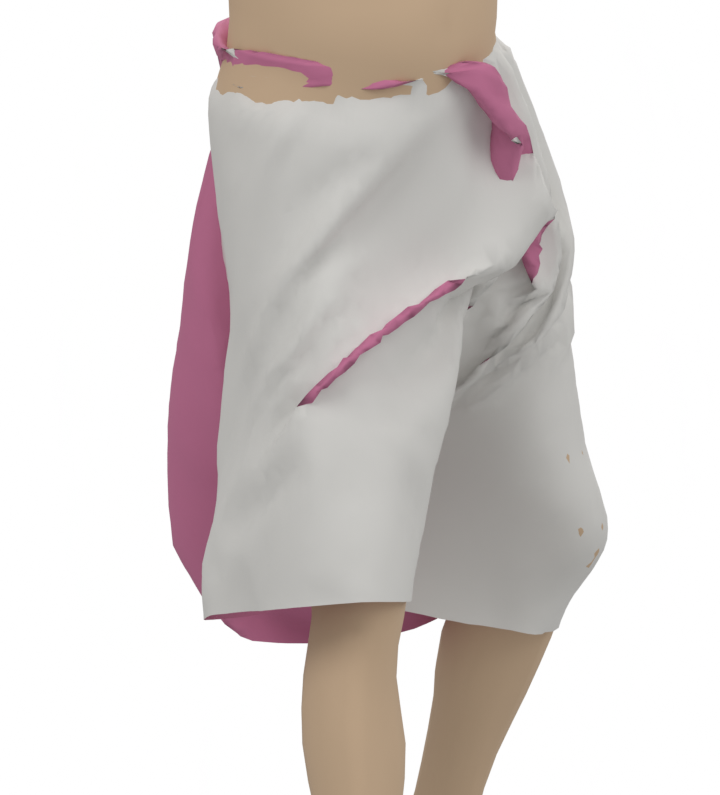}} & \raisebox{-0.5\height}{\includegraphics[width=0.0818\textwidth,height=0.16\textwidth,keepaspectratio]{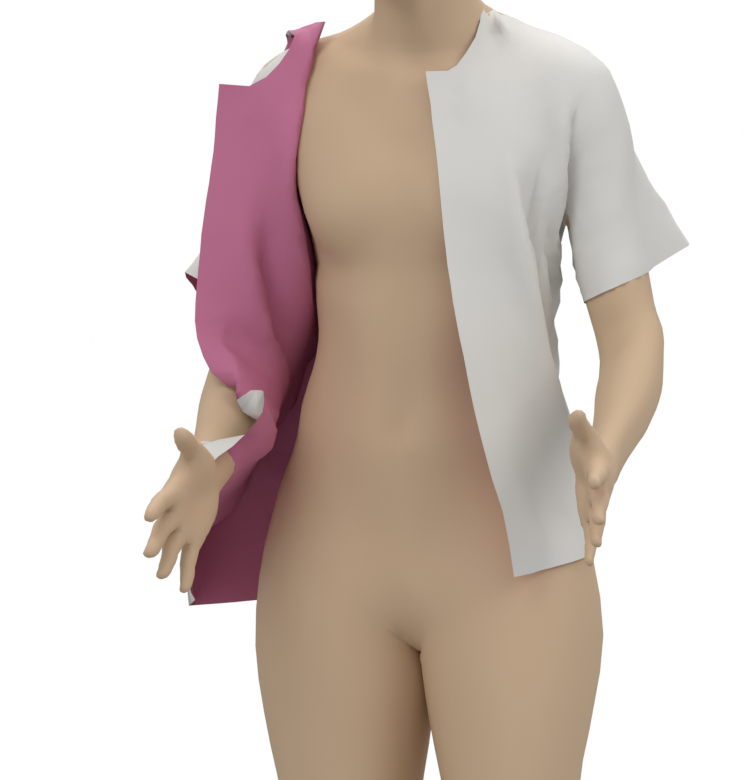}} & \raisebox{-0.5\height}{\includegraphics[width=0.0818\textwidth,height=0.16\textwidth,keepaspectratio]{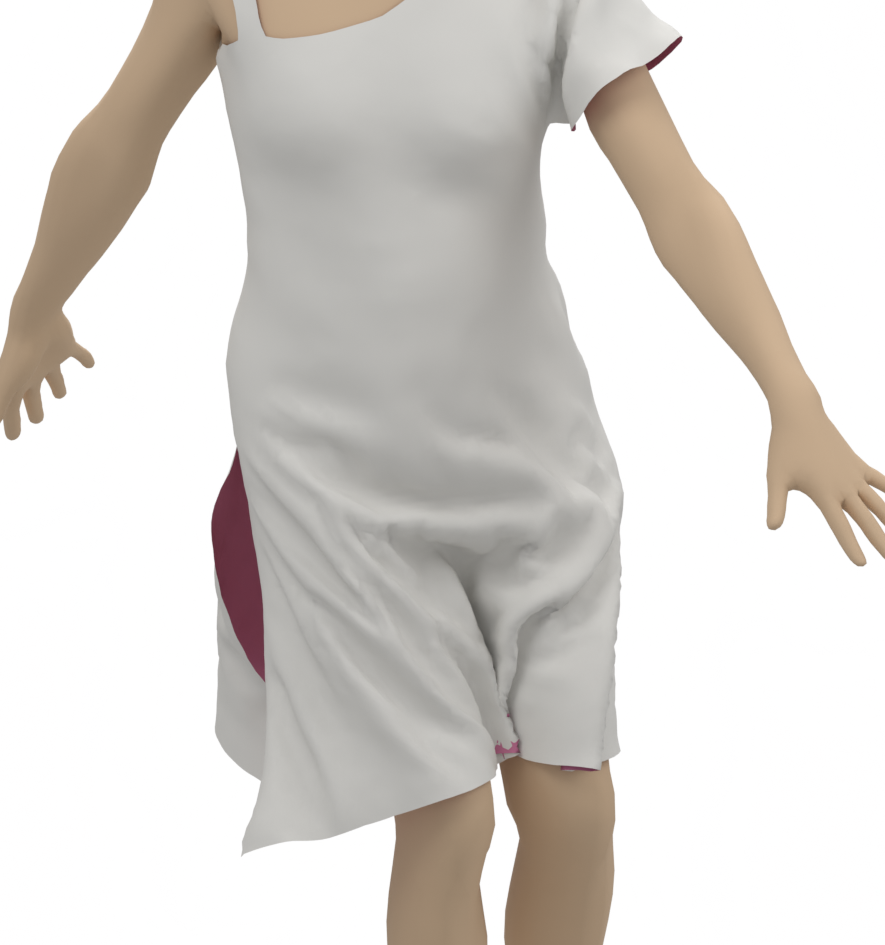}} & \raisebox{-0.5\height}{\includegraphics[width=0.0818\textwidth,height=0.16\textwidth,keepaspectratio]{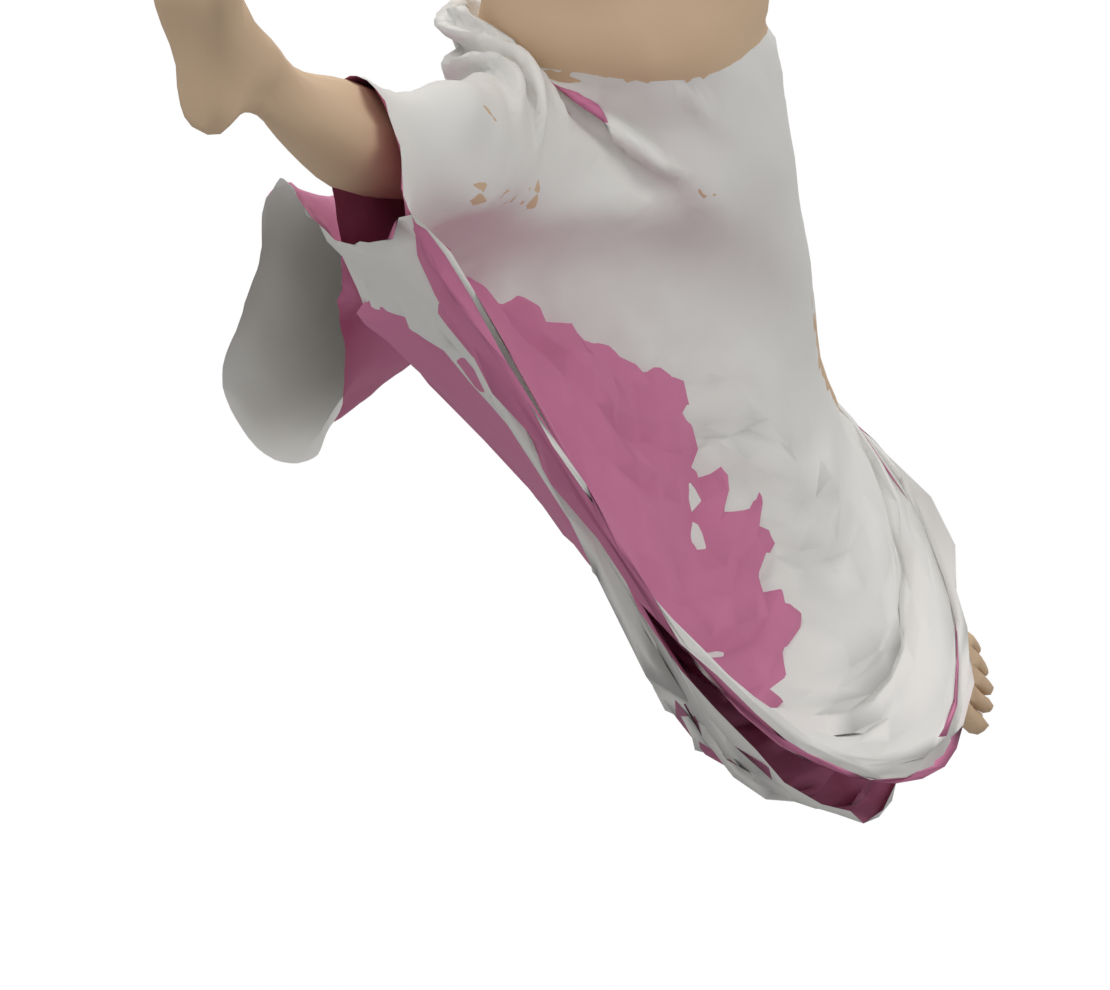}} & \raisebox{-0.5\height}{\includegraphics[width=0.0818\textwidth,height=0.16\textwidth,keepaspectratio]{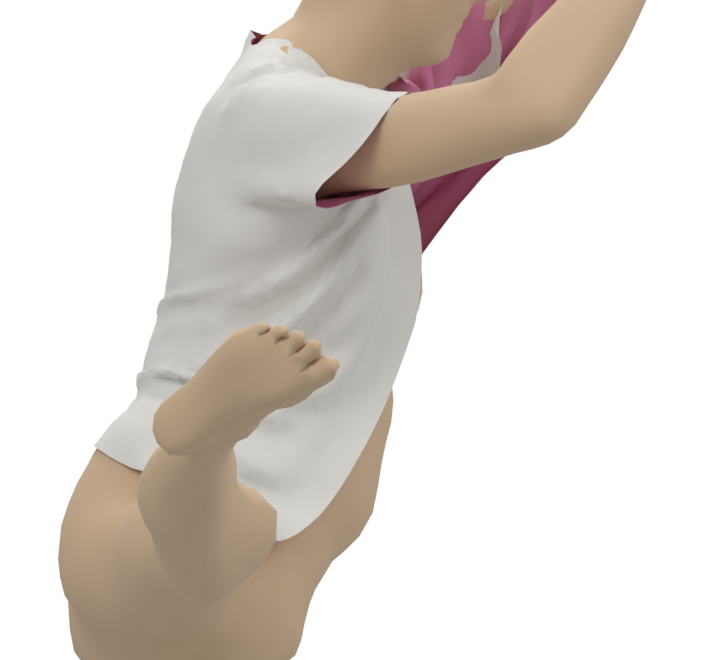}} & \raisebox{-0.5\height}{\includegraphics[width=0.0818\textwidth,height=0.16\textwidth,keepaspectratio]{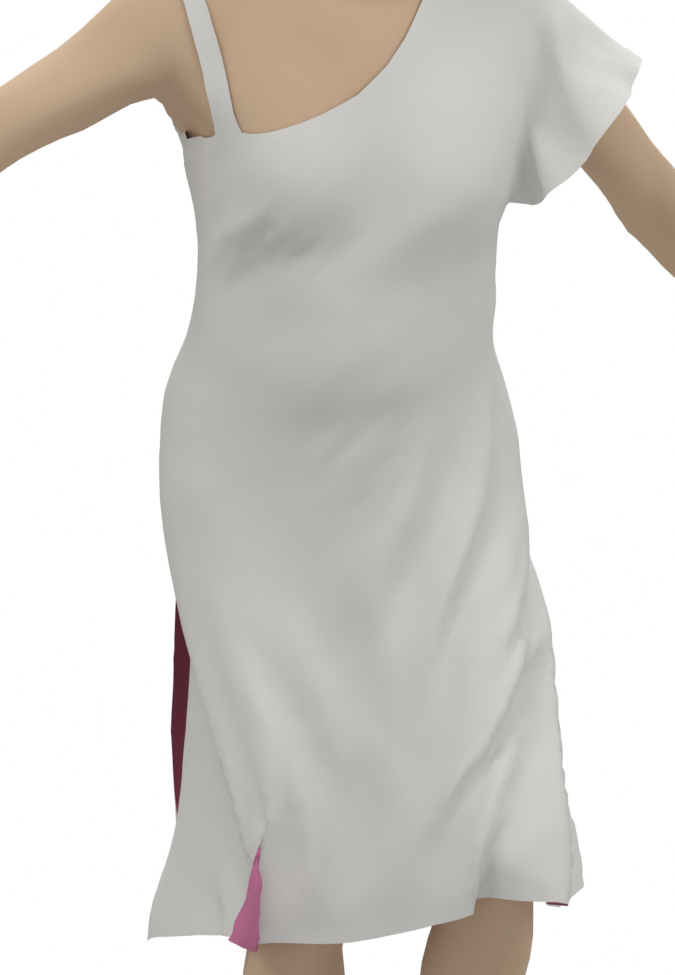}} & \raisebox{-0.5\height}{\includegraphics[width=0.0818\textwidth,height=0.16\textwidth,keepaspectratio]{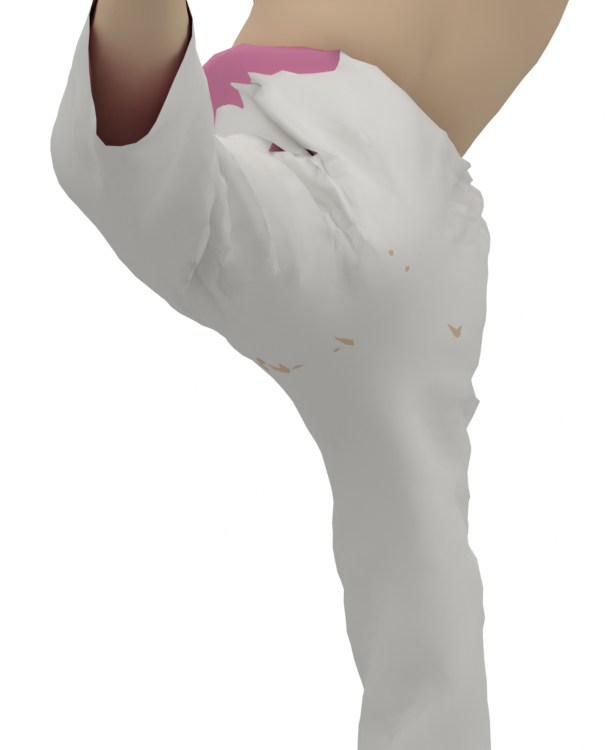}} & \raisebox{-0.5\height}{\includegraphics[width=0.0818\textwidth,height=0.16\textwidth,keepaspectratio]{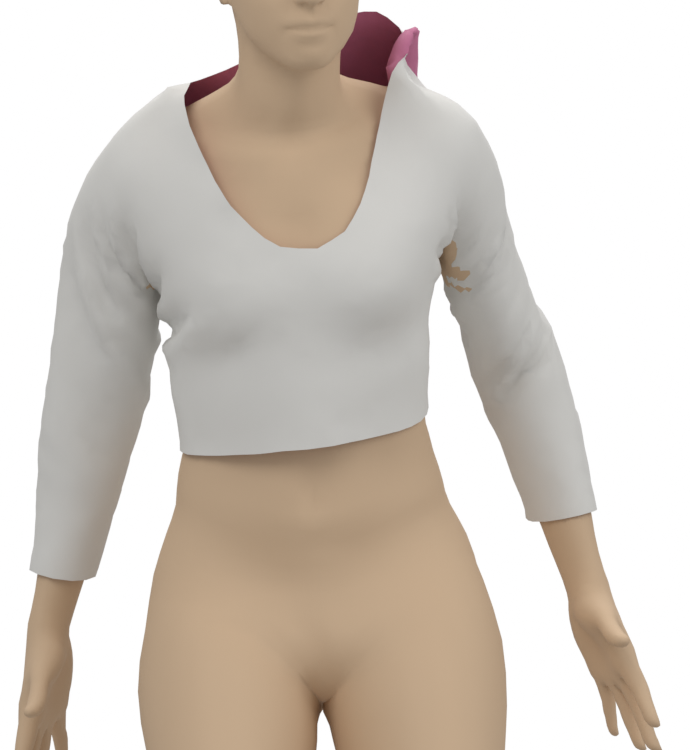}} & \raisebox{-0.5\height}{\includegraphics[width=0.0818\textwidth,height=0.16\textwidth,keepaspectratio]{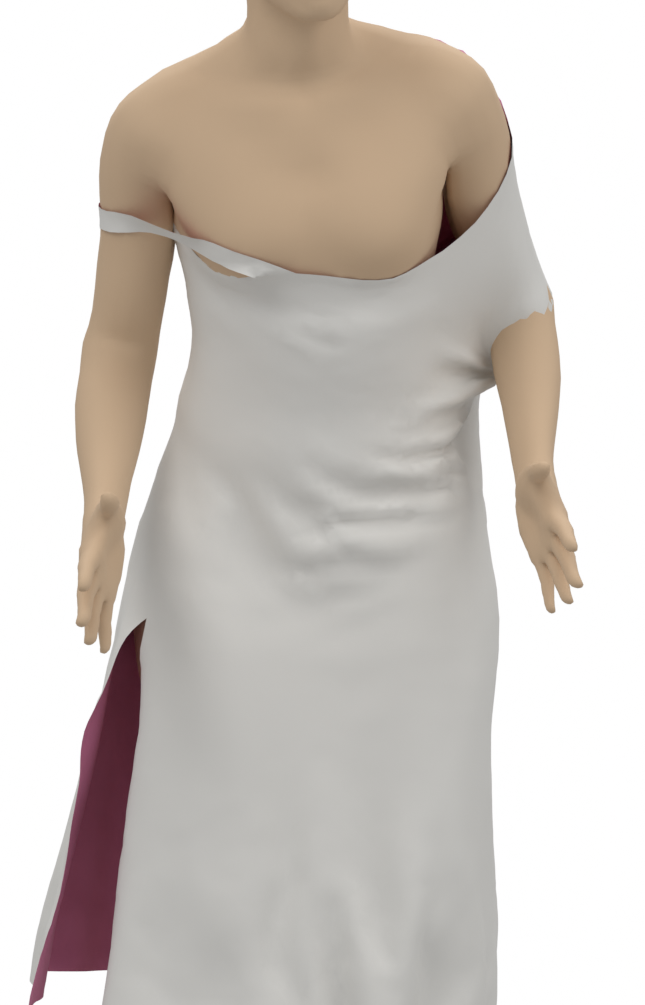}} & \raisebox{-0.5\height}{\includegraphics[width=0.0818\textwidth,height=0.16\textwidth,keepaspectratio]{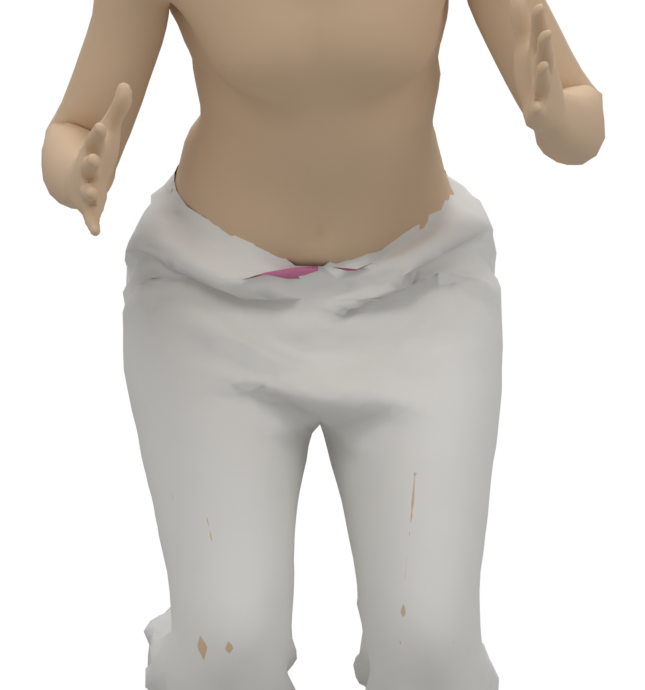}}\\[1pt]
\shortstack[l]{\fontsize{6.2}{7}\selectfont Triangle self-\\\fontsize{6.2}{7}\selectfont intersection pairs\,$(\downarrow)$} & \small 1040 & \small 244 & \small 175 & \small 1272 & \small 417 & \small 52 & \small 207 & \small 149 & \small 163 & \small 21\\[4pt]
\makebox[0.112\textwidth][l]{\shortstack[l]{\small\bfseries EPIC\\\small\bfseries (Ours)}} & \raisebox{-0.5\height}{\includegraphics[width=0.0818\textwidth,height=0.16\textwidth,keepaspectratio]{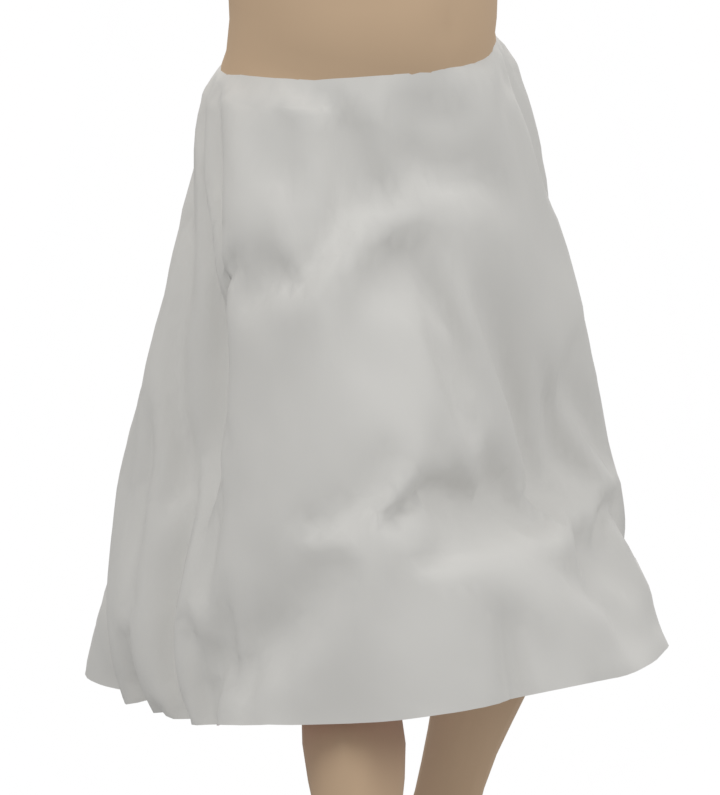}} & \raisebox{-0.5\height}{\includegraphics[width=0.0818\textwidth,height=0.16\textwidth,keepaspectratio]{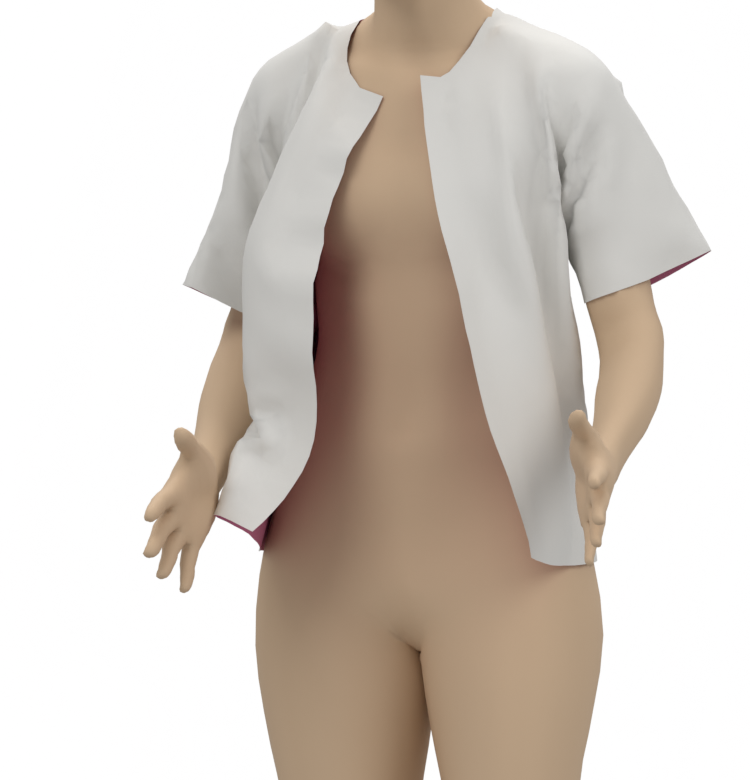}} & \raisebox{-0.5\height}{\includegraphics[width=0.0818\textwidth,height=0.16\textwidth,keepaspectratio]{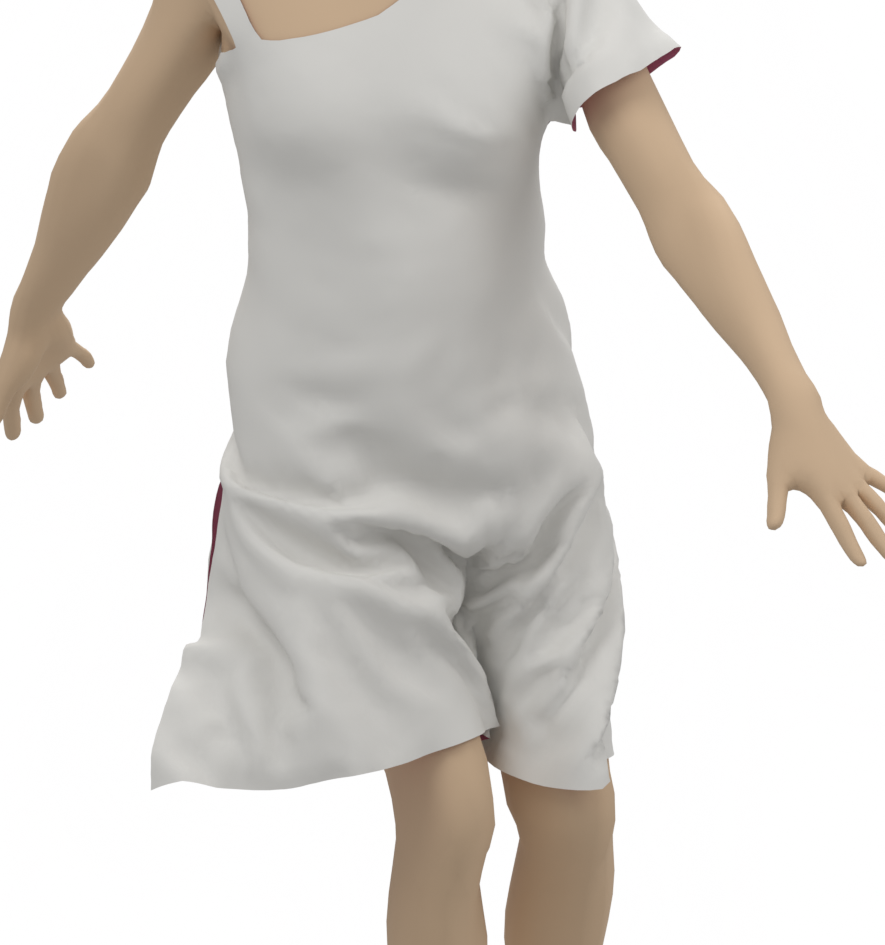}} & \raisebox{-0.5\height}{\includegraphics[width=0.0818\textwidth,height=0.16\textwidth,keepaspectratio]{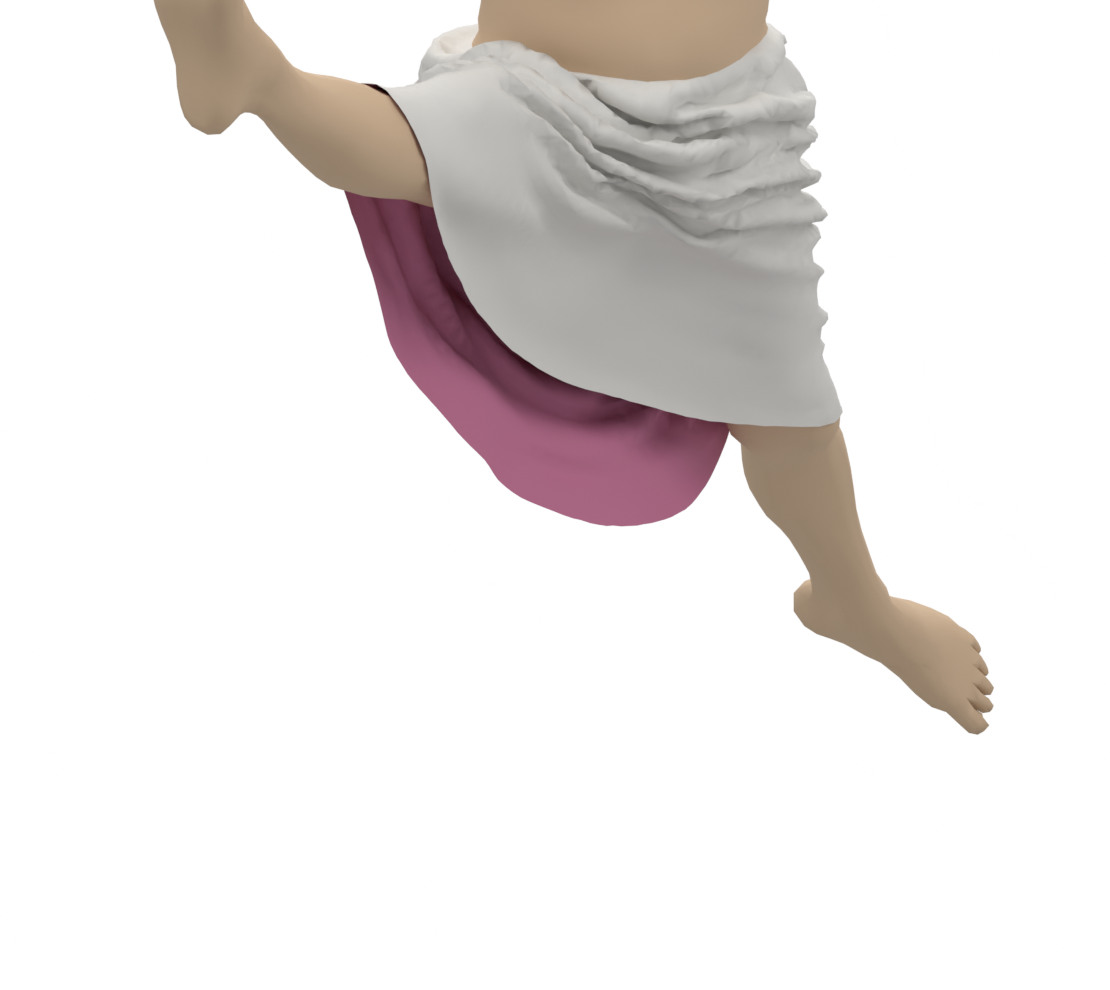}} & \raisebox{-0.5\height}{\includegraphics[width=0.0818\textwidth,height=0.16\textwidth,keepaspectratio]{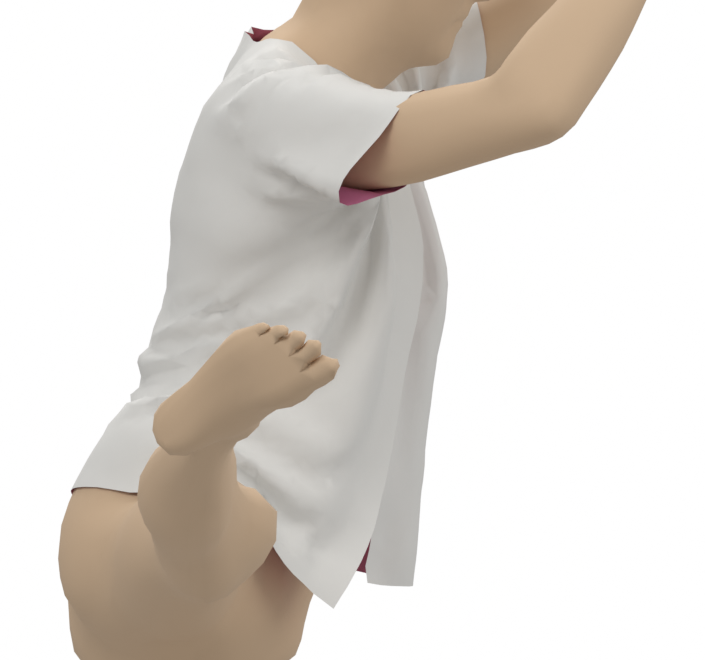}} & \raisebox{-0.5\height}{\includegraphics[width=0.0818\textwidth,height=0.16\textwidth,keepaspectratio]{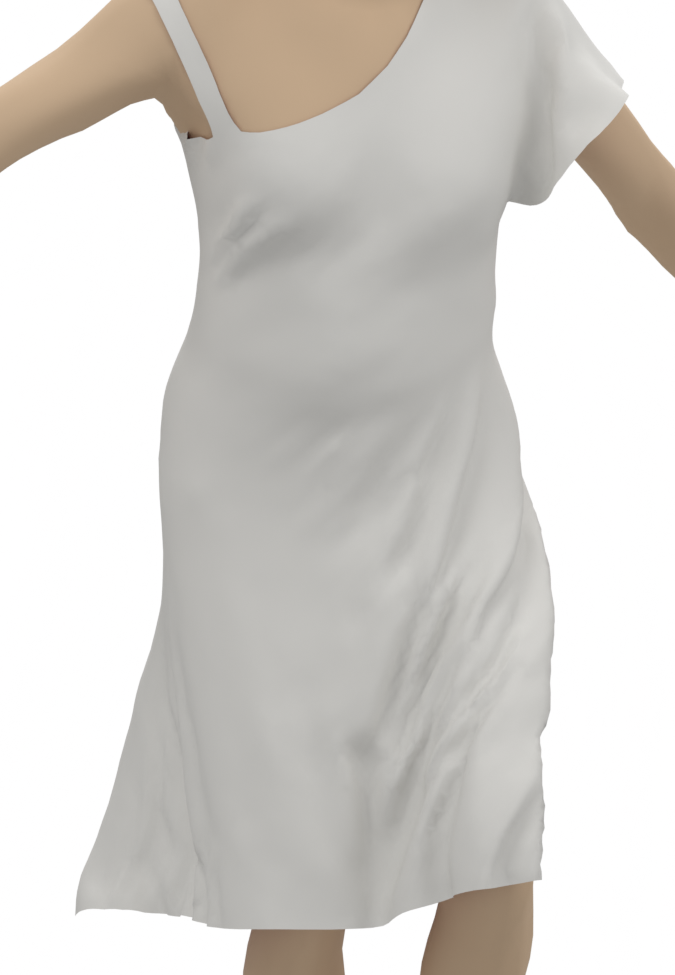}} & \raisebox{-0.5\height}{\includegraphics[width=0.0818\textwidth,height=0.16\textwidth,keepaspectratio]{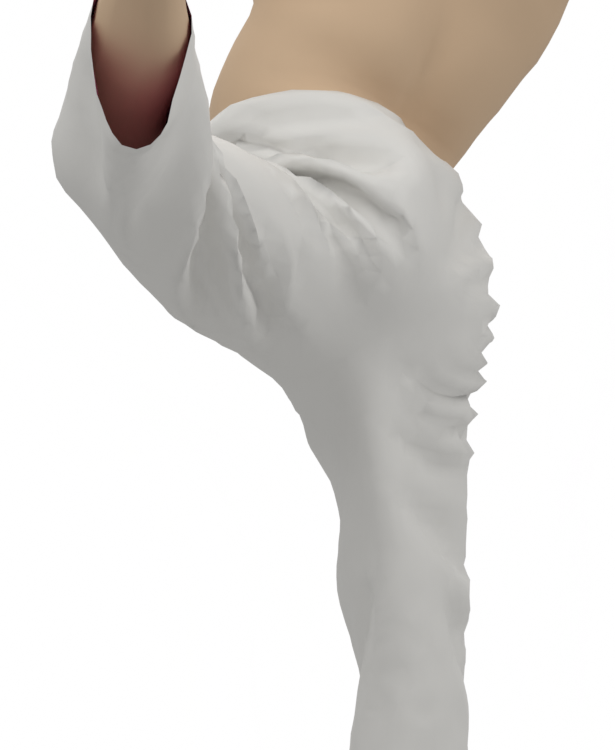}} & \raisebox{-0.5\height}{\includegraphics[width=0.0818\textwidth,height=0.16\textwidth,keepaspectratio]{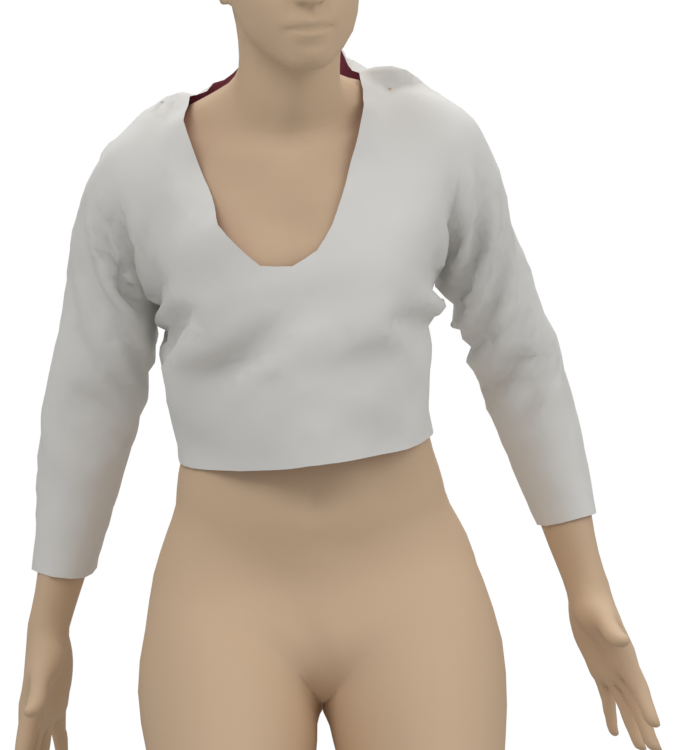}} & \raisebox{-0.5\height}{\includegraphics[width=0.0818\textwidth,height=0.16\textwidth,keepaspectratio]{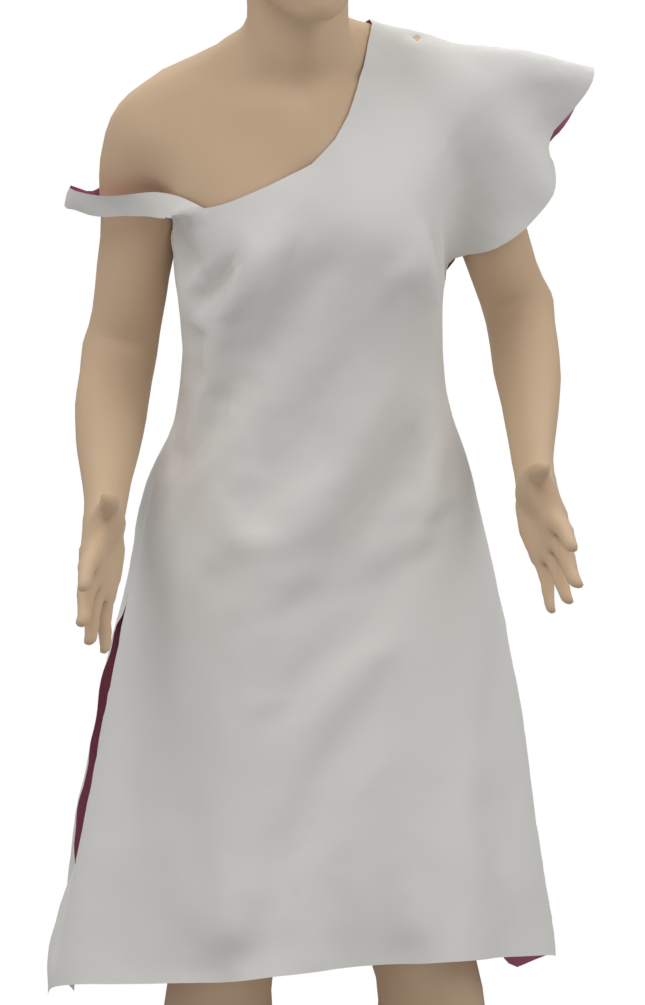}} & \raisebox{-0.5\height}{\includegraphics[width=0.0818\textwidth,height=0.16\textwidth,keepaspectratio]{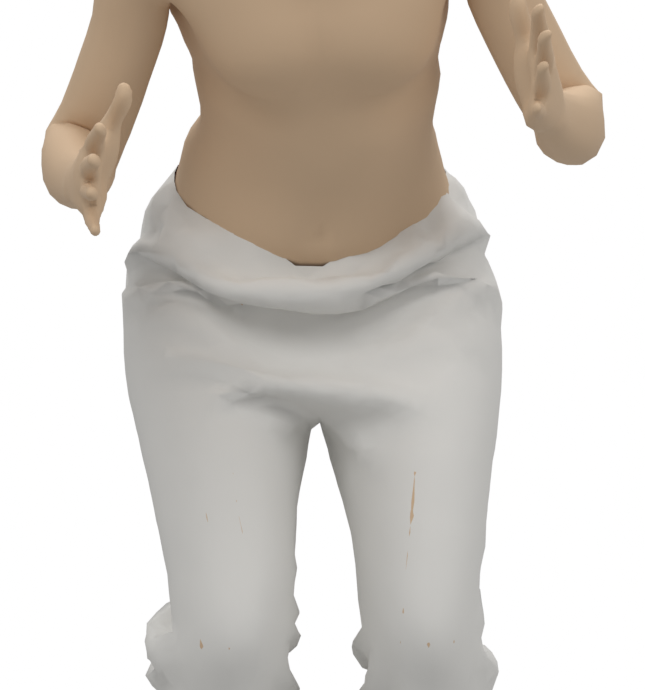}}\\[1pt]
\shortstack[l]{\fontsize{6.2}{7}\selectfont Triangle self-\\\fontsize{6.2}{7}\selectfont intersection pairs\,$(\downarrow)$} & \small\textbf{0} & \small\textbf{0} & \small\textbf{0} & \small\textbf{0} & \small\textbf{0} & \small\textbf{0} & \small\textbf{0} & \small\textbf{0} & \small\textbf{0} & \small\textbf{0}\\[4pt]
\end{tabular}
\endgroup

\caption{\textbf{Additional qualitative comparison.} Full views of ten garment--motion cases with HOOD, SENC, ContourCraft loss and \method; six of them are in \mref{fig:qualitative} with close-ups. Numbers are exact intersecting non-adjacent triangle pairs of the complete garment ($\downarrow$); \method has none in every column. Pink: inner cloth surface. Same body pose, view, lighting and crop within a column. HOOD and SENC: released models; ContourCraft loss and \method: 70k checkpoints.}
\label{fig:suppl_qualitative}
\end{figure*}

\begin{figure*}[tp]
\centering
\begin{minipage}{0.66\textwidth}\centering\begingroup
\setlength{\tabcolsep}{1.5pt}
\renewcommand{\arraystretch}{0.9}
\begin{tabular}{@{}cccc@{}}
\small HOOD & \small SENC & \small ContourCraft loss & \small\bfseries Ours \\[2pt]
\multicolumn{4}{@{}l}{\small (a) Split dress} \\[1pt]
\includegraphics[width=0.24\linewidth]{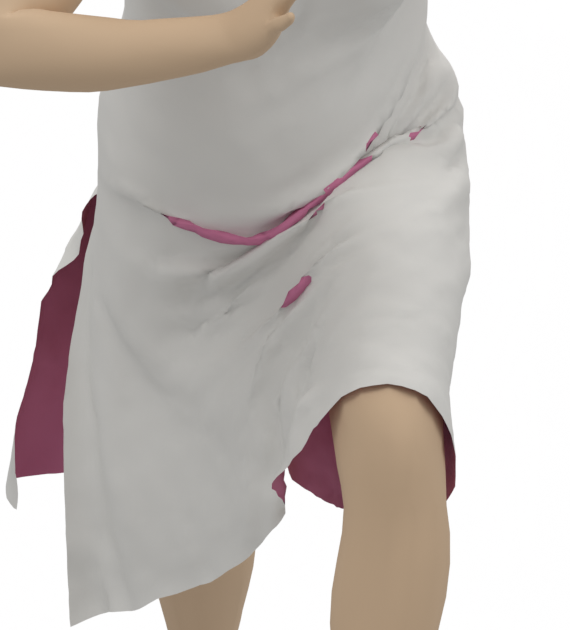} & \includegraphics[width=0.24\linewidth]{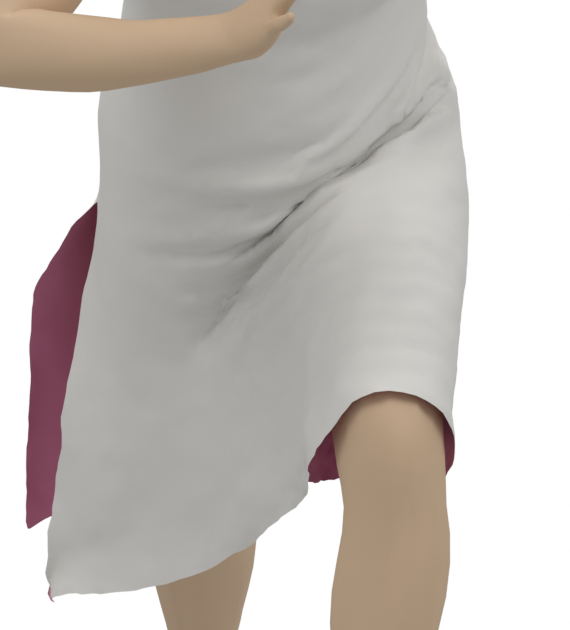} & \includegraphics[width=0.24\linewidth]{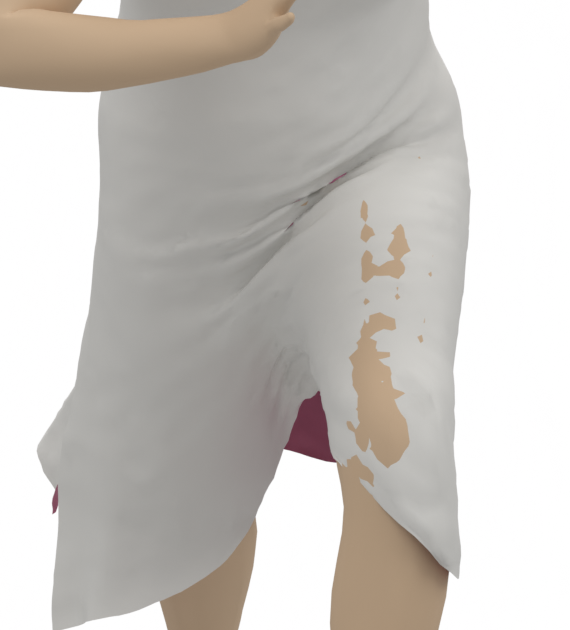} & \includegraphics[width=0.24\linewidth]{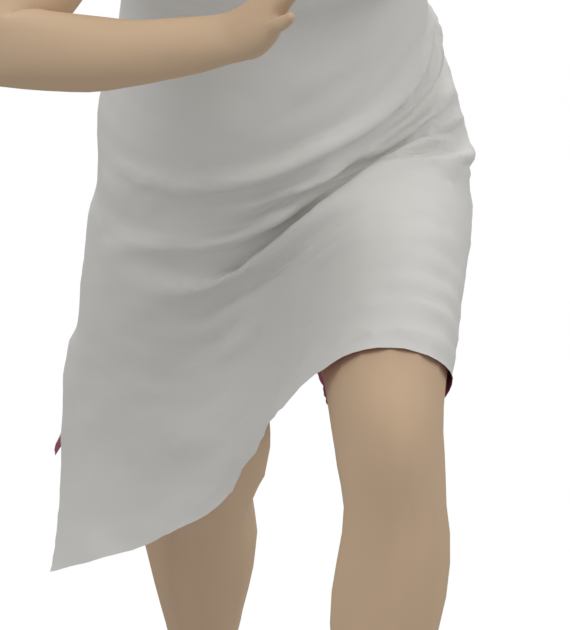} \\[-1pt]
\small 620 pairs & \small 126 pairs & \small 54 pairs & \small\textbf{0 pairs} \\[5pt]
\multicolumn{4}{@{}l}{\small (b) Long skirt} \\[1pt]
\includegraphics[width=0.24\linewidth]{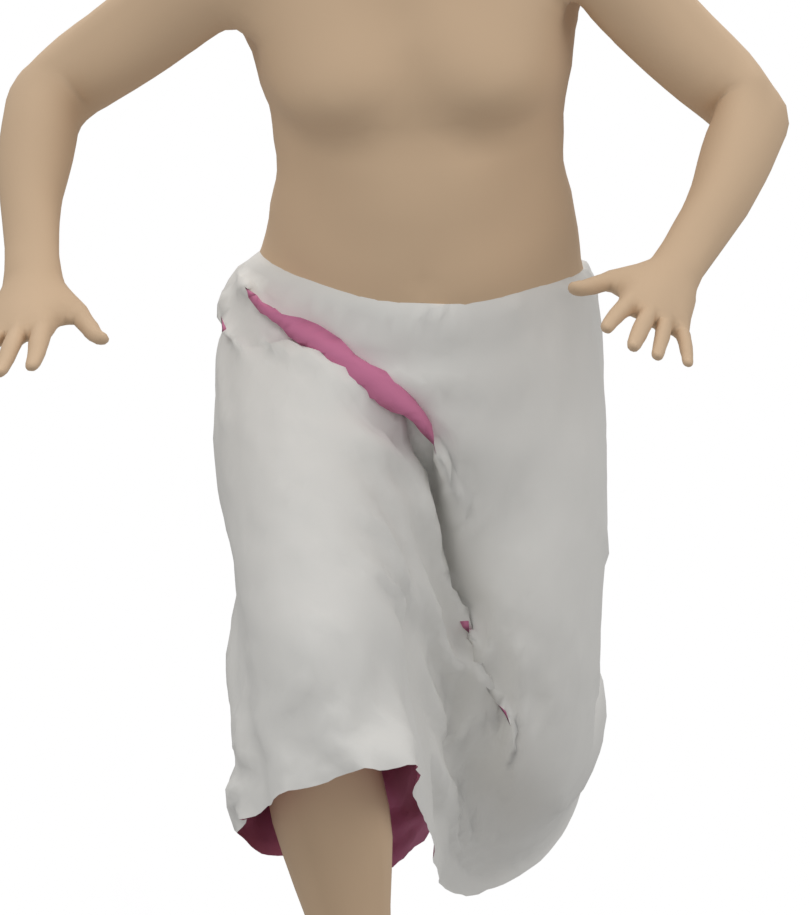} & \includegraphics[width=0.24\linewidth]{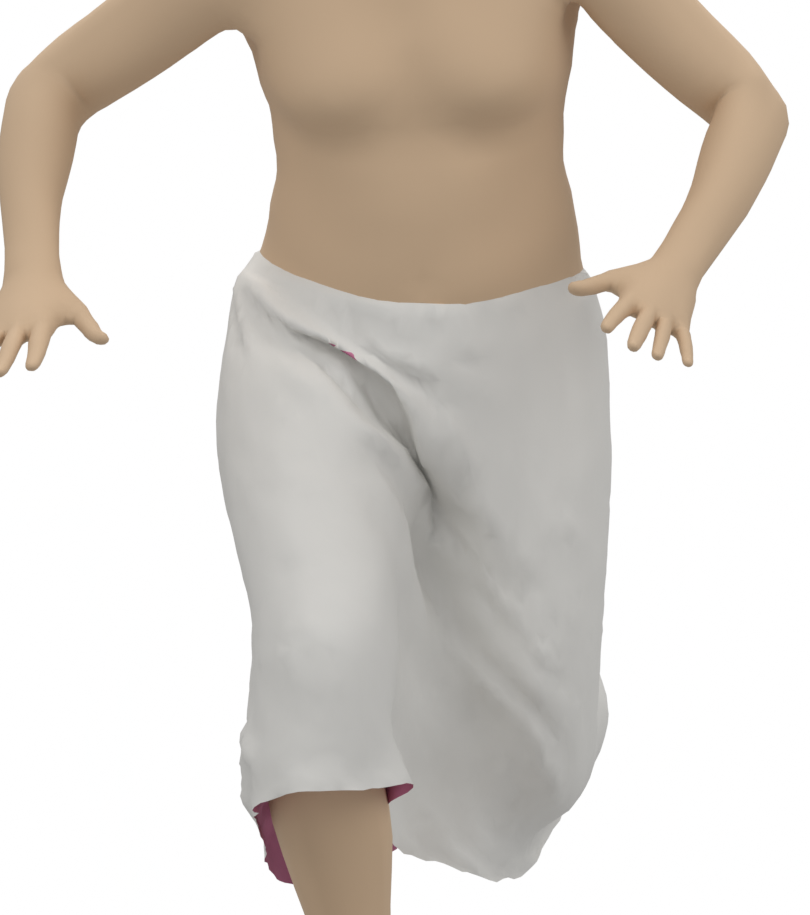} & \includegraphics[width=0.24\linewidth]{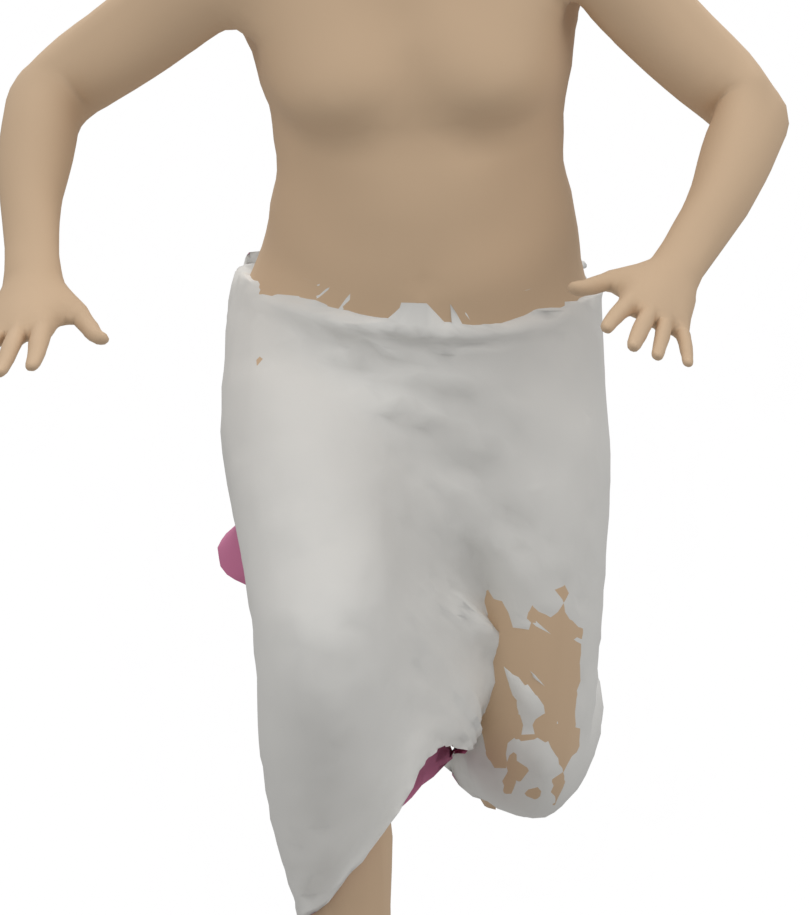} & \includegraphics[width=0.24\linewidth]{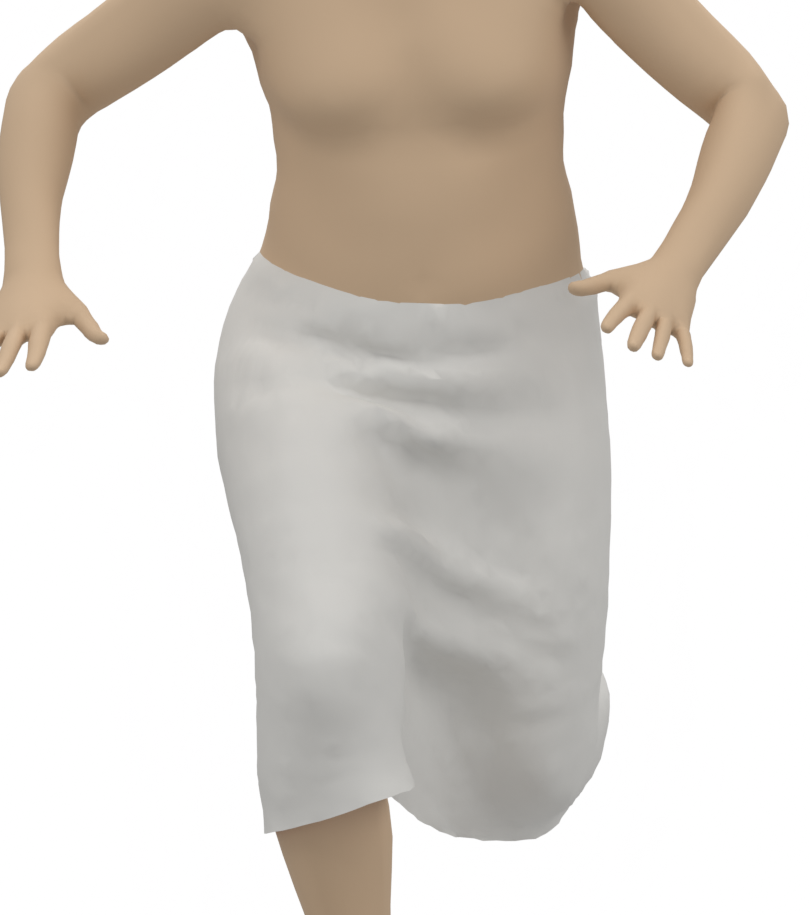} \\[-1pt]
\small 390 pairs & \small 436 pairs & \small 240 pairs & \small\textbf{0 pairs} \\[5pt]
\end{tabular}
\endgroup
\end{minipage}
\caption{\textbf{Further intersection-free predictions.} Additional poses with HOOD, SENC, ContourCraft loss and \method. Every baseline has self-intersections in each shown frame; \method has none. Counts are exact intersecting non-adjacent triangle pairs in the complete garment mesh. All comparisons use the same body pose, view, lighting and crop within a row.}
\label{fig:suppl_four}
\vspace{0.4em}
\begin{minipage}{\textwidth}
\centering
\setlength{\tabcolsep}{3pt}
\footnotesize
\resizebox{\textwidth}{!}{%
\begin{tabular}{@{}l ccccc ccccc ccccc@{}}
\toprule
& \multicolumn{5}{c}{t-shirt} & \multicolumn{5}{c}{long skirt} & \multicolumn{5}{c}{dress} \\
\cmidrule(lr){2-6}\cmidrule(lr){7-11}\cmidrule(lr){12-16}
Method & $\mathcal{L}\,(\times10^{-3})$ & \%(0.1) & \%(0.01) & pairs/fr. & \%fr.$>0$ & $\mathcal{L}\,(\times10^{-3})$ & \%(0.1) & \%(0.01) & pairs/fr. & \%fr.$>0$ & $\mathcal{L}\,(\times10^{-3})$ & \%(0.1) & \%(0.01) & pairs/fr. & \%fr.$>0$ \\
\midrule
HOOD~\cite{grigorev2023hood}$^\dagger$
 & 37.4 & 9.78 & 38.5 & 159 & 85.8 & 17.7 & 4.12 & 16.1 & 51.0 & 32.2 & 13.0 & 3.31 & 18.2 & 38.8 & 45.5 \\
 & \rr{33.4}{40.0} & \rr{8.46}{10.5} & \rr{37.4}{39.2} & \rr{158}{159} & \rr{84.2}{86.8} & \rr{17.4}{17.9} & \rr{3.63}{4.83} & \rr{15.3}{16.9} & \rr{50.7}{51.8} & \rr{31.5}{32.6} & \rr{12.4}{13.7} & \rr{3.03}{3.77} & \rr{18.1}{18.4} & \rr{38.3}{39.4} & \rr{45.4}{45.6} \\[2pt]
SENC~\cite{liao2024senc}$^\dagger$
 & 2.12 & \textbf{0.00} & 5.36 & 61.2 & 88.3 & 3.03 & 0.52 & 5.44 & 24.8 & 50.6 & 1.78 & 0.08 & 3.62 & 14.8 & 62.8 \\
 & \rr{2.01}{2.29} & \rr{0.00}{0.00} & \rr{5.06}{5.79} & \rr{59.6}{63.2} & \rr{88.0}{88.7} & \rr{2.60}{3.56} & \rr{0.32}{0.83} & \rr{4.37}{6.21} & \rr{23.8}{26.2} & \rr{49.1}{51.8} & \rr{1.71}{1.84} & \rr{0.05}{0.09} & \rr{3.45}{3.82} & \rr{14.7}{14.9} & \rr{61.5}{63.4} \\[2pt]
\ccloss
 & 27.9 & 8.51 & 10.6 & 19.7 & 29.0 & 2110 & 70.0 & 73.6 & 591 & 81.6 & 351 & 11.6 & 15.0 & 212 & 25.4 \\
 & \rr{4.65}{66.5} & \rr{1.72}{16.7} & \rr{3.23}{19.1} & \rr{6.07}{38.9} & \rr{22.5}{32.6} & \rr{759}{2820} & \rr{52.2}{75.8} & \rr{58.8}{80.1} & \rr{256}{772} & \rr{70.5}{85.6} & \rr{82.6}{1350} & \rr{6.21}{23.6} & \rr{8.32}{30.9} & \rr{20.3}{931} & \rr{19.3}{39.9} \\[2pt]
\method (ours)
 & \textbf{0.0244} & \textbf{0.00} & \textbf{0.00} & \textbf{1.48} & \textbf{15.2} & \textbf{1.87} & \textbf{0.25} & \textbf{2.68} & \textbf{2.31} & \textbf{6.4} & \textbf{0.416} & \textbf{0.02} & \textbf{0.51} & \textbf{0.526} & \textbf{5.5} \\
 & \rr{0.0193}{0.0301} & \rr{0.00}{0.00} & \rr{0.00}{0.00} & \rr{1.08}{1.90} & \rr{12.8}{17.5} & \rr{1.28}{3.08} & \rr{0.11}{0.54} & \rr{2.01}{3.59} & \rr{1.47}{3.16} & \rr{5.5}{7.1} & \rr{0.262}{0.581} & \rr{0.00}{0.05} & \rr{0.28}{0.74} & \rr{0.443}{0.678} & \rr{4.9}{6.3} \\[2pt]
\bottomrule
\end{tabular}}
\captionof{table}{\textbf{Self-intersections with ranges} (\mref{tab:main}). SENC's four held-out sequences; lower is better. HOOD, SENC: released models, three roll-outs [range]. \ccloss, \method: five checkpoints (50k--70k), three roll-outs each [range over checkpoints].}
\label{tab:suppl_main}
\end{minipage}

\vspace{0.4em}
\begin{minipage}{\textwidth}
\centering
\setlength{\tabcolsep}{3pt}
\footnotesize
\resizebox{\textwidth}{!}{%
\begin{tabular}{@{}l ccccc ccccc ccccc@{}}
\toprule
& \multicolumn{5}{c}{tight dress} & \multicolumn{5}{c}{hooded tight dress} & \multicolumn{5}{c}{long-sleeve top} \\
\cmidrule(lr){2-6}\cmidrule(lr){7-11}\cmidrule(lr){12-16}
Method & $\mathcal{L}\,(\times10^{-3})$ & \%(0.1) & \%(0.01) & pairs/fr. & \%fr.$>0$ & $\mathcal{L}\,(\times10^{-3})$ & \%(0.1) & \%(0.01) & pairs/fr. & \%fr.$>0$ & $\mathcal{L}\,(\times10^{-3})$ & \%(0.1) & \%(0.01) & pairs/fr. & \%fr.$>0$ \\
\midrule
HOOD~\cite{grigorev2023hood}$^\dagger$
 & 24.0 & 4.52 & 37.2 & 148 & 85.8 & 31.4 & 8.72 & 38.5 & 159 & 87.4 & 117 & 34.7 & 76.3 & 382 & 97.7 \\
 & \rr{20.5}{26.2} & \rr{3.17}{5.52} & \rr{35.6}{38.0} & \rr{143}{151} & \rr{85.1}{86.3} & \rr{30.1}{32.5} & \rr{7.36}{9.52} & \rr{38.2}{38.8} & \rr{155}{162} & \rr{86.5}{88.6} & \rr{98.2}{135} & \rr{30.7}{36.9} & \rr{74.8}{78.0} & \rr{376}{386} & \rr{97.7}{97.7} \\[2pt]
SENC~\cite{liao2024senc}$^\dagger$
 & 1.43 & \textbf{0.00} & 2.79 & 53.6 & 90.7 & 3.09 & 0.44 & 5.73 & 62.3 & 91.8 & 3.58 & 0.06 & 8.48 & 126 & 97.7 \\
 & \rr{1.33}{1.54} & \rr{0.00}{0.00} & \rr{2.48}{3.36} & \rr{53.1}{54.4} & \rr{90.1}{91.3} & \rr{2.94}{3.33} & \rr{0.28}{0.60} & \rr{5.15}{6.11} & \rr{61.9}{63.0} & \rr{91.6}{92.0} & \rr{3.29}{3.86} & \rr{0.00}{0.18} & \rr{7.72}{8.97} & \rr{122}{128} & \rr{97.7}{97.7} \\[2pt]
\ccloss
 & 47.8 & 14.0 & 17.6 & 39.3 & 41.2 & 226 & 34.9 & 39.3 & 52.6 & 48.9 & 120 & 19.8 & 21.9 & 66.7 & 49.5 \\
 & \rr{27.9}{66.3} & \rr{6.31}{18.1} & \rr{8.66}{20.8} & \rr{21.9}{49.9} & \rr{34.4}{46.1} & \rr{76.2}{468} & \rr{18.3}{64.5} & \rr{19.9}{66.9} & \rr{43.3}{77.2} & \rr{43.1}{53.6} & \rr{63.4}{229} & \rr{14.0}{26.6} & \rr{18.9}{29.4} & \rr{42.3}{105} & \rr{42.6}{55.1} \\[2pt]
\method (ours)
 & \textbf{0.0120} & \textbf{0.00} & \textbf{0.01} & \textbf{1.59} & \textbf{18.4} & \textbf{0.0238} & \textbf{0.00} & \textbf{0.00} & \textbf{1.75} & \textbf{17.8} & \textbf{0.0461} & \textbf{0.00} & \textbf{0.02} & \textbf{3.65} & \textbf{24.3} \\
 & \rr{0.00589}{0.0199} & \rr{0.00}{0.00} & \rr{0.00}{0.05} & \rr{1.10}{2.15} & \rr{14.9}{21.0} & \rr{0.0130}{0.0284} & \rr{0.00}{0.00} & \rr{0.00}{0.00} & \rr{1.42}{2.16} & \rr{14.7}{19.9} & \rr{0.0199}{0.0892} & \rr{0.00}{0.02} & \rr{0.00}{0.06} & \rr{2.70}{4.98} & \rr{21.2}{29.0} \\[2pt]
\midrule
& \multicolumn{5}{c}{tank top} & \multicolumn{5}{c}{pants} & \multicolumn{5}{c}{shorts} \\
\cmidrule(lr){2-6}\cmidrule(lr){7-11}\cmidrule(lr){12-16}
Method & $\mathcal{L}\,(\times10^{-3})$ & \%(0.1) & \%(0.01) & pairs/fr. & \%fr.$>0$ & $\mathcal{L}\,(\times10^{-3})$ & \%(0.1) & \%(0.01) & pairs/fr. & \%fr.$>0$ & $\mathcal{L}\,(\times10^{-3})$ & \%(0.1) & \%(0.01) & pairs/fr. & \%fr.$>0$ \\
\midrule
HOOD~\cite{grigorev2023hood}$^\dagger$
 & 0.188 & \textbf{0.00} & 0.38 & 1.03 & 13.3 & 3.99 & 0.87 & 3.56 & 24.9 & 61.9 & 1.15 & 0.17 & 3.83 & 13.1 & 52.3 \\
 & \rr{0.171}{0.211} & \rr{0.00}{0.00} & \rr{0.32}{0.46} & \rr{0.895}{1.16} & \rr{11.8}{14.6} & \rr{3.91}{4.04} & \rr{0.87}{0.87} & \rr{3.17}{3.95} & \rr{24.4}{25.5} & \rr{60.6}{63.5} & \rr{1.08}{1.21} & \rr{0.14}{0.18} & \rr{3.59}{4.28} & \rr{12.9}{13.3} & \rr{51.7}{52.8} \\[2pt]
SENC~\cite{liao2024senc}$^\dagger$
 & 0.581 & \textbf{0.00} & 1.16 & 3.24 & 42.9 & 0.325 & 0.02 & 0.41 & 19.8 & 72.5 & 0.0443 & \textbf{0.00} & 0.02 & 3.30 & 26.1 \\
 & \rr{0.503}{0.661} & \rr{0.00}{0.00} & \rr{0.51}{2.16} & \rr{3.14}{3.44} & \rr{42.6}{43.2} & \rr{0.232}{0.473} & \rr{0.00}{0.05} & \rr{0.18}{0.78} & \rr{18.8}{21.1} & \rr{71.1}{73.9} & \rr{0.0336}{0.0586} & \rr{0.00}{0.00} & \rr{0.00}{0.05} & \rr{3.16}{3.47} & \rr{25.7}{26.8} \\[2pt]
\ccloss
 & 0.164 & 0.01 & 0.37 & 0.419 & 6.0 & 245 & 46.7 & 51.5 & 99.0 & 60.8 & 2.62 & 0.01 & 8.77 & 13.4 & 32.1 \\
 & \rr{0.00659}{0.361} & \rr{0.00}{0.05} & \rr{0.00}{0.69} & \rr{0.293}{0.607} & \rr{5.4}{6.8} & \rr{147}{340} & \rr{30.5}{61.0} & \rr{35.8}{66.4} & \rr{64.3}{140} & \rr{47.7}{73.3} & \rr{1.88}{3.52} & \rr{0.00}{0.02} & \rr{6.54}{11.7} & \rr{12.0}{15.6} & \rr{29.1}{35.0} \\[2pt]
\method (ours)
 & \textbf{0.0263} & \textbf{0.00} & \textbf{0.03} & \textbf{0.0519} & \textbf{1.9} & \textbf{0.0595} & \textbf{0.01} & \textbf{0.08} & \textbf{0.358} & \textbf{6.9} & \textbf{0.000991} & \textbf{0.00} & \textbf{0.00} & \textbf{0.161} & \textbf{3.7} \\
 & \rr{0.0132}{0.0521} & \rr{0.00}{0.00} & \rr{0.00}{0.12} & \rr{0.0228}{0.0978} & \rr{0.8}{3.4} & \rr{0.00639}{0.199} & \rr{0.00}{0.05} & \rr{0.00}{0.18} & \rr{0.226}{0.617} & \rr{5.7}{10.5} & \rr{0.000519}{0.00152} & \rr{0.00}{0.00} & \rr{0.00}{0.00} & \rr{0.112}{0.241} & \rr{3.0}{5.3} \\[2pt]
\bottomrule
\end{tabular}}
\captionof{table}{\textbf{Self-intersections on six further garments} (SENC protocol and metrics as in \mref{tab:main}; lower is better). The long-sleeve top, tank top, pants and shorts are training garments; the tight and hooded tight dresses are not. HOOD, SENC: released models, three roll-outs [range]. \ccloss, \method: five checkpoints (50k--70k), three roll-outs each [range over checkpoints].}
\label{tab:suppl_garments}
\end{minipage}

\end{figure*}

\paragraph{Rendering.}
Frames were selected from all 10,927 frames of the 26 garment--motion sequences. Every displayed mesh is checked with CGAL's exact predicates~\cite{cgal}. Renderings use the predicted vertices directly, without intersection repair or post-processing, at $2160\times2700$ pixels with 64 Cycles samples, cropped identically across methods. In the teaser, upper and lower garments are predicted independently on the same body trajectory and rendered together.

\section{Film strips}
\label{sec:suppl_filmstrips}
\begin{figure*}[p]
\centering
\input{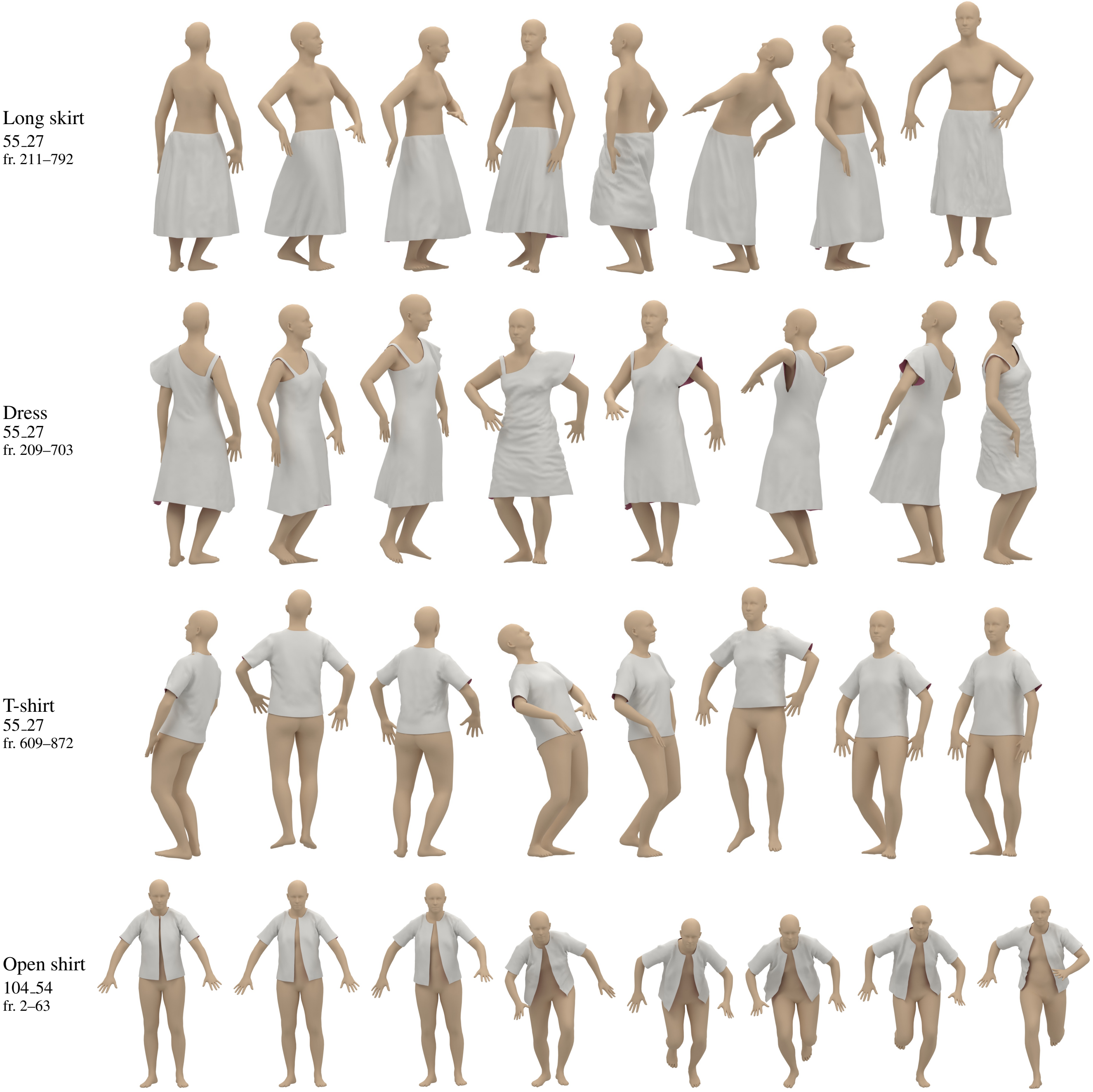}
\caption{\textbf{Intersection-free roll-outs of \method (I).} Each row shows eight evenly spaced frames of one segment (frame range at left); every frame of the segment has zero intersecting triangle pairs. The segments span 582 (long skirt), 495 (dress) and 264 frames (t-shirt) of AMASS 55\_27, and 62 of the 63 frames of 104\_54 (open shirt).}
\label{fig:strip_epic1}
\end{figure*}

\Cref{fig:strip_cmpA,fig:strip_cmpB} follow two segments of AMASS~\cite{mahmood2019amass} motions through time for all methods, as \mref{fig:filmstrip} does for the long skirt. \Cref{fig:strip_epic1,fig:strip_epic2} show further segments of \method's roll-outs on five garments and five motions in which every frame is intersection-free. In each row, the frames are evenly spaced over the stated segment. All counts are exact intersecting non-adjacent triangle pairs, checked with CGAL on the rendered vertices; green marks the triangles of intersecting pairs. Renders use the predicted vertices directly, without repair or post-processing.

\begin{figure*}[t]
\centering
\input{supp/fig/cmpA_ds0101_body}
\caption{\textbf{Split dress, AMASS 01\_01, frames 498--599, seen from behind.} HOOD, SENC and the ContourCraft loss self-intersect in every shown frame; \method has no intersecting pairs in any of the 102 frames of this segment. Numbers: exact intersecting triangle pairs ($\downarrow$).}
\label{fig:strip_cmpA}
\vspace{0.8em}
\begin{minipage}{\textwidth}
\centering\footnotesize\setlength{\tabcolsep}{3pt}
\renewcommand{\arraystretch}{0.94}
\resizebox{\textwidth}{!}{%
\begin{tabular}{@{}lcccccccccccc@{}}
\toprule
& \multicolumn{2}{c}{T-shirt} & \multicolumn{6}{c}{Long skirt} & \multicolumn{3}{c}{05\_08 tuck} & Val. \\
\cmidrule(lr){2-3}\cmidrule(lr){4-9}\cmidrule(lr){10-12}\cmidrule(l){13-13}
Arm & pairs/fr. & \%fr.$>0$ & $\mathcal L\!\times\!10^{-3}$ & pairs/fr. & \%fr.$>0$ & event fr. & max dur. & 07\_02 $\mathcal L\!\times\!10^{-3}$ & peak $\mathcal L$ & fr.$>0.1$ & max pairs & dist. (mm) \\
\midrule
w/o \ibptt & 1.57 & 15.9 & 7.49 & 3.81 & 8.6 & 81 & 46 & 1.58 & 3.22 & 25.2 & 287 & 47.3 \\
 & \rr{0.95}{2.23} & \rr{13.2}{19.9} & \rr{2.05}{26.3} & \rr{2}{7.58} & \rr{6.5}{10.8} & \rr{45}{124} & \rr{13}{112} & \rr{1.15}{2.52} & \rr{2.74}{3.71} & \rr{23.3}{27.3} & \rr{252}{360} & \rr{42.0}{57.2} \\[0.5pt]
\method & 1.48 & 15.2 & 1.87 & 2.31 & 6.4 & 50 & 14 & 1.08 & 2.08 & 25.9 & 242 & 48.2 \\
 & \rr{1.08}{1.9} & \rr{12.8}{17.5} & \rr{1.28}{3.08} & \rr{1.47}{3.16} & \rr{5.5}{7.1} & \rr{32}{74} & \rr{11}{16} & \rr{0.595}{1.76} & \rr{1.56}{3.52} & \rr{22.0}{31.7} & \rr{217}{275} & \rr{45.2}{52.2} \\[0.5pt]
\bottomrule\end{tabular}}
\captionof{table}{\textbf{Ablation summary with checkpoint ranges} (means as in \mref{tab:ablation}). Same backbone, data, initialization and 70k schedule. Means [min, max] across five checkpoints (50k--70k); three roll-outs per checkpoint (validation: one). \%fr.$>0$: frames with self-intersections; tuck fr.$>0.1$: frames with $\mathcal L>0.1$. Val.\ dist.: mean vertex distance to simulated ground truth (\mref{tab:hard}). Event frames ($>20$ pairs) are per roll-out; max duration pools roll-outs at each checkpoint. Durations are in frames.}
\label{tab:suppl_ablation_summary}
\end{minipage}

\end{figure*}

\begin{figure*}[t]
\centering
\input{supp/fig/cmpB_ts0508_body}
\caption{\textbf{T-shirt, AMASS 05\_08, frames 298--388, seen from behind.} HOOD and SENC self-intersect in every frame of this segment (median 66 and 112 pairs), at the shoulders and on the back; \method has none in any of its 91 frames.}
\label{fig:strip_cmpB}
\vspace{0.8em}
\begin{minipage}{\textwidth}\centering
\begin{minipage}[t]{0.485\textwidth}\centering\footnotesize
\resizebox{\linewidth}{!}{\begin{tabular}{@{}llcccc@{}}
\toprule
Seq. & Arm & $\mathcal L$ ($\times10^{-3}$) & pairs/fr. & event fr. & max.\ dur. \\
\midrule
01\_01 & w/o \ibptt & 18.4 \rr{2.44}{75.5} & 6.45 \rr{1.87}{18.9} & 48 \rr{17}{103} & 23 \rr{4}{53} \\
       & \method & \textbf{3.51} \rr{2.07}{7.29} & \textbf{3.12} \rr{1.51}{6.78} & \textbf{28} \rr{13}{56} & \textbf{8} \rr{4}{15} \\
\midrule
07\_02 & w/o \ibptt & 1.58 \rr{1.15}{2.52} & 2.06 \rr{0.28}{3.12} & 3 \rr{0}{6} & 2 \rr{0}{5} \\
       & \method & \textbf{1.08} \rr{0.595}{1.76} & \textbf{1.73} \rr{1.12}{2.37} & 3 \rr{2}{4} & 2 \rr{1}{3} \\
\midrule
104\_54 & w/o \ibptt & 26.1 \rr{13.9}{49.9} & 43.5 \rr{35.7}{56.2} & 20 \rr{15}{25} & 13 \rr{10}{16} \\
        & \method & \textbf{14.1} \rr{8.33}{23.6} & \textbf{38.3} \rr{28.3}{53.6} & \textbf{17} \rr{14}{20} & \textbf{10} \rr{4}{15} \\
\midrule
55\_27 & w/o \ibptt & 0.987 \rr{0.539}{1.51} & 0.53 \rr{0.153}{0.988} & 10 \rr{1}{24} & 8 \rr{1}{17} \\
       & \method & \textbf{0.42} \rr{0.222}{0.572} & \textbf{0.133} \rr{0.0474}{0.41} & \textbf{2} \rr{0}{10} & \textbf{2} \rr{0}{10} \\
\bottomrule\end{tabular}}
\captionof{table}{\textbf{Long skirt per sequence.} Mean [min, max] over the five checkpoints (50k--70k), three roll-outs each. Event frames: frames per roll-out in events with $>20$ pairs; max.\ dur.\ in frames.}\label{tab:ablation_perseq}
\par\vspace{6pt}
\resizebox{\linewidth}{!}{\begin{tabular}{@{}lcccc@{}}\toprule
Stage-2 steps & onsets/roll-out & jump & gradual & never $>P$ \\\midrule
0--10k & 1.91 & 20 & 43 & 546 \\
10k--20k & 1.77 & 12 & 27 & 529 \\
20k--30k & 1.66 & 6 & 17 & 509 \\
30k--40k & 1.92 & 6 & 5 & 605 \\
40k--50k & 1.59 & 4 & 6 & 499 \\
50k--60k & 1.77 & 5 & 5 & 559 \\
60k--70k & 1.86 & 9 & 12 & 573 \\
all & 1.78 & 62 & 115 & 3820 \\
\midrule
$\EM$ 60k & 1.70 & 4 & 1 & 158 \\
\bottomrule\end{tabular}}
\captionof{table}{\textbf{Onsets during \method training}, per 10k-step block. Jump: exceeds $P=100$ pairs within two frames; gradual: exceeds $P$ later within ten frames; never: stays below $P$. $\EM$ 60k: the stage-2 checkpoint trained with $\EM$ alone, at which $\lambda$ was calibrated.}\label{tab:ablation_onsets}
\end{minipage}\hfill
\begin{minipage}[t]{0.485\textwidth}\centering
\footnotesize
\setlength{\tabcolsep}{2pt}
\resizebox{\linewidth}{!}{\begin{tabular}{@{}lccc@{}}
\toprule
 & SENC & \ccloss & \method \\
\midrule
\multicolumn{4}{@{}l}{\emph{Per sequence:} $\mathcal{L}\,(\times10^{-3})$} \\
01\_01 & 3.61 \rr{3.30}{3.83} & 3640 \rr{1880}{5050} & \textbf{3.51} \rr{2.07}{7.29} \\
07\_02 & 2.47 \rr{2.25}{2.77} & 67.1 \rr{1.00}{322} & \textbf{1.08} \rr{0.595}{1.76} \\
104\_54 & 23.0 \rr{21.9}{24.4} & 102 \rr{35.8}{174} & \textbf{14.1} \rr{8.33}{23.6} \\
55\_27 & 1.78 \rr{1.24}{2.59} & 1530 \rr{235}{2410} & \textbf{0.42} \rr{0.222}{0.572} \\
\midrule
\multicolumn{4}{@{}l}{\emph{Per sequence:} pairs per frame} \\
01\_01 & 44.8 \rr{42.3}{46.7} & 947 \rr{580}{1230} & \textbf{3.12} \rr{1.51}{6.78} \\
07\_02 & 35.1 \rr{34.5}{35.5} & 28.1 \rr{4.24}{90.6} & \textbf{1.73} \rr{1.12}{2.37} \\
104\_54 & 109 \rr{106}{111} & 93.4 \rr{72.1}{113} & \textbf{38.3} \rr{28.3}{53.6} \\
55\_27 & 8.56 \rr{7.71}{9.81} & 466 \rr{106}{641} & \textbf{0.13} \rr{0.047}{0.41} \\
\midrule
\multicolumn{4}{@{}l}{\emph{Tangle events} ($>20$ pairs)\emph{;} durations in frames} \\
Events / roll-out & 75.3 & 20.7 \rr{16.3}{27.7} & \textbf{16.0} \rr{15.0}{17.7} \\
Mean duration & 5.7 & 83.6 \rr{48.8}{108.5} & \textbf{3.1} \rr{2.1}{4.2} \\
Max duration & 97 & 930 \rr{623}{1043} & \textbf{14} \rr{11}{16} \\
Frames in events & 429 & 1645 \rr{1351}{1772} & \textbf{50} \rr{32}{74} \\
\bottomrule
\end{tabular}}
\captionof{table}{\textbf{Long skirt per sequence and tangle events with ranges} (\mref{tab:tangles}). Mean over five checkpoints [range across checkpoints]; SENC is the released model, with per-sequence ranges over three roll-outs. Events: runs of consecutive frames with $>20$ intersecting pairs; max: longest event over the three roll-outs of a checkpoint.}
\label{tab:suppl_tangles}
\end{minipage}
\end{minipage}

\end{figure*}

\section{Main comparison: ranges}
\label{sec:suppl_main}
\Cref{tab:suppl_main} repeats \mref{tab:main} with the minimum and maximum across the five checkpoints (across the three roll-outs for the released models). Even the worst checkpoint of \method has $7.5\times$ fewer long-skirt pairs per frame than SENC's best roll-out (3.16 vs.\ 23.8). \Cref{tab:suppl_tangles} adds the ranges to \mref{tab:tangles}, per sequence and for tangle events: no \method checkpoint has a tangle event longer than 16 frames.

\section{Further garments}
\label{sec:suppl_garments}
\Cref{tab:suppl_garments} repeats the benchmark of \mref{tab:main} on six further garments with the same models and evaluation. \method has the fewest intersecting pairs per frame and the smallest share of intersecting frames on every garment, with 20--62$\times$ fewer pairs than SENC.

\section{Comparison with NeDO: setup}
\label{sec:suppl_nedo}
We use the code and the checkpoint released by the authors of NeDO~\cite{zhou2026nedo}, without retraining; it was trained on garments from HOOD and ContourCraft with body motions from the VTO dataset. For each garment and sequence of \mref{tab:main}, NeDO receives the garment mesh, the initial garment state, the body trajectory (linearly interpolated to its time step of $1/300$\,s) and the pinned vertices of our evaluation, and the same material: density, the stretching stiffnesses that correspond to our Lam\'e parameters, and a bending stiffness matched in mean hinge stiffness. All other settings are the defaults of the release (30 iterations per step), and \mref{tab:nedo} reports this configuration. With the one-ring contact setting of NeDO's garment examples (\texttt{filter\_rings: 1}) instead of the default, NeDO with the filter creates no new intersection on any of these sequences nor on 05\_08; only the pairs of the intersecting initial state of 104\_54 remain. Every 10th step is evaluated, which gives the 30\,fps frames of the other methods, with the same exact pair count. We do not report $\mathcal{L}$ for NeDO: on its roll-outs the energy is non-zero in frames without any intersecting pair.
\emph{NeDO w/o filter} switches off the classical collision filter, \ie the collision check and truncation of the iterates at inference, and changes nothing else: contact pairs are still detected, and the contact energy and its learned minimization remain. NeDO is trained without the filter~\cite{zhou2026nedo}. Its roll-outs are not deterministic; \mref{tab:nedo} reports one roll-out per setting. On the hard case 05\_08, NeDO with the filter has 16.3, 10.7 and 6.21 intersecting pairs per frame on the t-shirt, the long skirt and the dress, and 134, 2641 and 489 without it. On sequence 104\_54, whose initial state intersects, NeDO with the filter has between 207 and 307 pairs on the t-shirt and between 4 and 63 on the dress, and every frame intersects.

\section{Ablation details}
\label{sec:suppl_ablation}
Both arms, $\EM$ alone (w/o \ibptt) and \method, share the network, data, stage-1 initialization, 70k stage-2 schedule and evaluation protocol: five checkpoints at 50k--70k with three roll-outs each. \Cref{tab:suppl_ablation_summary} gives the checkpoint ranges of \mref{tab:ablation}, and \cref{tab:ablation_perseq} the long skirt per sequence.

\paragraph{Persistent tangles.}
\method has lower long-skirt $\mathcal L$ and fewer intersecting pairs than $\EM$ alone on every sequence (\cref{tab:ablation_perseq}). The difference is largest on 01\_01, where $\EM$ alone produces long tangles: at 50k, one event stays above 20 pairs for 112 frames (frames 247--358). No \method event exceeds 16 frames at any checkpoint.

\paragraph{Onset frequency.}
\method limits the growth of crossings rather than their number (\cref{tab:ablation_onsets}): during training it has 1.46--2.09 onsets per 128-frame roll-out in each 5k-step block (1.59--1.92 in the 10k-step blocks of \cref{tab:ablation_onsets}), against 1.70 for $\EM$ alone.

\twocolumn[{\centering
\input{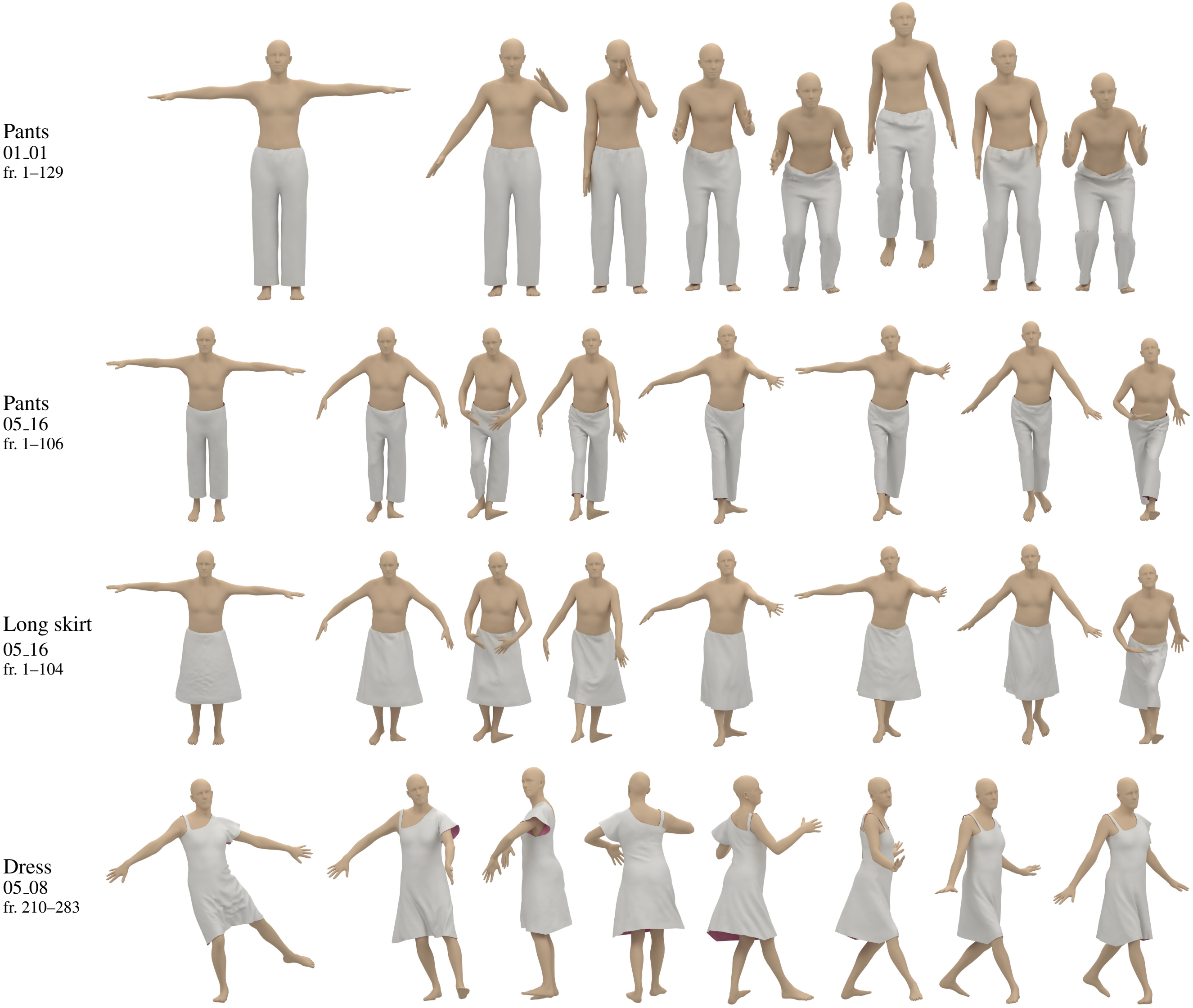}
\captionof{figure}{\textbf{Intersection-free roll-outs of \method (II).} As \cref{fig:strip_epic1}. The segments span 129 (pants, 01\_01), 106 (pants, 05\_16), 104 (long skirt, 05\_16) and 74 frames (dress, 05\_08, after a jump landing).}\label{fig:strip_epic2}
\vspace{1.0em}}]

\end{document}